\documentclass[11pt]{article}
\usepackage[margin=1.06in]{geometry}
\usepackage{amsmath,amssymb,amsthm}
\usepackage{natbib}
\usepackage{booktabs} 
\usepackage{lmodern,microtype,needspace}
\usepackage{graphicx,tikz,float}
\usepackage{placeins}
\usepackage[colorlinks=true,allcolors=blue]{hyperref}
\newtheorem{definition}{Definition}[section]
\newtheorem{theorem}{Theorem}[section]
\newtheorem{lemma}{Lemma} [section]

\newtheorem{proposition}{Proposition}[section]
\newtheorem{corollary}{Corollary}[section]

\theoremstyle{remark}

\newtheorem{example}{\textbf{Example}}

\newcommand{\del}{\Delta_r}

\definecolor{editblue}{HTML}{003399}
\DeclareRobustCommand{\edit}[1]{{\color{black}#1}}
\newcommand{\Xomit}[1]{}

\title{\vspace{-0.45in}
    \LARGE\bfseries What Makes a Market Large?
}

\author{
    \large Th\`anh Nguyen\\[5pt]
    \normalsize Mitch Daniels School of Business, Purdue University\\[2pt]
    \small \texttt{nguye161@purdue.edu}
}

\date{\small November 2026}

\begin{document}
\maketitle


\begin{abstract}
We study how the design of supply constraints affects incentives
in random assignment. When objects compete for shared resources,
large capacities need not generate competition: an object may
become scarce because other objects have exhausted the resources
needed to supply it. Under polymatroid constraints, we identify
the minimum positive marginal capacity as the relevant measure
of market thickness and establish a tight condition under which
generalized probabilistic serial makes truthful reporting \edit{a
weakly dominant strategy for an agent with a given utility representation,}
regardless of the number and preferences of other agents.
Beyond polymatroids, the choice of mechanism also matters.
We introduce a uniform-budget equilibrium that yields \edit{a unique equilibrium allocation that is
SD-efficient and SD-envy-free} and identify a geometric
condition on feasible supply under which sufficiently large
capacities guarantee truthful reporting. Without suitable
conditions on supply, gains from manipulation can remain bounded
away from zero under every SD-efficient and SD-envy-free ordinal
mechanism, even as capacities grow arbitrarily large.
Our results have implications for the design of regional quotas and the allocation of shared resources. Small changes in the organization of supply can have disproportionately large effects on incentives. In one example, allowing the funding for a single seat to be used at either of two schools leads to an arbitrarily large improvement in the incentive guarantee while expanding allocation opportunities at fixed total funding.
\end{abstract}

\section{Introduction}

Consider a school district with ten schools, each with $M$ seats,
subject to a district-wide enrollment quota of $7M+1$. If seven
schools fill their individual capacities, only one seat remains
for students at the other three schools. This possibility remains
no matter how large $M$ becomes. If, instead, the district sets
its enrollment quota at $7M$, whenever a set of schools fills
its individual capacities without exhausting the district quota,
at least $M$ seats remain. We show in this paper that the difference
of one seat can have substantial consequences for students'
incentives to report their preferences truthfully.

In random assignment without monetary transfers, there is a
well-known conflict between efficiency, fairness, and incentives.
Probabilistic serial (PS), introduced by \citet{bogomolnaiaMoulin2001},
is stochastic-dominance (SD) efficient and SD-envy-free but is not
generally strategy-proof. Random serial dictatorship (RSD) is
strategy-proof but need not be SD-efficient or SD-envy-free. This
conflict can be less severe in large markets. But what makes a market
large for the purpose of incentives?

Much of the literature answers this question by imposing conditions
on demand. \citet{cheKojima2010} show that PS and RSD become
asymptotically equivalent in replicated economies, \edit{and \citet{azevedoBudish2019} show that envy-freeness implies
strategy-proofness in the large: when other agents' reports
are drawn independently from a common full-support distribution,
the expected gain from misreporting vanishes as the market grows.}
In practice, however, even markets with many participants may have few agents with any particular preference ranking. Moreover, while the composition of demand is largely beyond the planner's control, the structure of supply is often a design choice.

We study market thickness from the supply side. The idea is that
agents need not have similar preferences to compete for the same
objects. Consider PS with independent object capacities. If every
agent can obtain her first choice, no one has an incentive to
misreport. If an object with a large capacity is exhausted, many
agents must have consumed it. Under PS, it is difficult for any one
of them to affect the outcome to her advantage. Indeed,
\citet{kojimaManea2010} show that, for an agent with a given utility
representation, truthful reporting is a weakly dominant strategy
under PS if individual object capacities are sufficiently large,
regardless of the number and preferences of other agents.

The argument becomes more complicated when objects share resources.
A school may have few seats left not because many students want to
attend it, but because enrollment at other schools has nearly
exhausted a regional quota. Similarly, a childcare program may have
no places left because other programs use the available staff.
Large capacities need not ensure that many agents compete for a
scarce object. In the school district example, we show that every
SD-efficient and SD-envy-free ordinal mechanism admits preference
profiles at which gains from manipulation remain bounded away from
\edit{zero as $M$ grows (Appendix~\ref{app:ip-proofs}). With the quota reduced} from $7M+1$ to $7M$, however,
generalized probabilistic serial (GPS) makes truthful reporting a
weakly dominant strategy for an agent with a given strict utility
representation, provided $M$ is sufficiently large. Thus, reducing
supply can improve incentives.

Our first result explains this difference. Consider polymatroid
constraints, a class that includes independent object capacities,
nested regional quotas, and flexible resource pools. Let $r(S)$
denote the maximum aggregate supply of a set of objects $S$.
For an object $a\notin S$, the difference
$r(S\cup\{a\})-r(S)$ is the additional capacity available to $a$
after the capacity of $S$ has been exhausted. We define the
\emph{minimum marginal capacity} $\del$ to be the smallest positive
value of this difference. With independent object capacities,
$\del$ is simply the smallest positive object capacity. In the
school district example, $\del=1$ under the quota $7M+1$ and
$\del=M$ under the quota $7M$.

Let $U_i$ denote the difference in utility between agent $i$'s
favorite acceptable object and the outside option, and let $g_i$
be the smallest utility gap between consecutive outcomes in her
ranking of acceptable objects and the outside option. Under
integral polymatroid constraints, truthful reporting under GPS
is a weakly dominant strategy whenever
\[
    \del+1\geq \frac{U_i}{g_i}.
\]
The condition does not depend on the number or preferences of
other agents. No SD-efficient and SD-envy-free ordinal mechanism
can provide a better uniform guarantee across integral polymatroid
environments. Even for independent object capacities, the result
improves upon the sufficient condition of \citet{kojimaManea2010}
and closes the gap between their sufficient condition and their
example of manipulation.

To prove the result, we give GPS a market interpretation. Each
agent draws an artificial budget uniformly from $[0,1]$ and chooses
her most-preferred affordable object. The planner chooses a feasible
aggregate supply that maximizes revenue at the same prices. No money
changes hands: prices determine the probability with which an agent
can afford an object. Under polymatroid constraints, the exhaustion
times in GPS yield prices that support revenue-maximizing supply.
The eating procedure and the market equilibrium therefore give
the same assignment probabilities.

At fixed prices, an agent cannot benefit from misreporting her
preferences. The question is how much she can gain by changing
prices. Under polymatroid constraints, the planner allocates shared
resources in order of price priority. We use this property to
identify a group of objects that become cheaper relative to other
objects following a misreport, but whose total supply cannot increase.
As other agents demand more of these objects, the agent who misreports must give up some
of her own consumption to make room for them. The larger the
marginal capacity, the more agents respond to a price reduction
and the more costly it is for one agent to bring it about.

For more general constraints, GPS need not have the same properties
as the market equilibrium. Consider a childcare provider offering
full-day, morning-only, and afternoon-only care. Eliminating one
full-day place frees enough staff to offer a place in each half-day
program. The eating procedure makes a program unavailable as soon
as the resources needed to provide it are exhausted. The resulting
exhaustion prices need not reflect the relative staffing requirements
of the three programs. We show that GPS can remain manipulable even
when staffing capacities are increased proportionally without bound.

This leads us to define the \emph{uniform-budget equilibrium} (UBE).
We retain the random-budget interpretation of PS but require that,
at the equilibrium prices, aggregate demand coincide with a
revenue-maximizing supply. For any bounded, downward-closed polytope of
\edit{feasible aggregate supplies, UBE exists and has a unique equilibrium
allocation, which is SD-efficient and SD-envy-free.} The allocation can also
be obtained by solving a convex optimization problem.

The childcare example also illustrates a limitation of equilibrium
pricing. At prices for which the provider is indifferent between
one full-day place and one place in each half-day program, the price
of full-day care equals the sum of the two half-day prices. Suppose
morning and afternoon staffing capacities are equal and all staff
are used for full-day care. A single family may benefit by inducing
the provider to replace some full-day places with half-day places.
Envy-freeness spreads the loss of full-day places among many families,
whereas the newly available half-day places may benefit only the
family that misreports. The same opportunity remains when both
staffing capacities grow proportionally. In fact, no SD-efficient
and SD-envy-free ordinal mechanism can guarantee vanishing gains
from manipulation under this supply structure.

Now suppose morning staffing capacity exceeds afternoon staffing
capacity. Whenever morning-only care has a positive equilibrium
price, the provider must supply at least as many morning-only
places as the difference between the two capacities. If this
difference is large, many families must be consuming morning-only
care. At the prices where the provider is indifferent between the
two uses of staff, competition for morning care helps limit an
individual family's influence on the price of afternoon care as well.

We extend this argument to a class of supply constraints that need
not be polymatroids. The condition is that, when moving along any
edge of the feasibility polytope from either endpoint, at most
one object whose supply was initially zero can acquire positive
supply. We call this property \emph{one-at-a-time activation}.
\edit{Under this condition, UBE satisfies what we call
\emph{eventual strategy-proofness}: for any fixed strict utility
representation, truthful reporting is a weakly dominant strategy once
supply is scaled up sufficiently, regardless of the number and preferences
of other agents.} This includes the
childcare environment with unequal staffing capacities, for which
GPS can remain manipulable.

Our results provide a basis for designing supply constraints to
improve incentives. Under polymatroid constraints, GPS attains the
sharp uniform incentive guarantee based on minimum marginal capacity.
The planner can therefore strengthen incentives by coordinating
regional quotas or reorganizing the use of shared resources,
without necessarily expanding total capacity.

An important instrument in supply design is the flexibility with
which resources can be allocated in response to demand. In school
assignment, for instance, funding can be dedicated to individual
schools or shared across schools, with the eventual distribution
of seats determined by demand. We show that both restricting and
expanding flexibility can improve incentives. Restricting flexibility
can secure large dedicated capacities, while expanding flexibility
can eliminate small residual capacities. In one example, allowing
the funding for a single additional seat to be used at either of
two schools improves the incentive guarantee by an arbitrarily
large amount while expanding allocation opportunities at fixed
total funding.

Beyond polymatroids, the incentive consequences of supply flexibility
also depend on the choice of allocation mechanism.
Under the demand assumptions of \citet{azevedoBudish2019},
envy-freeness alone implies strategy-proofness in the large.
Under our supply-side approach, by contrast, two efficient and
envy-free mechanisms can have fundamentally different incentive
properties, even in large markets. Supply constraints and allocation
mechanisms must therefore be designed jointly.

Our childcare application illustrates this point. Rather than
fixing staffing levels for morning and afternoon care in advance,
the planner can specify how much staffing may be transferred
between periods and let the actual staffing configuration respond
to demand. Under GPS, such flexibility does not eliminate the
incentive problem, even as the market grows. Under UBE, however,
an appropriately chosen transfer limit guarantees truthful
reporting on a prescribed utility domain in sufficiently large
markets, without increasing total staffing.

The supply-side approach allows the planner to design the
conditions for truthful reporting without knowing agents'
preferences in advance or fixing how resources will ultimately
be used. Market thickness is therefore not simply a condition
under which an allocation mechanism performs well. It is itself
an object of market design.

\paragraph{Related literature.}

Much of the literature on random assignment addresses the conflict
between efficiency, fairness, and incentives
\citep{bogomolnaiaMoulin2001} by relaxing one or more of these
requirements \citep{balbuzanov2016,mennleSeuken2021} or by imposing
conditions on demand in large markets
\citep{cheKojima2010,azevedoBudish2019}. \citet{kojimaManea2010}
instead obtain exact truthfulness under PS, for a given utility
representation, when individual object capacities are sufficiently
large. We extend their approach to
markets with shared resource constraints.

\citet{budishEtAl2013} conjecture that the result of Kojima and Manea
extends to their constrained assignment environment (footnote~29).
\edit{We establish the aggregate-feasibility version of the conjecture for
laminar quotas and, more generally, integral polymatroids. The bound
based on minimum marginal capacity is sharp across this class among
SD-efficient and SD-envy-free ordinal mechanisms.} Our analysis builds on earlier
work on PS under submodular constraints
\citep{fujishigeSanoZhan2018,fujishigeSanoZhan2019,zhan2023greedy}.
For more general constraints, our impossibility result complements
\citet{balbuzanov2022}: gains from manipulation can persist even
when constraints do not depend on agents' identities and capacities
are increased proportionally.

Our equilibrium mechanism builds on the pseudo-markets of
\citet{hyllandZeckhauser1979} and \citet{echeniqueMirallesZhang2021},
which use cardinal utilities. Like other recent equilibrium mechanisms
\citep{nguyenTeytelboymVardi2025,jantschgiTeytelboymNguyen2025},
UBE requires only ordinal preferences.
Our use of random budgets is motivated in part by the incentive
analysis: they allow us to relate changes in individual demand to
changes in prices, and hence to the constraints on feasible supply.

Finally, our paper relates to the literature on market thickness
\citep{roth2008,bimpikisEtAl2020} and on the joint design of capacities
and allocation mechanisms
\citep{cantillon2017,afacanDurVanDerLinden2024,bobbioEtAl2026}.
Whereas the latter literature primarily studies how capacities
should respond to demand, we ask how the planner can choose supply
constraints that guarantee truthful reporting without knowing the
composition of demand.


\section{Model}\label{sec:model}

Let $I$ be a nonempty finite set of $n$ agents and $A$ a finite set of
objects. Each agent $i$ has a strict preference order $\succ_i$ over
$A\cup\{0\}$, where $0$ is the outside option. Write $\succeq_i$ for the
associated weak order and $A_i=\{a\in A:a\succ_i0\}$ for her acceptable
objects. Agents receive at most one object, and there are no transfers.

A random allocation is a matrix $x=(x_{ia})_{i\in I,a\in A}$ with
$x_{ia}\geq0$ and $\sum_{a\in A}x_{ia}\leq1$ for each $i$.
Let $x_{i0}=1-\sum_{a\in A}x_{ia}$, and write $x_i$ for agent $i$'s
lottery over $A\cup\{0\}$. Aggregate consumption is
$q_a(x)=\sum_{i\in I}x_{ia}$.

Aggregate feasibility is described by a nonempty, bounded polytope
$P\subseteq\mathbb R_+^A$ with free disposal: if $q\in P$ and
$0\leq q'\leq q$, then $q'\in P$.
A random allocation $x$ is \emph{ex-ante feasible} if $q(x)\in P$.
Feasibility thus depends on aggregate consumption, not on agent
identities. Every downward-closed polytope admits a nonnegative
packing representation
\begin{equation*}
 P=\{q\in\mathbb R_+^A:Bq\leq c\},
 \qquad B\geq0,\quad c\geq0.
\end{equation*}
Each row represents a resource constraint, potentially shared by
objects that use the resource in different amounts. For $k>0$, let
\[
 kP=\{kq:q\in P\}=\{q\in\mathbb R_+^A:Bq\leq kc\}
\]
denote proportional scaling of resource capacities.

A random allocation is \emph{ex-post implementable} if it can be
expressed as a lottery over feasible deterministic assignments.
Ex-post implementability implies ex-ante feasibility, but the converse
need not hold. Our analysis concerns ex-ante feasibility. Under
integral polymatroid constraints, every ex-ante feasible allocation
is ex-post implementable. Under more general resource constraints,
exact implementation may require additional conditions or capacity
adjustments.

We evaluate welfare using stochastic dominance (SD).
For lotteries $x_i,y_i$, write $x_i\succeq_i^{SD}y_i$ if
\begin{equation*}
 \sum_{b\succeq_i a}x_{ib}
 \geq
 \sum_{b\succeq_i a}y_{ib}
 \qquad(a\in A\cup\{0\}).
\end{equation*}
Write $x_i\succ_i^{SD}y_i$ if $x_i\succeq_i^{SD}y_i$ and at least
one inequality is strict.
An allocation $x$ is \emph{SD-efficient} if there is no ex-ante
feasible allocation $y$ with $y_i\succeq_i^{SD}x_i$ for every $i$
and $y_j\succ_j^{SD}x_j$ for some $j$.
It is \emph{SD-envy-free} if $x_i\succeq_i^{SD}x_j$ for every
$i,j\in I$.

\paragraph{Incentives.}
An ordinal mechanism $\Phi$ assigns a feasible allocation 
$\Phi(\succ;P)$ to every finite population, preference profile 
$\succ$, and feasibility polytope $P$. Write $\Phi_i(\succ;P)$ 
for agent $i$'s lottery. Although the mechanism elicits only 
ordinal preferences, we evaluate incentives using von 
Neumann--Morgenstern utilities. Let $u_i$ strictly represent 
agent $i$'s true preference order $\succ_i$, normalized by 
$u_i(0)=0$, and extend it to lotteries by expected utility. 
Agents may misreport both their ranking of objects and the 
position of the outside option.

\begin{definition}[Expected-utility strategy-proofness]
\label{def:eu-sp}
Given a population $I$, a feasibility polytope $P$, and a 
utility function $u_i$ representing agent $i$'s true preference 
$\succ_i$, a mechanism $\Phi$ is \emph{expected-utility 
strategy-proof} for agent $i$ at $P$ with respect to $u_i$ if
\begin{equation*}
 u_i\bigl(\Phi_i(\succ;P)\bigr)
 \geq
 u_i\bigl(\Phi_i(\succ'_i,\succ_{-i};P)\bigr)
\end{equation*}
for every profile $\succ_{-i}$ and every misreport $\succ'_i$.
\end{definition}

Unlike SD-strategy-proofness, this notion requires truthful 
reporting to be optimal for a fixed utility representation, 
rather than for all utility representations of the agent's 
preferences.

Our objective is to identify conditions on supply that discipline
individual manipulation independently of the size and composition
of demand. Rather than asking whether gains from manipulation
vanish along a particular sequence of economies, we ask whether
expanding supply alone can eventually eliminate these gains,
regardless of how demand evolves.

\Xomit{
A market designer typically has limited information about 
agents' utilities and limited control over the size and 
composition of demand. Supply, by contrast, is often a 
design choice. This motivates a supply-side notion of 
strategy-proofness in the large. Rather than asking whether 
gains from manipulation vanish along a particular sequence 
of markets, we ask whether expanding supply alone can 
eliminate these gains, regardless of how demand evolves.
}

\begin{definition}[\edit{Eventual strategy-proofness}]
\label{def:eventual-sp}\label{def:uniform-sp}
A mechanism $\Phi$ satisfies \edit{\emph{eventual strategy-proofness} (eventual SP)} under proportional expansion of $P$ if, for every
fixed strict utility representation $u$, there exists a finite
integer $k_0=k_0(P,u)$ such that, for every integer $k\geq k_0$
and every finite population, $\Phi$ is expected-utility 
strategy-proof at $kP$ for every agent with utility $u$.
\end{definition}

\edit{Eventual SP requires exact truthfulness beyond a finite supply threshold,
not merely vanishing gains from manipulation. The threshold may depend on
the supply polytope and the agent's own utility representation, but is
uniform over population sizes and other agents' reports.} This allows the planner to certify incentive
guarantees based on the structure of supply before observing
agents' preference rankings.

\paragraph{Generalized probabilistic serial (GPS).}
The probabilistic serial mechanism extends naturally to our
setting through a simultaneous eating procedure. Starting
at time $0$, each agent consumes her most-preferred available
acceptable object at unit speed. At aggregate consumption
$q$, an object $a$ is available if
$q+\varepsilon e_a\in P$ for some $\varepsilon>0$.
Once an object becomes unavailable, agents consuming it
switch to their next most-preferred available acceptable
object. Agents with no remaining acceptable objects consume
the outside option. The process ends at time $1$, and each
agent's assignment probabilities are given by her cumulative
consumption.

We refer to this procedure as generalized probabilistic
serial (GPS). Under independent object capacities, it reduces
to the classical probabilistic serial mechanism.

Under any downward-closed aggregate feasibility polytope,
GPS is SD-efficient and SD-envy-free. Efficiency follows
from the more general results on constrained eating
mechanisms in \citet{balbuzanov2022, azizBrandl2022}.
Envy-freeness follows immediately from all agents facing
the same set of available objects at every eating time.

\paragraph{Notation.}
For a vector $z$ indexed by a finite set and a subset $S$
of its index set, write $z(S)=\sum_{a\in S}z_a$.
Vector inequalities are interpreted componentwise, and
$e_a$ denotes the unit vector in coordinate $a$.
For a scalar $t$, write $[t]_+=\max\{t,0\}$.
We use $\|z\|_1=\sum_a|z_a|$ and
$\|z\|_\infty=\max_a|z_a|$ for the $\ell_1$ and
$\ell_\infty$ norms, respectively.

\section{Market Thickness under Polymatroid Constraints}
\label{sec:polymatroid}

When objects compete for shared resources, the supply for which
agents effectively compete can be much smaller than the nominal
capacity of an object. We first identify the relevant measure of
market thickness under polymatroid constraints and establish a sharp
incentive guarantee in terms of this measure. We then explain the
economic forces behind the guarantee through a market-equilibrium
interpretation of GPS.

\subsection{Minimum Marginal Capacity and Incentive Guarantees}
\label{subsec:capacity-design}

Consider a set of objects that can draw on common resources, such
as schools sharing an enrollment quota or funding for additional
seats. Let $r(S)$ denote the maximum aggregate supply available to
the objects in $S\subseteq A$. When resources can be used for
alternative objects, adding an object to a set that already has
access to those resources may contribute little additional supply.
Polymatroid constraints capture this substitutability through a
natural diminishing-returns property.

Formally, let $r:2^A\to\mathbb Z_+$ be a normalized, monotone,
integral submodular rank function \citep{Fujishige2005,Schrijver2003}.
That is, $r(\varnothing)=0$, $r(S)\leq r(T)$ whenever $S\subseteq T$,
and
\[
 r(S\cup\{a\})-r(S)\geq r(T\cup\{a\})-r(T)
 \qquad(S\subseteq T,\ a\notin T).
\]
An integral polymatroid has the form
\begin{equation*}
 P=\left\{q\in\mathbb R_+^A:
 q(S)\leq r(S)\quad\text{for all }S\subseteq A\right\}.
\end{equation*}
Under integral polymatroid constraints, every ex-ante feasible
allocation is ex-post implementable by the polymatroid intersection
theorem \citep{Edmonds1970}.\footnote{On the set of agent--object
pairs, aggregate feasibility induces an integral polymatroid,
while individual unit-demand restrictions form a partition
matroid. Their intersection is integral.}

\begin{definition}[Marginal capacity]\label{def:marginal-capacity}
For $S\subseteq A$ and $a\notin S$, the \emph{marginal capacity}
of object $a$ relative to $S$ is $r(S\cup\{a\})-r(S)$.
For a nontrivial polymatroid ($r(A)>0$), define its
\emph{minimum positive marginal capacity} by
\begin{equation*}
 \del:=\min_{\substack{S\subseteq A,\ a\notin S\\
                       r(S\cup\{a\})>r(S)}}
 \left\{r(S\cup\{a\})-r(S)\right\}.
\end{equation*}
\end{definition}

Marginal capacity measures the additional supply an object can
contribute beyond what is available to a set of other objects.
Equivalently, it is the maximum residual supply of that object
when the other set uses its full aggregate capacity and no
resources are allocated elsewhere. Under independent capacities,
this is simply the object's own capacity. Under shared constraints,
however, an object with a large individual capacity may contribute
very little additional supply. It is this residual supply, rather
than the object's standalone capacity, that agents may effectively
compete for. A small positive marginal capacity can therefore
create a thin market within an otherwise large allocation system.

Zero increments are excluded because they represent the absence
of additional supply rather than a small amount of supply for
which agents can compete. For a nontrivial integral polymatroid,
$\del$ is a positive integer. Under proportional expansion from
$P$ to $kP$, every marginal capacity, and hence $\del$, is
multiplied by $k$.

\begin{figure}[htbp]
\centering
\begin{minipage}[t]{0.49\linewidth}
\vspace{0pt}
\centering
\resizebox{0.75\linewidth}{!}{%
\begin{tikzpicture}[
  font=\small,
  quota/.style={
    draw=black!55,
    rounded corners=2pt,
    align=center,
    fill=blue!5,
    inner xsep=5pt,
    inner ysep=4pt},
  leaf/.style={
    draw=black!55,
    rounded corners=2pt,
    align=center,
    fill=black!3,
    inner xsep=4pt,
    inner ysep=4pt},
  edge/.style={
    draw=black!65,
    line width=0.55pt}
  ]

  \node[quota] (root) at (0,3.2)
    {District quota\\$q_a+q_b+q_c\leq220$};

  \node[quota] (ab) at (-1.1,1.6)
    {Shared facilities\\$q_a+q_b\leq150$};

  \node[leaf] (a) at (-2.2,0)
    {School $a$\\$q_a\leq100$};

  \node[leaf] (b) at (0,0)
    {School $b$\\$q_b\leq100$};

  \node[leaf] (c) at (2.2,0)
    {School $c$\\$q_c\leq100$};

  \draw[edge] (root.south) -- (ab.north);
  \draw[edge] (root.south east) -- (c.north);
  \draw[edge] (ab.south) -- (a.north);
  \draw[edge] (ab.south) -- (b.north);

\end{tikzpicture}%
}
\par\smallskip
{\small (a) Laminar enrollment quotas}
\end{minipage}
\hfill
\begin{minipage}[t]{0.47\linewidth}
\vspace{0pt}
\centering
\resizebox{0.75\linewidth}{!}{%
\begin{tikzpicture}[
  font=\small,
  funding/.style={
    draw=black!55,
    rounded corners=2pt,
    fill=blue!5,
    align=center,
    minimum width=1.8cm,
    minimum height=0.65cm},
  school/.style={
    draw=black!55,
    rounded corners=2pt,
    fill=black!3,
    align=center,
    minimum width=1.5cm,
    minimum height=0.65cm},
  link/.style={
    draw=black!65,
    line width=0.55pt}
  ]

  \node at (0,3.65) {Funding sources};
  \node at (3.8,3.65) {Eligible schools};

  \node[funding] (h1) at (0,2.8) {100 seats};
  \node[funding] (h2) at (0,1.4) {100 seats};
  \node[funding] (h3) at (0,0)   {10 seats};

  \node[school] (a) at (3.8,2.8) {School $a$};
  \node[school] (b) at (3.8,1.4) {School $b$};
  \node[school] (c) at (3.8,0)   {School $c$};

  \draw[link] (h1.east) -- (a.west);
  \draw[link] (h1.east) -- (b.west);
  \draw[link] (h2.east) -- (b.west);
  \draw[link] (h2.east) -- (c.west);
  \draw[link] (h3.east) -- (c.west);

\end{tikzpicture}%
}
\par\smallskip
{\small (b) Flexible capacity provision}
\end{minipage}

\caption{Two sources of interdependent school capacities.
On the left, each quota restricts total enrollment at the
schools in its subtree. On the right, each funding source
finances a fixed number of seats that can be distributed across
its eligible schools. The minimum positive marginal capacities
are $\del=20$ and $\del=10$, respectively.}
\label{fig:polymatroid-technologies}
\end{figure}

\paragraph{Individual capacities and regional quotas.}
With independent school capacities $c_a>0$, we have
$r(S)=\sum_{a\in S}c_a$ and $\del=\min_{a\in A}c_a$.
If the schools also face a district-wide enrollment quota $C$,
the rank function becomes
\begin{equation}\label{eq:district-rank}
 r(S)=\min\left\{C,\sum_{a\in S}c_a\right\}.
\end{equation}
A school's marginal capacity is then limited by the district
quota remaining after other schools reach their maximum collective
enrollment. More generally, quotas may be imposed at several
levels of an administrative hierarchy. If any two constrained
sets are disjoint or nested, the constraints are \emph{laminar}
and the resulting polytope is a polymatroid, integral when the
quotas are integers.

Figure~\ref{fig:polymatroid-technologies}(a) illustrates a district
with three schools, each with 100 seats, a shared quota of 150
for schools $a$ and $b$, and a district-wide quota of 220.
Although school $b$ can individually accommodate 100 students,
only 20 additional seats at $b$ are available once schools $a$
and $c$ are full. The minimum positive marginal capacity is thus
$\del=20$, attained at $r(\{a,b,c\})-r(\{a,c\})=20$.

\paragraph{Flexible capacity provision.}
Interdependence can also arise when the planner has not committed
resources to particular schools in advance. Suppose funding source
$k$ can finance $h_k$ seats, which can be distributed among a given
set of eligible schools. Let $\Gamma(S)$ denote the set of funding
sources accessible to at least one school in $S$. In the absence
of other capacity restrictions,
\begin{equation*}
 r(S)=\sum_{k\in\Gamma(S)}h_k.
\end{equation*}
This rank function is submodular: adding a school to a larger
set can bring in only a smaller or equal set of new funding sources.
A school's marginal capacity is the funding it brings that was not
already accessible to the other schools, measured in seats.

In Figure~\ref{fig:polymatroid-technologies}(b), two funding sources
finance 100 seats each across $\{a,b\}$ and $\{b,c\}$, respectively,
while a third finances 10 seats exclusively at $c$. The schools
individually have access to funding for 100, 200, and 110 seats.
Yet schools $a$ and $b$ already have access to 200 of the 210
available seats, so adding $c$ contributes only 10 seats.
Consequently, $\del=10$, despite the large capacities that each
school could provide on its own.

The two examples illustrate different sources of the same economic
problem. Regional quotas restrict the use of existing capacity,
whereas flexible funding allows the planner to direct resources
across schools. In both cases, it is possible for residual supply
to remain small even when standalone capacities are large.

\paragraph{Incentive guarantees.}
To understand the role of marginal capacity for incentives,
consider two aspects of an agent's utilities. For an agent with
at least one acceptable object, define
\[
 U_i=\max_{a\in A_i}\{u_i(a)-u_i(0)\},
 \qquad
 g_i=\min_{\substack{a,b\in A_i\cup\{0\}\\a\succ_i b}}
 \{u_i(a)-u_i(b)\}.
\]
The utility range $U_i$ measures the most the agent can gain
from receiving an object instead of the outside option. The
minimum utility gap $g_i$ measures the smallest utility loss
from choosing a strictly worse outcome, provided the forgone
outcome is acceptable. We call $U_i/g_i$ the agent's
\emph{utility dispersion}. This range-to-gap ratio is invariant
to positive affine transformations of utility. It is large when
the potential gains from improving assignment opportunities are
large relative to the utility cost of distorting choices.
For agents with no acceptable objects, utility dispersion is
defined to be zero: such agents cannot benefit from misreporting
under an SD-efficient mechanism.

\begin{theorem}
\label{thm:ip-sharp}
Under integral polymatroid constraints with minimum positive
marginal capacity $\del>0$, truthful reporting under GPS is
a weakly dominant strategy for any agent whose utility
dispersion satisfies
\begin{equation*}
    \frac{U_i}{g_i}\leq \del+1.
\end{equation*}
\end{theorem}

\edit{The proof also gives a bound on the gain from any unilateral misreport:
\begin{equation}\label{eq:ip-gain-bound}
    u_i(x'_i)-u_i(x_i)\leq
    \left[\frac{U_i}{\del+1}-g_i\right]_+.
\end{equation}
Both guarantees hold for every profile of other agents' preferences,
including profiles in which no two agents have the same ranking. They
permit arbitrary misreports, including changes in acceptability.}

\edit{GPS therefore satisfies eventual strategy-proofness under proportional
expansion of any integral polymatroid, even if the population and
preference profile change arbitrarily as supply expands.}
However, growth in individual capacities alone is not enough:
what matters is whether the minimum positive marginal capacity
also grows.

\noindent\textit{Comparison with \cite{kojimaManea2010}.}
Under independent object capacities, $\del$ is the minimum
positive object capacity, denoted by $m$. Our condition becomes
$m+1\geq U_i/g_i$. \citet{kojimaManea2010} establish a sufficient
condition of the form $m\geq\alpha D/d$, where
$\alpha\approx1.76322$ is the positive solution to
$\alpha\log\alpha=1$. Their utility range $D$ coincides with
$U_i$, but their minimum utility gap $d$ also includes comparisons
between the outside option and unacceptable objects, so $d\leq g_i$.
Our result thus improves their sufficient bound and is independent
of the utilities assigned to unacceptable objects. Moreover,
their two-object example establishes that PS can be manipulable
when $m+1<D/d$. Our bound closes this gap, with the same utility
ratio when all objects are acceptable. The following result goes
further: the threshold cannot be uniformly improved by replacing
PS with another efficient and envy-free mechanism.

\begin{theorem}[Sharpness of the incentive threshold]\label{thm:sharpness}
For every positive integer $m$ and every $\varepsilon>0$, there exist a
finite population and an integral polymatroid with $\del=m$ such that no
SD-efficient and SD-envy-free ordinal mechanism is strategy-proof on the
utility domain $U_i/g_i\leq m+1+\varepsilon$.\footnote{Strategy-proofness
on the utility domain $U_i/g_i\leq R$ requires truthful reporting to
maximize expected utility for every profile of utility representations
satisfying this bound for all agents, against any unilateral misreport
that admits a utility representation satisfying the same bound.}
This impossibility holds already under independent object capacities.
It also holds under laminar regional quotas with arbitrarily large
individual and regional capacities.
\end{theorem}

\begin{corollary}[Large capacities are insufficient]
\label{cor:nominal-capacities}
There exists a sequence of school assignment economies with laminar
regional quotas in which all individual and regional capacities grow
without bound, yet an applicant with fixed utilities can obtain a gain
from manipulation bounded away from zero under every SD-efficient and
SD-envy-free mechanism.
\end{corollary}

Together, the results identify the strongest uniform incentive
guarantee, based on minimum marginal capacity, that is compatible
with efficiency and envy-freeness across integral polymatroid
environments. This is a worst-case result: particular capacity
structures may admit stronger guarantees. From a market design
perspective, it gives the planner a criterion for assessing
capacity structures before observing agents' rankings. Section~5
develops the implications of this criterion for capacity and
resource design.

\FloatBarrier
\subsection{Why Large Marginal Capacities Strengthen Incentives}
\label{subsec:ip-proof}
\label{subsec:gps-market-proof}

Why does marginal capacity determine incentives? We develop a
market-equilibrium interpretation of GPS that separates two
effects of a misreport. By changing her report, an agent may
improve the assignment opportunities available to her, but she
must also distort the choices she makes from those opportunities.
The key question is how much an individual can improve the
opportunities she faces relative to the distortion of her own
choices.

\paragraph{GPS as a market equilibrium.}
Under GPS, let $\tau_a$ be the first time at which object $a$
becomes unavailable, with $\tau_a=1$ if it remains available until
the end. Define its \emph{exhaustion price} by
\begin{equation*}
    p_a=1-\tau_a,\qquad p_0=0.
\end{equation*}
An object that becomes unavailable earlier is more difficult to
obtain and therefore has a higher price. These prices are
allocation cutoffs, not monetary payments.

At any price vector $p\in[0,1]^A$, give agent $j$ an artificial
budget $B$ drawn uniformly from $[0,1]$. At a realized budget,
she chooses her most-preferred affordable outcome, including
the outside option. Write $d_j(p;\succ_j)$ for the resulting
lottery, called her \emph{uniform random demand}.
Drawing a GPS eating time $T$ uniformly from $[0,1]$ is equivalent
to drawing a budget $B=1-T$: an object is available at time $T$
precisely when it is affordable at budget $B$, apart from interval
endpoints. Hence, at exhaustion prices, the GPS lottery satisfies
$x_j=d_j(p;\succ_j)$.

A useful property of uniform random demand is that, for any
acceptable object $a$,
\begin{equation}\label{eq:urd-top-set}
    \sum_{b\succeq_j a}x_{jb}=1-\min_{b\succeq_j a}p_b,
\end{equation}
where $x_j=d_j(p;\succ_j)$. Receiving $a$ or something better
requires the budget to cover at least the cheapest object among
these outcomes. Thus, the probability of obtaining an outcome
in an upper contour set changes directly with its lowest price.

This demand-side interpretation of GPS applies to any
downward-closed feasibility polytope. What is special about
polymatroids is the supply side. The objects that become
unavailable by any given time form a tight rank set. As a result,
objects with higher prices receive priority in the allocation
of shared resources, consistent with the greedy property of
polymatroids. In particular, the aggregate GPS allocation $q$
satisfies
\[
    q\in\arg\max_{y\in P}p\cdot y.
\]
Thus, the exhaustion prices clear a pseudo-market in which
agents choose their most-preferred affordable objects and
the planner chooses revenue-maximizing feasible supply at the
same prices. The formal argument is given in
Lemma~\ref{lem:gps-tightness} in the appendix.

\begin{example}[School Choice with Regional Quota]
Consider two schools, $a$ and $c$, each with six seats, subject
to a regional quota of eight:
\begin{equation}\label{eq:ip-running-example}
    q_a\leq6,\qquad q_c\leq6,\qquad q_a+q_c\leq8.
\end{equation}
The minimum positive marginal capacity is $\del=2$. Nine
applicants accept only $a$, two accept only $c$, and agent $i$
ranks $c\succ_i a\succ_i0$, with utilities $4,3,0$.

Under truthful reporting, nine applicants eat $a$ and three eat
$c$. At time $2/3$, school $a$ fills and the regional quota binds,
so both schools become unavailable. The exhaustion prices are
$p_a=p_c=1/3$, and aggregate supply is $(q_a,q_c)=(6,2)$.
At these prices, agent $i$ chooses $c$ whenever $B\geq1/3$
and the outside option otherwise.

Suppose agent $i$ instead reports $a\succ'_i c\succ'_i0$.
School $a$ now fills at time $3/5$. At that time, the two
other consumers of $c$ have consumed $6/5$ seats. Agent $i$
joins them, and they exhaust the remaining $4/5$ units of
regional capacity at time $3/5+(4/5)/3=13/15$. The new prices are
\[
    p'_a=\frac25,\qquad p'_c=\frac{2}{15}.
\]
By ranking $a$ first, agent $i$ makes her favorite school $c$
cheaper. Yet supply at $c$ does not increase. Because $a$ now
has strict price priority, revenue maximization allocates six
seats to $a$ and the two remaining seats to $c$. The change in
prices must therefore be sustained by a change in demand, not
by an increase in supply.
\end{example}

\paragraph{The benefit and cost of manipulation.}
More generally, fix the reports of all other agents and let
$p,p'$ be the GPS prices before and after agent $i$ changes her
report from $\succ_i$ to $\succ'_i$. Consider three lotteries:
\begin{equation*}
\begin{aligned}
    x_j&=d_j(p;\succ_j),\\
    \widehat{x}_j&=d_j(p';\succ_j),\\
    x'_j&=d_j(p';\succ'_j),
\end{aligned}
\qquad j\in I,
\end{equation*}
where $\succ'_j=\succ_j$ for $j\ne i$. The lotteries $x$ and $x'$
are the actual allocations, while $\widehat{x}$ describes
counterfactual demand at the new prices if everyone retained
their original reports. This counterfactual demand need not
clear the market. In particular, $\widehat{x}_j=x'_j$ for every
$j\ne i$.

The gain from a misreport can be decomposed as
\[
 u_i(x'_i)-u_i(x_i)
=\underbrace{u_i(\widehat{x}_i)-u_i(x_i)}_{\text{benefit from changing prices}} 
\quad-\underbrace{[u_i(\widehat{x}_i)-u_i(x'_i)]}_{\text{cost of distorting choices at new prices}}.
\]
At fixed prices, truthful reporting is optimal: it gives the
agent her most-preferred affordable outcome at every budget.
Thus, the only possible benefit of manipulation comes from
changing prices, while the report itself entails a utility cost
whenever it changes the agent's choice at those prices.

Let
\[
    \eta=\max_{a\in A}[p_a-p'_a]_+
\]
denote the largest price reduction induced by the misreport.
To measure the extent to which the agent distorts her choices,
compare truthful and reported choices at the same budget
$B\sim U[0,1]$ and the new prices $p'$. Define
\begin{equation*}
    D_i=\Pr\left(\begin{array}{l}
        \text{the truthful choice is acceptable and}\\
        \text{differs from the choice under the misreport}
    \end{array}\right).
\end{equation*}
Acceptability is evaluated under the true ranking. We exclude
budgets at which the truthful choice is the outside option,
since choosing an unacceptable object instead may entail a
utility loss smaller than $g_i$.

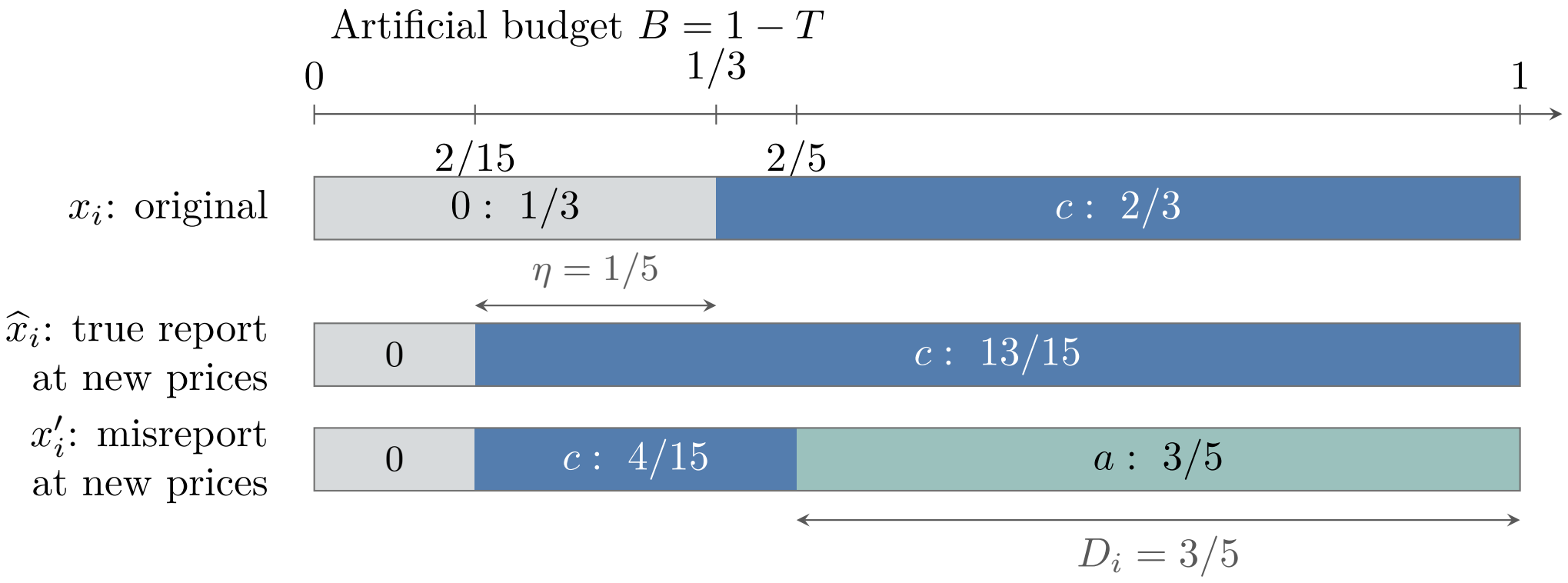
\begin{figure}[htbp]
\centering
\begin{tikzpicture}[x=0.64\linewidth,y=0.9cm,font=\small,>=stealth]
  \definecolor{budgetOutside}{RGB}{215,218,220}
  \definecolor{budgetA}{RGB}{155,193,189}
  \definecolor{budgetC}{RGB}{84,125,174}
  \node[anchor=west] at (0,5.05) {Artificial budget $B=1-T$};
  \draw[->,black!70] (0,4.23)--(1.035,4.23);
  \foreach \x in {0,0.133333,0.333333,0.4,1}
    \draw[black!65] (\x,4.13)--(\x,4.32);
  \node[above] at (0,4.32) {$0$};
  \node[above] at (1,4.32) {$1$};
  \node[below] at (0.133333,4.13) {$2/15$};
  \node[above] at (0.333333,4.32) {$1/3$};
  \node[below] at (0.4,4.13) {$2/5$};
  \node[anchor=east,align=right] at (-0.025,3.33) {$x_i$: original};
  \node[anchor=east,align=right] at (-0.025,1.93) {$\widehat{x}_i$: true report\\ at new prices};
  \node[anchor=east,align=right] at (-0.025,0.93) {$x'_i$: misreport\\ at new prices};
  \fill[budgetOutside] (0,3.03) rectangle (0.333333,3.63);
  \fill[budgetC] (0.333333,3.03) rectangle (1,3.63);
  \fill[budgetOutside] (0,1.63) rectangle (0.133333,2.23);
  \fill[budgetC] (0.133333,1.63) rectangle (1,2.23);
  \fill[budgetOutside] (0,0.63) rectangle (0.133333,1.23);
  \fill[budgetC] (0.133333,0.63) rectangle (0.4,1.23);
  \fill[budgetA] (0.4,0.63) rectangle (1,1.23);
  \foreach \y in {0.63,1.63,3.03}
    \draw[black!55] (0,\y) rectangle (1,{\y+0.6});
  \node at (0.166667,3.33) {$0:\ 1/3$};
  \node[text=white] at (0.666667,3.33) {$c:\ 2/3$};
  \node[font=\footnotesize] at (0.066667,1.93) {$0$};
  \node[text=white] at (0.566667,1.93) {$c:\ 13/15$};
  \node[font=\footnotesize] at (0.066667,0.93) {$0$};
  \node[text=white] at (0.266667,0.93) {$c:\ 4/15$};
  \node at (0.7,0.93) {$a:\ 3/5$};
  \draw[<->,black!65] (0.133333,2.40)--(0.333333,2.4)
    node[midway,above=0.1pt,font=\footnotesize] {$\eta=1/5$};
  \draw[<->,black!65] (0.4,0.35)--(1,0.35)
    node[midway,below] {$D_i=3/5$};
\end{tikzpicture}
\caption{At the new prices, truthful reporting would expand the budget
interval for $c$ by $\eta=1/5$. The misreport, however, replaces $c$
with $a$ at a fraction $D_i=3/5$ of the budgets.}
\label{fig:uniform-random-demand}
\end{figure}

In the running example, $\eta=1/5$. If agent $i$ could retain
her true ranking at the new prices, her probability of receiving
$c$ would rise from $2/3$ to $13/15$, a utility gain of $4/5$.
But her misreport replaces $c$ with $a$ whenever her budget is
at least $2/5$, so $D_i=3/5$. Since $u_i(c)-u_i(a)=1$, the utility
cost of distorting her choices is $3/5$. The net gain is therefore
$1/5$. Figure~\ref{fig:uniform-random-demand} illustrates these
two effects.

\begin{lemma}[Utility gain from misreporting]
\label{lem:ube-utility-decomposition}
For any two price vectors $p,p'\in[0,1]^A$ and any misreport by
an agent with a nonempty acceptable set,
\begin{equation*}
    u_i(x'_i)-u_i(x_i)\leq U_i\eta-g_iD_i.
\end{equation*}
\end{lemma}

Since no price falls by more than $\eta$, \eqref{eq:urd-top-set}
implies that the probability of receiving any acceptable object
or something better can increase by at most $\eta$. The potential
benefit from changing prices is therefore at most $U_i\eta$.
At the new prices, each choice distortion counted by $D_i$
entails a utility loss of at least $g_i$. Both bounds hold with
equality in our example. The argument uses only uniform random
demand, not the structure of feasible supply. The formal proof
is given in Appendix~\ref{app:ip-proofs}.

\paragraph{How marginal capacity disciplines price changes.}
The preceding lemma identifies the potential benefit and cost
of manipulation. The remaining question is how much an agent
can lower prices by distorting her own demand. This is where
the structure of supply matters.

Return to the running example. At the lower price of $c$,
each of its three original consumers, holding her ranking fixed,
increases her demand from $2/3$ to $13/15$. Counterfactual demand
for $c$ is therefore $13/5$, an increase of $3\eta=3/5$.
Supply at $c$, however, remains two because the school has
lost price priority to $a$. To restore market clearing,
the deviating applicant must offset the entire increase
in demand through her change in report:
\[
    3\eta=\frac{13}{5}-2
    =\widehat{x}_{ic}-x'_{ic}=D_i=\frac35.
\]
The number three is not incidental. At a positive price,
each consumer receives strictly less than one unit of $c$.
Filling two units of residual capacity therefore requires
at least three consumers. The following lemma generalizes
this argument.

\begin{lemma}[Price reductions and marginal capacity]
\label{lem:ip-price}
Under integral polymatroid constraints with $P\ne\{0\}$, a
unilateral misreport in GPS satisfies
\begin{equation}\label{eq:ip-intuition-price}
    (\del+1)\eta\leq D_i.
\end{equation}
\end{lemma}

The key idea is to separate the effect of a misreport on
prices from its direct effect on the deviating agent's demand.
Suppose we can identify a group of objects $G$ whose prices
fall by $\eta$ but whose aggregate supply cannot increase.
If all other prices remain unchanged, each original consumer
of $G$ demands an additional $\eta$ units of the group.
This includes the deviating agent herself when evaluated
at her original ranking. If the group originally receives
at least $\del$ units of supply at a positive price,
it must have at least $\del+1$ consumers. The resulting
increase in aggregate demand is therefore at least
$(\del+1)\eta$.

Since supply cannot increase, this additional demand must
be offset entirely by the deviating agent's change in report.
Market clearing thus requires
\[
    (\del+1)\eta
    \leq \widehat{x}_i(G)-x'_i(G)
    \leq D_i.
\]

\edit{A misreport generally changes several prices at once. To account for
substitution, the proof in Appendix~\ref{app:ip-proofs} selects disjoint
groups of objects with successively higher original prices and smaller
price reductions, $\eta=\eta_1>\eta_2>\cdots>\eta_L>\eta_{L+1}=0$.
Greedy supply ensures that each group receives at least $\del$ units
originally and cannot receive more after the misreport. Each original
consumer of group $G_k$ increases her demand for the group by at least
$\eta_k-\eta_{k+1}$, since the prices of preferred alternatives that
could draw her away fall by at most $\eta_{k+1}$. Market clearing gives
\[
 (\del+1)(\eta_k-\eta_{k+1})
 \leq \widehat{x}_i(G_k)-x'_i(G_k).
\]
Summing over the groups telescopes the price reductions to $\eta$.
The net withdrawal of demand from their union cannot exceed $D_i$,
which proves \eqref{eq:ip-intuition-price}.}


\begin{proof}[Proof of the GPS incentive bound in Theorem~\ref{thm:ip-sharp}]
An agent with no acceptable objects cannot gain from misreporting.
Otherwise, combining Lemmas~\ref{lem:ube-utility-decomposition}
and~\ref{lem:ip-price} yields
\[
    u_i(x'_i)-u_i(x_i)
    \leq U_i\eta-g_iD_i
    \leq D_i\left(\frac{U_i}{\del+1}-g_i\right).
\]
\edit{Since $D_i\in[0,1]$, this proves \eqref{eq:ip-gain-bound}.
In particular, truthful reporting is a weakly dominant strategy
whenever $\del+1\geq U_i/g_i$.}
\end{proof}

The reason why truthful reporting becomes exactly optimal, rather than approximately optimal, is now transparent. Increasing marginal
capacity reduces the benefit of influencing prices relative to
the utility cost of distorting choices. Once capacity is large
enough, no demand distortion, however small, can generate a
positive net gain.

\FloatBarrier
\subsection{Sharpness of the Incentive Guarantee}
\label{sec:impossibility}

The preceding analysis shows how large marginal capacities
discipline manipulation under GPS. Can a different allocation
mechanism provide stronger incentive guarantees when marginal
capacity is small? The difficulty is that efficiency and
envy-freeness can force a particular response to an individual
report. In the following construction, a flexible applicant
can increase the amount of capacity allocated to applicants
who accept both schools. Because this capacity is shared among
only a few flexible applicants, the deviator captures a substantial
fraction of the benefit.

Keep the two schools and the regional quota in
\eqref{eq:ip-running-example}, but consider the following
preference profile:
\[
\begin{array}{lcl}
\hline
\text{Applicants} & \text{Preferences} &\\
\hline
14\text{ applicants} & a\succ 0 &\\
1\text{ applicant} & a\succ c\succ 0 &\\
1\text{ applicant} & c\succ a\succ 0 &\\
\text{Agent }i & c\succ_i a\succ_i 0 &
                   \;\longrightarrow\;
                   a\succ'_i c\succ'_i 0\\
\hline
\end{array}
\]
As before, agent $i$ has utilities $4,3,0$ for $c,a,0$,
respectively. She considers reversing the ranking of the two
schools while everyone else reports truthfully.

At either profile, SD-efficiency requires school $a$ to fill.
If the regional quota is slack, an applicant who accepts only
$a$ can receive more of it. If the quota binds before $a$ fills,
more than two units of $c$ must have been allocated. Since at
most two applicants rank $c$ first, some applicant who prefers
$a$ to $c$ can be given $a$ instead of $c$. Both possibilities
contradict SD-efficiency.

SD-envy-freeness requires all applicants ranking $a$ first to
receive the same probability of $a$. It also requires all
applicants accepting both schools to receive the same total
probability of attending a school. Together with SD-efficiency,
these conditions force the two residual seats at $c$ to be
allocated and rule out assignments of $a$ to applicants who
rank $c$ first. The general argument is given in
Appendix~\ref{app:ip-proofs}.

Under truthful reporting, each of the fifteen applicants who
rank $a$ first receives $6/15=2/5$ of $a$. The three flexible
applicants therefore share $2+2/5$ seats and each receives an
assignment probability of $4/5$. By ranking $a$ first, agent
$i$ becomes the second flexible applicant entitled to an
equal share of school $a$ with the applicants who accept only
that school. Although the individual share falls to $6/16=3/8$,
the flexible applicants collectively obtain more of school $a$.
They now share $2+2(3/8)$ seats, increasing each one's probability
of assignment to $11/12$.

Agent $i$'s lotteries are consequently pinned down as follows:
\[
\begin{array}{c|ccc|c}
  &c&a&0&\Pr(\text{some school})\\ \hline
  \text{Truthful}&4/5&0&1/5&4/5\\[2pt]
  \text{Misreport}&13/24&3/8&1/12&11/12
\end{array}
\]
Her report raises the probability of attending some school at
the cost of receiving her second choice with probability $3/8$.
Her utility gain is
\[
    4\left(\frac{11}{12}-\frac45\right)-\frac38
    =\frac{11}{120}>0.
\]
The gain does not arise from a particular rule for resolving
competition. It follows from the allocation requirements imposed
by SD-efficiency and SD-envy-freeness alone.

\paragraph{The general construction.}
The preceding example extends to arbitrary minimum marginal
capacity $\del=m$. Give both schools individual capacities $M$
and a regional quota $M+m$, where $M>m\geq1$ are integers.
Consider $N$ applicants accepting only $a$ and $m+1$ flexible
applicants, of whom one ranks $a$ first and the remaining $m$,
including agent $i$, rank $c$ first.

For utilities $m+1+\varepsilon,m+\varepsilon,0$ for $c,a,0$,
respectively, SD-efficiency and SD-envy-freeness imply that
agent $i$ gains from reversing her ranking by
\begin{equation}\label{eq:ip-sharp-gain}
    \frac{M[\varepsilon N-(m+1)]}{(N+2)(N+1)(m+1)}.
\end{equation}
For any $\varepsilon>0$, this gain is positive for sufficiently
large $N$. Since $U_i/g_i=m+1+\varepsilon$, the threshold
$\del+1$ cannot be uniformly improved. The same construction
works with independent capacities $M$ at $a$ and $m$ at $c$,
establishing sharpness even in the classical assignment model.
The proof is given in Appendix~\ref{app:ip-proofs}.

More importantly, fix $m$ and $\varepsilon$, let $M$ grow,
and set $N=3M$. Under the regional quota, all individual
and regional capacities diverge, yet the gain from manipulation
converges to $\varepsilon/[3(m+1)]>0$.
The benefit of manipulation is shared among only $m+1$
flexible applicants, regardless of the overall size of the
market. A small marginal capacity thus sustains a thin market
within an otherwise large system.

\Xomit{
\paragraph{Beyond polymatroids.}
The positive result relies on two complementary forces: large
marginal capacities generate competition, and greedy supply
prevents the planner from accommodating the additional demand
for the selected groups by increasing their supply. Beyond
polymatroids, however, supply can respond differently to changes
in relative prices, and GPS exhaustion prices need not support
revenue-maximizing supply. The next section examines whether
another allocation mechanism can translate the structure of
shared resources into uniform incentive guarantees.
}
\FloatBarrier

\section{Beyond Polymatroids: Geometry and Mechanism Choice}
\label{sec:mechanism}\label{sec:general-polytope}

Under polymatroid constraints, large marginal capacities generate
competition, and greedy supply limits the ability of the planner to
\edit{accommodate additional demand. GPS therefore satisfies eventual
strategy-proofness under proportional expansion of an integral polymatroid.}

Beyond polymatroids, the greedy argument no longer applies. An
individual report can influence not only who receives an object but
also which objects are supplied. The resulting incentive failure may
be a limitation of the eating procedure, or it may be inherent in the
resource technology. The equilibrium interpretation of PS allows us
to distinguish between these two problems.

\subsection{Two sources of incentive failure}
\label{subsec:gps-failure}

\begin{example}[Daycare]
Consider a daycare system offering full-day care ($a$), morning-only
care ($b$), and afternoon-only care ($c$). A fourth program, $d$, is a
plentiful fallback at another center, distinct from the outside option
of receiving no assignment. Full-day care uses one place in each
staffing period, whereas half-day care uses only one. With morning
and afternoon capacities $C_M$ and $C_A$ and fallback capacity $C_d$,
aggregate feasibility requires
\begin{equation*}
 q_a+q_b\leq C_M,\qquad q_a+q_c\leq C_A,\qquad q_d\leq C_d.
\end{equation*}
\end{example}
Reducing full-day provision by one unit can release enough resources
to provide one additional place in each half-day program. This
possibility of substituting two assignments for one distinguishes
the technology from a polymatroid. We use the same technology with
two different capacity structures to illustrate the two sources of
incentive failure. Throughout this section, SD-efficiency is defined
relative to ex-ante aggregate feasibility.\footnote{For the daycare
constraints with integer capacities, every ex-ante feasible allocation
can be implemented preserving individual assignment probabilities and
exceeding each resource capacity by at most one unit in every
realization. Indeed, a lottery over deterministic assignments can
round each aggregate object allocation to its adjacent integers,
by integrality of the corresponding bipartite assignment polytope
with lower and upper object quotas. Each staffing constraint contains
two such rounded quantities, so any violation is strictly less than
two and hence at most one. We discuss exact ex-post feasibility
further in Section~\ref{subsec:staffing-design}.}

\paragraph{Unequal staffing capacities: failure of the eating procedure.}

Let $N$ be a positive multiple of three and set
\begin{equation}\label{eq:separation-polytope}
 P_N=\{q\geq0:q_a+q_b\leq 2N/3,\quad
 q_a+q_c\leq N/3,\quad q_d\leq2N\}.
\end{equation}
There are $2N$ families with the following rankings:
\begin{center}
\begin{tabular}{lc}
\toprule
Preference ranking & Number of families\\
\midrule
$b\succ d\succ a\succ c\succ0$ & $N$\\
$a\succ d\succ b\succ c\succ0$ & $N-1$\\
$a\succ c\succ b\succ d\succ0$ & $1$ (family $i$)\\
\bottomrule
\end{tabular}
\end{center}

Under truthful reporting, morning capacity is consumed at rate
$2N$ and afternoon capacity at rate $N$. Both are exhausted at time
$1/3$, after which all families switch to $d$. Family $i$ therefore
receives the lottery $\frac13 a+\frac23 d$.

Suppose family $i$ instead reports
$b\succ'_i c\succ'_i a\succ'_i d\succ'_i0$.
Morning capacity is still exhausted at time $1/3$, but afternoon
capacity has been consumed at rate $N-1$, leaving $1/3$ of a unit
available. All other families switch to $d$, leaving family $i$ alone
to consume this remaining capacity. Her lottery becomes
$\frac13 b+\frac13 c+\frac13 d$. For the utility representation
\[
 (u_i(a),u_i(b),u_i(c),u_i(d),u_i(0))
 =\left(1,\frac12,\frac34,\frac1{16},0\right),
\]
the expected-utility gain from misreporting is
$ \frac7{16}-\frac38=\frac1{16}$,
independently of $N$.

\begin{proposition}[Failure of GPS beyond polymatroids]
\label{prop:gps-failure}
For the daycare polytope $P_3$ defined in
\edit{\eqref{eq:separation-polytope}, GPS does not satisfy eventual
strategy-proofness under proportional expansion of $P_3$.}
At every scale, a family can gain $1/16$ from misreporting
under a fixed utility representation of range one.
This holds even when all objects are acceptable.
\end{proposition}

Under truthful reporting, all three daycare programs have the
same exhaustion price, $p_a=p_b=p_c=2/3$. By changing the order
in which resources are exhausted, a single family can release
afternoon capacity for which she faces no competition, lowering
$p_c$ from $2/3$ to $1/3$ without changing $p_a$ or $p_b$.
Competition for full-day and morning care therefore does not
limit her ability to influence the price of afternoon care,
even under proportional capacity expansion.

The problem is that GPS exhaustion prices need not reflect
the opportunity cost of supplying different programs.
Each full-day place uses the same staffing resources as
one morning and one afternoon place combined. As we show
below, under appropriately normalized equilibrium prices,
revenue maximization requires $p_a=p_b+p_c$ whenever full-day
care is supplied. A reduction in the price of afternoon care
must then be accompanied by a reduction in the price of
full-day care or an increase in the price of morning care.
Competition for these programs thus helps discipline price
changes in a program with little or no existing demand.
For this same resource structure, the equilibrium approach
restores uniform incentive guarantees.

\paragraph{Equal staffing capacities: a mechanism-independent impossibility.}
\label{subsec:general-impossibility}

The previous example shows that GPS can remain manipulable
even when competition for existing programs is substantial.
We now identify a supply structure under which the incentive
problem is not specific to GPS.

Consider a daycare system with equal morning and afternoon
staffing capacities. Balanced staffing represents a knife-edge
condition on the supply side: full-day care alone can exhaust
both staffing resources, and reducing full-day provision
simultaneously creates capacity for two previously unsupplied
programs. A family may benefit from inducing such a change
in the composition of supply. The loss of full-day provision
is dispersed across many families, while the benefits of the
newly available half-day places can be concentrated on the
family inducing the change. Expanding staffing capacities
proportionally does not eliminate this asymmetry.

The following result shows that this incentive problem is
unavoidable under SD-efficiency and SD-envy-freeness.

\begin{theorem}[\edit{Limits of eventual strategy-proofness}]
\label{thm:general-impossibility}
Consider the integral packing polytope
\begin{equation*}
 P=\{q\geq0:q_a+q_b\leq1,\quad q_a+q_c\leq1,
                 \quad q_d\leq6\}.
\end{equation*}
No SD-efficient and SD-envy-free ordinal mechanism satisfies
\edit{eventual strategy-proofness under proportional expansion of $P$.}

Specifically, for every such mechanism and every $k\geq2$,
there exists a preference profile at which a family can gain
more than $1/16$ from misreporting, under one of two fixed
utility representations of range one.
This holds even when all objects are acceptable.
\end{theorem}

To understand the economic mechanism, let $K\geq2$ denote
the common staffing capacity. Consider $2K$ background families
with ranking $a\succ d\succ b\succ c\succ0$ and one distinguished
family $i$ whose ranking can be one of the following:
\[
\begin{array}{ccl}
 R&:&a\succ b\succ d\succ c\succ0,\\
 S&:&a\succ b\succ c\succ d\succ0,\\
 T&:&b\succ a\succ c\succ d\succ0.
\end{array}
\]
The background families prefer the plentiful fallback program
to either half-day program. Thus, any half-day capacity made
available can benefit only the distinguished family.

\edit{Under $R$, efficiency requires that all staffing resources be used
for full-day care, and envy-freeness gives each family probability
$K/n$ of receiving it, where $n=2K+1$. Under $S$, the mechanism may
replace $t$ units of full-day care with $t$ units of each half-day
program. Envy-freeness spreads the reduction in full-day care across
all $n$ families, while the distinguished family receives both new
supplies in their entirety.

If $t$ is large, a family with true ranking $R$ can gain by reporting
$S$: she obtains morning care by overstating her willingness to accept
afternoon care. If $t$ is small, a family with true ranking $S$ can
gain by reporting $T$, which forces the mechanism to give her substantial
access to morning and afternoon care. The mechanism cannot avoid both
incentives at once. Appendix~\ref{app:general-impossibility} shows that
for two fixed utility representations, at least one gain exceeds
$1/16$ at every scale $K\geq2$.}

The source of the impossibility is the simultaneous creation
of two supply opportunities for which there is no existing
competition. With equal staffing capacities, this feature
persists under proportional capacity expansion. With unequal
staffing capacities, by contrast, reducing full-day provision
expands an existing supply opportunity while introducing only
one new program. As we show next, an equilibrium mechanism
can exploit this difference to restore uniform incentive
guarantees.

The two examples thus point to different interventions:
changing the allocation mechanism and redesigning the
structure of supply.

\FloatBarrier
\subsection{Uniform-Budget Equilibrium: Pricing Opportunity Costs}
\label{subsec:equilibrium}\label{subsec:ube-ps}

The market interpretation of GPS in Section~\ref{subsec:gps-market-proof}
suggests retaining its demand structure while allowing supply to adjust
in response to scarcity prices. Recall that at prices $p\in[0,1]^A$,
each agent $j$ draws an artificial budget $B\sim U[0,1]$ and chooses
her most-preferred affordable outcome, with $p_0=0$. Let
$d_j(p;\succ_j)$ denote the resulting lottery. For each acceptable
object $a$, the probability of receiving it is the length of the
budget interval in which it is affordable but no better object is:
\begin{equation}\label{eq:ube-demand}
 d_{ja}(p;\succ_j)=
 \left[\min\bigl(\{1\}\cup\{p_b:b\succ_j a\}\bigr)-p_a\right]_+,
\end{equation}
where $[z]_+=\max\{z,0\}$. Unacceptable objects receive zero
probability.

On the supply side, define
\begin{equation*}
 S_P(p)=\arg\max_{y\in P}p\cdot y.
\end{equation*}
Revenue maximization is not a separate welfare objective. It ensures
that the prices guiding individual choices also reflect the
opportunity cost of competing uses of resources. No money changes
hands.

\begin{definition}[Uniform-budget equilibrium]\label{def:ube-eq}
A \emph{uniform-budget equilibrium} (UBE) is a price vector
$p\in[0,1]^A$ and an allocation $x$ satisfying
\[
    x_j=d_j(p;\succ_j)\quad(j\in I),
    \qquad q(x)\in S_P(p).
\]
\end{definition}

\paragraph{Opportunity costs and resource shadow prices.}
The supply-side optimization in UBE ensures that prices
reflect the opportunity cost of using shared resources.
If $P=\{q\geq0:Bq\leq c\}$, linear programming duality
gives nonnegative resource shadow prices $\lambda$ such that
\[
    p_a\leq(B^\top\lambda)_a,\qquad
    p_a=(B^\top\lambda)_a\quad\text{if }q_a>0,
\]
where $\lambda_j>0$ only if resource constraint $j$ binds.
Thus, the price of each supplied object equals the total
shadow value of the resources it uses.

Without loss of generality, we may choose supporting prices
satisfying
\begin{equation}\label{eq:ube-shadow-prices}
    p_a=\min\{1,(B^\top\lambda)_a\}.
\end{equation}
Indeed, raising the price of an unsupplied object to its
resource shadow cost, capped at one, changes neither
individual demand nor supplier optimality.

Return to the daycare example in which GPS fails to provide
uniform incentives. Since full-day care uses both staffing
resources, while each half-day program uses only one,
\eqref{eq:ube-shadow-prices} implies
\[
    p_a=\min\{1,p_b+p_c\}.
\]
Moreover, a positive price of either half-day program implies
that the corresponding staffing constraint binds.

Recall that morning and afternoon staffing capacities are
$2N/3$ and $N/3$, respectively. Since the plentiful fallback
has zero price, only the distinguished family can demand
afternoon care. Hence, regardless of her report,
\[
    q_a=N(1-p_a)+O(1),\qquad
    q_b=N(1-p_b)+O(1),\qquad q_c\leq1.
\]
Morning care must have a positive price, since its demand
at price zero exceeds morning staffing capacity.
If $p_c>0$, both staffing constraints bind, giving
$q_a=N/3+O(1)$ and $q_b=N/3+O(1)$.
If $p_c=0$, then $p_a=p_b$, and market clearing for morning
staffing gives the same conclusion. In either case,
\[
    p_a=\frac23+O(1/N),\qquad
    p_b=\frac23+O(1/N),\qquad
    p_c=O(1/N).
\]

Under GPS, the distinguished family can substantially lower the price of
afternoon care without affecting the prices of the other
two programs. Under UBE, the opportunity-cost relationship
ties the price of afternoon care to the prices of full-day
and morning care, both of which face substantial competition.
Consequently, any misreport by this family induces price
changes of at most order $1/N$.

Opportunity-cost pricing thus transmits competitive
discipline from programs with substantial demand to those
with little or no demand. As we show below, this property
can restore exact truthfulness.

\subsubsection*{Welfare, Existence and Uniqueness}
\label{subsec:ube-convex}
\edit{The welfare properties of UBE follow from its common prices and
revenue-maximizing supply. We then establish existence and uniqueness
of the equilibrium allocation and characterize it by a convex
quadratic program.}

\begin{proposition}[Welfare properties of UBE]
\label{prop:ube-welfare}
Every UBE allocation is SD-efficient and SD-envy-free.
\end{proposition}

\begin{proof}
At any given budget, each agent weakly prefers her own choice to
that of any other agent, since they face the same prices. Integrating
over budgets establishes SD-envy-freeness.

For efficiency, suppose a feasible allocation $y$ SD-dominates $x$.
The chosen outcome under $x_i$ improves weakly with the budget.
By stochastic dominance, we can therefore couple $y_i$ with $x_i$
using the same budget draw $B$ so that their realizations satisfy
$b_i(B)\succeq_i a_i(B)$, with strict preference with positive
probability for some agent. Whenever $b_i(B)\succ_i a_i(B)$,
optimal choice under $x_i$ implies
\[
    p_{b_i(B)}>B\geq p_{a_i(B)}.
\]
Taking expectations and summing over agents gives
$p\cdot q(y)>p\cdot q(x)$, contradicting supplier optimality.
\end{proof}

\begin{theorem}[Existence and uniqueness]
\label{thm:ube-main}
For every profile of strict preferences and every nonempty,
compact, convex, downward-closed feasible set $P$, a
uniform-budget equilibrium exists. All equilibria induce
the same allocation, although equilibrium prices need
not be unique.
\end{theorem}

Existence follows from continuity of uniform random demand and a
fixed-point argument. The key to uniqueness is that demand and
supply respond to price changes in opposite directions.

Our notion of UBE is related to a strand of the literature
that studies how income heterogeneity can generate monotonic
market demand \citep{hildenbrand1983law,quah1997law}.
In our setting, the uniform distribution of artificial budgets
yields a quantitative law of demand that holds even at the
individual level. To see the intuition, consider an agent
who accepts only one object. At price $p$, her demand is
$1-p$, so a reduction in price translates one-for-one into
an increase in demand.

\edit{A quantitative law of demand also holds with multiple objects,
including when agents substitute across objects. For any two price vectors}
$p,p'\in[0,1]^A$ and any fixed ordinal ranking of agent $i$,
uniform random demand satisfies
\[
    -(p-p')\cdot(d_i(p,\succ_i)-d_i(p',\succ_i))
    \geq\frac12\|d_i(p,\succ_i)-d_i(p',\succ_i)\|_2^2,
\]
where we suppress the preference argument of demand and the norm
includes the outside option, whose price is zero.
This inequality follows from the uniform-budget demand formula:
the probability of receiving an object or something better is
one minus the lowest price among those objects.
We refer to this inequality as the \emph{quadratic law of demand}.
It not only establishes that demand is downward-sloping in a
multidimensional sense, but also provides a quantitative
relationship between changes in prices and changes in demand.

On the supply side, revenue maximization implies the standard
law of supply \citep{mascolell1995microeconomic}.
Let $q$ and $q'$ be revenue-maximizing aggregate supplies at
prices $p$ and $p'$, respectively. Optimality implies
$p\cdot q\geq p\cdot q'$ and $p'\cdot q'\geq p'\cdot q$.
Adding these inequalities gives
\[
    (p-p')\cdot(q-q')\geq0.
\]

Together, the two laws immediately imply uniqueness of the
equilibrium allocation. If $(p,x)$ and $(p',x')$ are two
equilibria, market clearing gives
\[
    0\leq(p-p')\cdot\bigl(q(x)-q(x')\bigr)
    \leq-\frac12\sum_{i\in I}\|x_i-x_i'\|_2^2.
\]
Hence $x=x'$.

The formal proof is given in Appendix~\ref{app:unique}, which
also characterizes the equilibrium allocation as the unique
solution of a convex optimization problem. With an explicit
packing representation of supply, this problem takes the form
of a compact convex quadratic program, providing a tractable
way to compute equilibrium allocations. Beyond uniqueness,
the quadratic law of demand plays a central role in our
incentive analysis: it allows us to quantify the competitive
forces that discipline equilibrium price changes.

\FloatBarrier
\subsection{\edit{Resource geometry and eventual strategy-proofness}}
\label{subsec:ube-geometry}\label{subsec:ube-classes}

We now return to the impossibility result for balanced daycare
staffing. The underlying difficulty is that an individual report
can influence not only who receives an object but also which
objects are supplied. When a small reduction in existing supply
simultaneously creates several new supply opportunities, an
individual can capture the benefits of the new supply while
sharing its cost with many other agents. Balanced staffing
exhibits precisely this feature; a staffing imbalance removes it.
We identify a general geometric condition that rules out this
source of manipulation.

\begin{definition}[One-at-a-time activation]
\label{def:ube-edge}
A polytope satisfies the \emph{edge condition} if, for every
oriented edge $(v,w)$,
\begin{equation}\tag{E}\label{eq:ube-edge}
    |\{a\in A:v_a=0,\ w_a>0\}|\leq1.
\end{equation}
\end{definition}

An edge represents an elementary change in the composition of
supply. The condition allows several existing quantities to
change simultaneously but permits at most one previously
unsupplied object to enter along an edge.

Figure~\ref{fig:daycare-polytope-edges} illustrates the distinction.
With equal staffing capacities $K$, the edge from $(K,0,0)$ to
$(0,K,K)$ introduces both half-day programs. If morning capacity
instead equals $K+s$, with $s>0$, the corresponding edge runs from
$(K,s,0)$ to $(0,K+s,K)$. Morning care is already supplied, so only
afternoon care enters. The unequal-staffing polytope satisfies
condition~\eqref{eq:ube-edge}.

\begin{figure}[!htbp]
\centering

\begin{minipage}[t]{0.48\textwidth}
\centering
\textbf{Equal staffing capacities}
\[
\begin{aligned}
 q_a+q_b&\leq K,\\
 q_a+q_c&\leq K.
\end{aligned}
\]

\begin{tikzpicture}[
 x={(-1.0cm,-0.8cm)},
 y={(1.6cm,0cm)},
 z={(0cm,1.6cm)},
 font=\small
]

\coordinate (O) at (0,0,0);
\coordinate (A) at (1,0,0);
\coordinate (B) at (0,1,0);
\coordinate (C) at (0,0,1);
\coordinate (D) at (0,1,1);

\draw[->,black!70] (O)--(1.65,0,0) node[left] {$q_a$};
\draw[->,black!70] (O)--(0,1.65,0) node[right] {$q_b$};
\draw[->,black!70] (O)--(0,0,1.55) node[above] {$q_c$};

\fill[blue!12] (A)--(B)--(D)--cycle;
\fill[orange!15] (A)--(C)--(D)--cycle;

\draw[dashed,black!40] (O)--(A);
\draw[dashed,black!40] (O)--(B);
\draw[dashed,black!40] (O)--(C);

\draw[black!75,thick] (A)--(B)--(D)--(C)--(A);

\draw[->,blue!70!black,very thick] (A)--(D);

\foreach \v in {O,A,B,C,D}
  \fill[black] (\v) circle (1.3pt);

\node[below right] at (A) {$(K,0,0)$};
\node[above right] at (D) {$(0,K,K)$};
\node[above left] at (O) {$0$};

\end{tikzpicture}

\medskip
\small
Both $b$ and $c$ enter along the highlighted edge.

\textbf{Condition \eqref{eq:ube-edge} fails.}
\end{minipage}
\hfill
\begin{minipage}[t]{0.48\textwidth}
\centering
\textbf{Unequal staffing capacities}
\[
\begin{aligned}
 q_a+q_b&\leq 2K,\\
 q_a+q_c&\leq K.
\end{aligned}
\]

\begin{tikzpicture}[
 x={(-1.0cm,-0.8cm)},
 y={(1.6cm,0cm)},
 z={(0cm,1.6cm)},
 font=\small
]

\coordinate (O) at (0,0,0);
\coordinate (A) at (1,0,0);
\coordinate (B) at (0,2,0);
\coordinate (C) at (0,0,1);
\coordinate (D) at (0,2,1);
\coordinate (F) at (1,1,0);

\draw[->,black!70] (O)--(1.65,0,0) node[left] {$q_a$};
\draw[->,black!70] (O)--(0,2.45,0) node[right] {$q_b$};
\draw[->,black!70] (O)--(0,0,1.55) node[above] {$q_c$};

\fill[blue!12] (F)--(B)--(D)--cycle;
\fill[orange!15] (A)--(F)--(D)--(C)--cycle;

\draw[dashed,black!40] (O)--(A);
\draw[dashed,black!40] (O)--(B);
\draw[dashed,black!40] (O)--(C);

\draw[black!75,thick] (A)--(F)--(B)--(D)--(C)--(A);

\draw[->,blue!70!black,very thick] (F)--(D);

\foreach \v in {O,A,B,C,D,F}
  \fill[black] (\v) circle (1.3pt);

\node[below] at (F) {$(K,K,0)$};
\node[above right] at (D) {$(0,2K,K)$};
\node[above left] at (O) {$0$};

\end{tikzpicture}

\medskip
\small
Only $c$ enters along the highlighted edge.

\textbf{Condition \eqref{eq:ube-edge} holds.}
\end{minipage}

\caption{The staffing polytopes under equal and unequal capacities.
The three axes represent full-day care ($q_a$), morning-only care
($q_b$), and afternoon-only care ($q_c$), respectively.
All quantities are nonnegative, and the fallback constraint
$q_d\leq6K$ is omitted from both panels.
The shaded faces represent the two staffing constraints.
With equal capacities, both half-day programs enter along the
highlighted edge. With unequal capacities, morning care is
already supplied at the starting vertex, so only afternoon care
enters.}
\label{fig:daycare-polytope-edges}
\end{figure}

Polymatroids satisfy condition~\eqref{eq:ube-edge} by their
exchange structure: every edge is parallel to a coordinate
direction $e_a$ or an exchange direction $e_a-e_b$
\citep{Fujishige2005,Schrijver2003}. \edit{One-at-a-time activation is less restrictive. As shown in
Appendix~\ref{app:general-geometry-scope}, for a bounded, full-dimensional packing
polytope $P=\{q\geq0:Bq\leq c\}$, almost every positive perturbation of
$c$ in an arbitrarily small neighborhood produces a simple polytope and
hence satisfies condition~\eqref{eq:ube-edge}. This changes capacities
without changing the resource requirements of the objects. The result
establishes eventual strategy-proofness after scaling the perturbed
polytope; it does not by itself bound the scale needed or guarantee
truthfulness at current capacities. Section~\ref{sec:capacity-design}
derives a finite-market bound for staffing flexibility.}

\begin{theorem}[\edit{Eventual strategy-proofness under UBE}]
\label{thm:ube-polytope-sp}
For every downward-closed polytope $P$ satisfying
\edit{condition~\eqref{eq:ube-edge}, UBE satisfies eventual
strategy-proofness under proportional expansion of $P$.}
\end{theorem}

\edit{In particular, UBE satisfies eventual strategy-proofness under the}
unequal-staffing technology in Proposition~\ref{prop:gps-failure},
for which GPS remains manipulable at every scale.
\paragraph{Why the incentive guarantee holds.}
The key to the incentive guarantee under UBE is that
opportunity-cost pricing extends the competitive discipline
of existing supply to objects with little or no demand.
As in the polymatroid case, an agent may benefit from
changing equilibrium prices but incurs a utility cost
from distorting her own demand. We show how revenue
maximization, together with one-at-a-time activation,
limits the price changes that an agent can induce through
a given distortion of her demand.

Let $p,p'$ be supporting equilibrium prices before and after a
misreport, and let $\eta=\max_{a\in A}(p_a-p'_a)_+$.
In Section~\ref{sec:polymatroid}, it suffices to measure demand
distortion by the probability that an agent gives up a truly
acceptable object. Beyond polymatroids, however, an agent may
also influence equilibrium prices by inflating her demand for
unacceptable objects, even at budgets at which she would
otherwise choose the outside option. Our measure of demand
distortion must therefore account for these changes as well.

Let $D_i^{\mathrm{all}}$ denote the probability that the agent's
truthful and reported choices differ at the new prices, evaluated
at the same budget. To account for the utility cost of choosing
an unacceptable object, we also extend the minimum utility gap:
\begin{equation}\label{eq:extended-utility-gap}
    \bar g_i=\min_{\substack{a,b\in A\cup\{0\}\\
                    a\succ_i b,\ a\succeq_i0}}
                  (u_i(a)-u_i(b)).
\end{equation}
With these modifications, the same utility decomposition as in
Section~\ref{sec:polymatroid} gives
\begin{equation}\label{eq:ube-utility-bound}
    u_i(x'_i)-u_i(x_i)\leq U_i\eta-\bar g_iD_i^{\mathrm{all}}.
\end{equation}
When all objects are acceptable, the two measures coincide
with their earlier counterparts: $\bar g_i=g_i$ and
$D_i^{\mathrm{all}}=D_i$.

The remaining question is how much price influence an agent
can obtain from a given distortion of her demand. The proof
combines two sources of competitive discipline.

\smallskip
\noindent\emph{Competition for existing supply.}
The quadratic law of demand can be strengthened to account
for how much of each object is consumed. A price change on
an object with substantial consumption encounters a stronger
aggregate demand response. Revenue maximization prevents
the supply response from offsetting the resulting discrepancy
between supply and demand in the price-change direction.
Market clearing therefore requires the deviating agent to
absorb this discrepancy through her own change in demand.
As in the polymatroid case, competition limits the price
influence that a given demand distortion can generate.

\smallskip
\noindent\emph{Competition for new supply opportunities.}
The difficulty is that an object with little or no existing
consumption faces little direct competitive discipline.
Condition~\eqref{eq:ube-edge} allows the discipline of existing
supply to extend to such objects through opportunity-cost
pricing.

To see why, consider a revenue-maximizing supply vertex $v$
and an unsupplied object $a$. At maximal supporting prices,
if $p_a<1$, some adjacent revenue-maximizing vertex $w$
introduces $a$: otherwise its price could be raised without
changing the equilibrium. Under one-at-a-time activation,
all other objects whose quantities change along this edge
are already supplied at $v$. Since the two vertices generate
the same revenue,
\[
    p_aw_a=-\sum_{b:v_b>0}p_b(w_b-v_b).
\]
The price of the new object thus reflects the opportunity
cost of changing the quantities of existing objects.
With two new objects, by contrast, such a relationship may
restrict only a combination of their prices, leaving room
for one price to move independently of existing competition.

The proof extends this reasoning to comparisons between
any two equilibria. If the largest price change occurs on
an object absent from both of two optimal supply vertices,
a revenue-neutral edge at the lower price and optimality
at the higher price imply that at least one object supplied
at those vertices must also experience a sufficiently large
price change. The relevant proportions depend only on the
geometry of $P$. Averaging over optimal vertices extends
this discipline to aggregate supply that is not itself a
vertex.

\smallskip
\noindent\emph{Why capacity expansion restores truthfulness.}
Under proportional expansion, the relative geometry of supply
is unchanged, while all positive vertex quantities grow in
proportion to $k$. Combining the two arguments above yields
supporting prices at scale $kP$ such that
\begin{equation}\label{eq:ube-price-sensitivity}
    \eta\leq\|p-p'\|_\infty
    \leq\frac{C(P)}{k}D_i^{\mathrm{all}},
\end{equation}
where $C(P)$ is a finite constant depending only on the original
polytope, not on the population or preference profile.
\edit{Combining \eqref{eq:ube-utility-bound} and
\eqref{eq:ube-price-sensitivity}, the gain from any misreport is at most
$[U_i C(P)/k-\bar g_i]_+$. In particular, if
$k\geq C(P)U_i/\bar g_i$, truthful reporting is optimal. The threshold
is independent of the number and preferences of other agents.} The full proof, including
an explicit bound on $C(P)$, is in
Appendix~\ref{app:general-incentives}.

The distinction from polymatroids is that, under UBE,
competition for existing supply can discipline the prices
of other objects indirectly, through their shared use of
resources. The next section examines how resource design
can create this competitive discipline and obtains a sharper
incentive bound for daycare staffing.

\FloatBarrier


\section{Designing Market Thickness}
\label{sec:capacity-design}

The preceding analysis identifies which features of supply
discipline individual manipulation. We now ask how a market
designer can create these conditions and at what economic cost.
Capacity design traditionally seeks to expand supply or improve
the flexibility with which resources can be allocated in response
to demand. Our results introduce another consideration: the
organization of supply determines the utility domain on which
truthful reporting is a dominant strategy.

Under polymatroid constraints, increasing the minimum marginal
capacity $\del$ serves two purposes. It reduces the upper bound
on the gain from manipulation and expands the utility domain
on which GPS is strategy-proof. In particular, if the planner
has reason to believe that agents' utility dispersion $U_i/g_i$
does not exceed some threshold $R$, designing supply constraints
such that $\del+1\geq R$ makes truthful reporting a weakly
dominant strategy for all agents. Even without such information,
a larger $\del$ provides a stronger guarantee against manipulation.

The planner has two instruments: the structure of feasible supply
and the mechanism through which agents compete for it. Under
polymatroid constraints, GPS attains the sharp uniform incentive
guarantee based on minimum marginal capacity. We therefore examine
how the design of regional quotas and resource eligibility can
increase this capacity. Beyond polymatroids, we study the joint
design of supply and mechanisms, showing how modest adjustments
to resource capacities, together with an appropriate allocation
mechanism, can strengthen incentives and expand access.

Throughout, the planner specifies the feasible set before
preferences are elicited, although the allocation of resources
within this set may respond to reports. The information needed
to certify incentive guarantees is therefore distinct from that
needed to evaluate the economic costs and benefits of alternative
designs. \edit{Given the supply constraints, the former requires only a bound on the
relevant utility ratio, whereas the latter generally requires information about the}
composition of demand, resource costs, and the value of
allocative flexibility.


\subsection{Designing regional quotas}
\label{subsec:quota-design}

Regional quotas allow the planner to control aggregate enrollment
while retaining flexibility over its distribution across institutions.
However, as \eqref{eq:district-rank} shows, the marginal capacity of
an institution depends not only on its own quota but also on the
regional capacity remaining after other institutions have filled
their quotas. Our incentive result suggests a new objective in
quota design: to avoid small positive marginal capacities.

\paragraph{Substantial excess individual capacity.}
When the regional quota is substantially smaller than the sum of
individual quotas, many different combinations of institutions may
come close to exhausting the regional capacity. Finding the smallest
positive residual capacity amounts to finding a subset of institutions
whose combined quotas are as close as possible to, but strictly below,
the regional quota. This is a subset-sum problem, making the design
of quotas with large marginal capacities potentially difficult.

A simple design principle is to coordinate quotas in multiples of
a common capacity unit. If all individual and regional quotas are
integer multiples of $M$, then every positive marginal capacity
is at least $M$. Recall the example in the introduction, with ten
schools of capacity $M$ and a regional quota of $7M+1$. Either
reducing the regional quota to $7M$ or increasing it to $8M$
raises the minimum marginal capacity from $1$ to $M$.

This principle extends directly to laminar constraints. If all
quotas are integer multiples of $M$, the resulting polymatroid is
$M$ times an integral polymatroid, and hence $\del\geq M$ whenever
positive supply remains. Coordinating quotas across administrative
levels can therefore strengthen incentives without having to
identify every potential residual bottleneck.

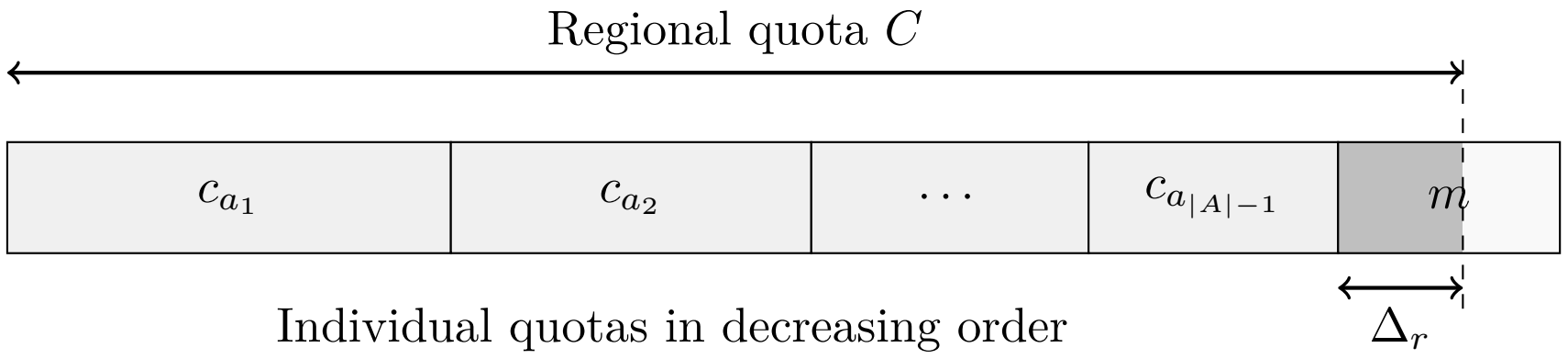
\begin{figure}[htbp]
\centering
\begin{tikzpicture}[x=1cm,y=1cm,font=\small]

    \draw[fill=gray!12] (0,0) rectangle (3.2,0.8);
    \draw[fill=gray!12] (3.2,0) rectangle (5.8,0.8);
    \draw[fill=gray!12] (5.8,0) rectangle (7.8,0.8);
    \draw[fill=gray!12] (7.8,0) rectangle (9.6,0.8);

    \node at (1.6,0.4) {$c_{a_1}$};
    \node at (4.5,0.4) {$c_{a_2}$};
    \node at (6.8,0.4) {$\cdots$};
    \node at (8.7,0.4) {$c_{a_{|A|-1}}$};

    \fill[gray!50] (9.6,0) rectangle (10.5,0.8);
    \fill[gray!5] (10.5,0) rectangle (11.2,0.8);
    \draw (9.6,0) rectangle (11.2,0.8);
    \node at (10.4,0.4) {$m$};

    \draw[<->,thick] (0,1.3) -- (10.5,1.3);
    \node[above] at (5.25,1.3) {Regional quota $C$};
    \draw[dashed] (10.5,-0.4) -- (10.5,1.45);

    \draw[<->,thick] (9.6,-0.25) -- (10.5,-0.25);
    \node[below] at (10.05,-0.25) {$\del$};

    \node at (4.8,-0.55)
        {Individual quotas in decreasing order};

\end{tikzpicture}
\caption{The minimum marginal capacity (dark shaded segment)
is the regional capacity remaining after all institutions
other than the smallest one fill their individual quotas.}
\label{fig:quota-design}
\end{figure}

\paragraph{Limited excess individual capacity.}
A more transparent design problem arises when the regional quota
is close to the sum of individual quotas. Let
$m=\min_{a\in A}c_a$ and suppose
\[
    \sum_{a\in A}c_a-m<C\leq\sum_{a\in A}c_a.
\]
Every proper subset of institutions can then fill its individual
quotas without exhausting the regional capacity. As illustrated
in Figure~\ref{fig:quota-design}, the minimum marginal capacity
is the residual capacity available to the smallest institution
when all other institutions are full:
\[
    \del=C-\left(\sum_{a\in A}c_a-m\right).
\]

The figure suggests two different approaches to increasing the
minimum marginal capacity. The first is to enlarge the small
residual capacity by expanding the regional quota or reducing
the individual quotas of larger institutions. The second,
particularly attractive when $\del$ is small, is to do precisely
the opposite: reduce the regional quota or increase the
individual quotas of larger institutions until the residual
capacity disappears. Since $\del$ is the minimum strictly
positive marginal capacity, eliminating a small residual can
lead to a disproportionately large increase in $\del$.
As the Japanese medical training example below illustrates,
a change of just one seat can be sufficient.

These interventions have different economic costs. Expanding
the regional quota may require additional resources, while
reducing it sacrifices some aggregate enrollment capacity.
Reducing individual quotas preserves maximum aggregate
enrollment as long as the regional quota remains binding,
but restricts the flexibility to accommodate demand at
particular institutions. Increasing individual quotas, by
contrast, can improve incentives without eliminating any
originally feasible allocation or increasing maximum aggregate
enrollment, although it may require additional resources at
particular institutions.

More generally, if the regional quota or individual quotas
are reduced by $t$ seats in total, any originally feasible
allocation can be made feasible by removing at most $t$ units
of assignment probability. If each agent's utility gain from
an acceptable object relative to the outside option is at most
one, the reduction in maximum attainable aggregate expected
utility is therefore at most $t$. \edit{This bounds the loss of feasible welfare opportunities, not in general
the change in welfare under GPS. When only a single district-wide
quota is reduced by $t$ seats, however, the two GPS eating paths coincide
until the smaller quota binds (or time one). At that point no school
can receive additional assignments under the smaller quota, while
at most $t$ further units of assignment probability can be allocated
under the original quota. At any fixed preference profile the reduction
in aggregate expected utility is therefore at most $t$ under GPS as
well, with the same normalization.}

\paragraph{Illustration: Japanese specialist medical training.}
Japan regulates the recruitment of medical specialists through
ceilings imposed at the prefecture and specialty levels.
For the 2026 recruitment year, Kumamoto Prefecture reports
four internal medicine training programs with individual
capacities of 39, 6, 6, and 6, subject to a prefectural
recruitment ceiling of 40.\footnote{Kumamoto Prefecture,
\emph{Status of Specialist Training Programs for the 2026
Recruitment Year}, Regional Medical Care Council, September 3,
2025, reference material 1, p.~2,
\url{https://www.pref.kumamoto.jp/uploaded/attachment/304572.pdf};
\emph{Recruitment Ceilings for Medical Specialists for the 2026
Recruitment Year}, reference material 2, p.~1,
\url{https://www.pref.kumamoto.jp/uploaded/attachment/304573.pdf}.
Certain categories of physicians are exempt from the regional
ceiling, and hospitals select applicants through their own
admission procedures. See, for example, Kumamoto University
Hospital's 2026 specialist recruitment program,
\url{https://www2.kuh.kumamoto-u.ac.jp/rinsyokensyu/recruitment/senkoi/2026program2.pdf}.
We abstract from these features and use the reported capacities
to calibrate our one-sided allocation model.}

Despite the relatively large individual capacities, the minimum
marginal capacity is only one: if the university hospital fills
its 39 positions, only one position remains available across
the other three hospitals. Table~\ref{tab:quota-design}
illustrates several ways to eliminate this bottleneck.

\begin{table}[htbp]
\centering
\caption{Alternative quota designs for specialist medical training}
\label{tab:quota-design}
\small
\begin{tabular}{lcccc}
\toprule
 & Largest & Regional & Minimum & GPS \\
Design & hospital quota & quota & marginal capacity & threshold \\
\midrule
Original design          & 39 & 40 & 1 & 2 \\
\midrule
Expand individual quota  & 40 & 40 & 6 & 7 \\
Reduce individual quota  & 34 & 40 & 6 & 7 \\
Expand regional quota    & 39 & 45 & 6 & 7 \\
Reduce regional quota    & 39 & 39 & 6 & 7 \\
\bottomrule
\end{tabular}
\end{table}

All four interventions increase the minimum marginal capacity
from one to six, thereby extending the certified GPS incentive
guarantee from $U_i/g_i\leq2$ to $U_i/g_i\leq7$.
Perhaps most interestingly, increasing the largest hospital's
capacity by just one position achieves this improvement without
increasing maximum aggregate recruitment or restricting any
original allocation opportunity.

These interventions have different implications for resource costs and the geographic distribution of physicians. Other considerations, including hospitals' preferences over applicants, training requirements, and regional healthcare needs, may also influence the choice of allocation mechanism and the desirability of alternative quota designs. Rather than advocating a particular reform of the Japanese recruitment system, the example illustrates a broader design principle: neither capacity expansion nor capacity restriction is inherently preferable for incentives. What matters is how individual and regional quotas are coordinated to eliminate small residual capacities.

\subsection{Designing supply flexibility}
\label{subsec:flexibility-design}

The regional quota analysis shows how restricting allocative
flexibility can strengthen incentives. Can the same objective
be achieved by expanding flexibility?

An important reason to allow flexible capacity provision is
uncertainty about demand: resources can be directed to schools
after students submit their preferences. In French-speaking
Belgium, for example, between 2010 and 2019, approximately 1\%
of the more than 60,000 first-year secondary school seats were
regularly made available after students submitted their
preferences \citep{afacanDurVanDerLinden2024}.
\citet{bobbioEtAl2026} also study the benefits of coordinating
capacity expansion with student assignments. Such flexibility,
however, raises an incentive concern: reports can influence
not only who receives a seat, but also where seats are supplied.

Recall the flexible funding model introduced in
Section~\ref{sec:polymatroid}. Each funding pool $k$ can finance
$c_k$ seats at any of its eligible schools $E_k\subseteq A$.
The associated rank function is
$r(S)=\sum_{k:E_k\cap S\neq\emptyset}c_k$, so the marginal
capacity of school $a\notin S$ is
\[
    r(S\cup\{a\})-r(S)
    =\sum_{k:\,a\in E_k,\ E_k\cap S=\emptyset}c_k.
\]
In other words, the marginal capacity of a school consists
of the funding available to that school but not to any
school in $S$.

One way to ensure large marginal capacities is to dedicate
a sufficiently large funding pool to each school. If every
school has dedicated funding, the minimum marginal capacity
is simply the smallest dedicated capacity, regardless of
how much additional funding is shared across schools.
Restricting flexibility can therefore strengthen incentives.

\edit{A small funding pool need not create a small marginal capacity: it
matters whether that pool can become the sole remaining source of
funding for some school. The following characterization identifies
exactly which pools the planner needs to examine.

\begin{proposition}[Isolatable funding pools]\label{prop:isolatable-pools}
Discard zero-capacity pools and pools with empty eligibility sets, and
combine pools with identical eligibility sets. Assume that at least one
pool remains. Call a pool $k$ isolatable if, for some $a\in E_k$,
there is no other pool $\ell$ with $a\in E_\ell\subsetneq E_k$.
Then
\[
    \del=\min_{k:\ k\text{ isolatable}} c_k.
\]
\end{proposition}
\begin{proof}
For an isolatable pool $k$, take a witnessing school $a$ and
$S=A\setminus E_k$. Among pools serving $a$, only pool $k$ remains
accessible to $a$ but not to $S$, so its capacity is a marginal
increment. Conversely, for any positive marginal increment at $a$
relative to $S$, choose an inclusion-minimal eligibility set among
the pools contributing to that increment. No strictly smaller set
serving $a$ can exist without also contributing to the increment.
The chosen pool is therefore isolatable, and its capacity is no
larger than the increment. Taking minima proves the claim.
\end{proof}
Expanding eligibility can thus improve incentives by eliminating
small isolatable pools.}

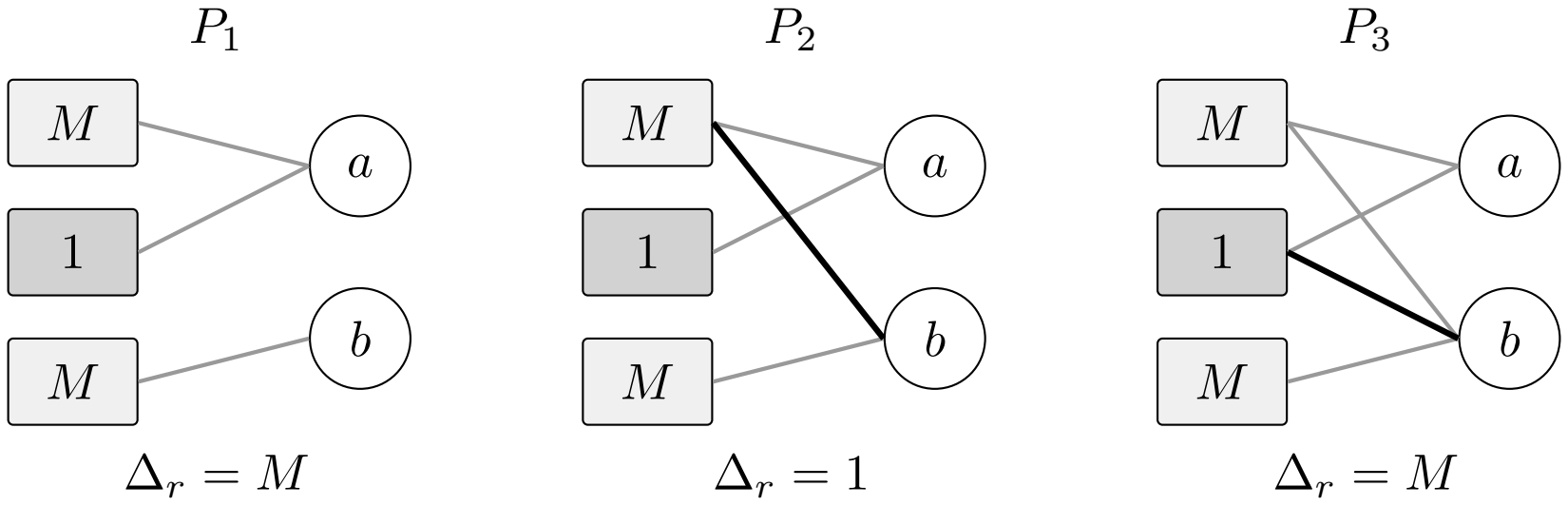
\begin{figure}[htbp]
\centering
\begin{tikzpicture}[
    font=\small,
    pool/.style={
        draw, rounded corners=1pt, fill=gray!12,
        minimum width=9mm, minimum height=6mm
    },
    school/.style={
        draw, circle, minimum size=7mm, inner sep=0pt
    },
    link/.style={gray!80, thick},
    newlink/.style={black, very thick}
]

\foreach \j/\pos/\marginal in {1/0/M,2/4/1,3/8/M} {

    \begin{scope}[shift={(\pos,0)}]

        \node[pool] (top\j) at (0,1.8) {$M$};
        \node[pool,fill=gray!35] (mid\j) at (0,0.9) {$1$};
        \node[pool] (bot\j) at (0,0) {$M$};

        \node[school] (a\j) at (2,1.5) {$a$};
        \node[school] (b\j) at (2,0.3) {$b$};

        \draw[link] (top\j.east) -- (a\j.west);
        \draw[link] (mid\j.east) -- (a\j.west);
        \draw[link] (bot\j.east) -- (b\j.west);

        \ifnum\j=2\relax
            \draw[newlink] (top\j.east) -- (b\j.west);
        \fi

        \ifnum\j=3\relax
            \draw[link] (top\j.east) -- (b\j.west);
            \draw[newlink] (mid\j.east) -- (b\j.west);
        \fi

        \node at (1,2.45) {$P_{\j}$};
        \node at (1,-0.65) {$\del=\marginal$};

    \end{scope}
}

\end{tikzpicture}
\caption{Expanding supply flexibility with fixed total funding.
Rectangles represent funding pools, circles represent schools,
and edges indicate eligibility. Bold edges represent newly
introduced eligibility links. The feasible sets satisfy
$P_1\subsetneq P_2\subsetneq P_3$, but minimum marginal capacity
first decreases and then increases.}
\label{fig:flexibility-design}
\end{figure}

\paragraph{The nonmonotonic effect of flexibility.}
Consider two schools and three funding pools financing
$M$, one, and $M$ seats, respectively, with integer $M>1$.
Figure~\ref{fig:flexibility-design} illustrates three designs
that differ only in the eligibility of schools for these pools.
Each successive design expands the feasible set, while total
funding remains unchanged at $2M+1$.

In the first design, all funding is dedicated to individual
schools. Schools $a$ and $b$ have independent capacities of
$M+1$ and $M$, respectively, so the minimum marginal capacity
is $M$.

In the second design, the planner allows the first pool of
$M$ seats to serve either school, enabling the planner to
accommodate greater demand at school $b$. However, when
school $b$ uses all the funding available to it, only one
seat remains available to school $a$:
$r(\{a,b\})-r(\{b\})=(2M+1)-2M=1$.
The introduction of flexibility thus creates a bottleneck
that did not exist under dedicated funding, reducing the
minimum marginal capacity from $M$ to one.

The natural response might be to reverse the intervention
and restore dedicated capacity. The third design illustrates
a different solution: make the remaining single seat flexible
as well. That seat is now part of a larger shared pool of
$M+1$ seats and can no longer become an isolated source of
capacity. The marginal capacity of school $a$ relative to
school $b$ becomes zero, while that of school $b$ relative
to school $a$ remains $M$. The small positive marginal
capacity disappears, and the minimum marginal capacity
returns to $M$.

The third design expands the feasible set relative to both
preceding designs. In particular, making just one additional
seat flexible raises the certified GPS incentive threshold
from two to $M+1$ while preserving every original feasible
allocation opportunity. The improvement in the incentive
guarantee can be arbitrarily large, without increasing
total funding.

Allocative flexibility and incentive guarantees therefore
need not be in conflict. Restricting flexibility can
strengthen incentives by securing large dedicated capacities,
while expanding flexibility can achieve the same objective
by eliminating small residual capacities. The relevant
design question is not how much flexibility to allow, but
how to organize flexibility so that every positive marginal
capacity is sufficiently large.

\subsection{Joint design of supply and mechanisms}
\label{subsec:staffing-design}

\edit{Beyond polymatroids, the planner must also consider the allocation
mechanism. The daycare environment illustrates how UBE and staffing
flexibility can strengthen incentives without increasing total staffing.}

\paragraph{Designing staffing flexibility.}
Full-day care ($a$) uses morning and afternoon staffing, while morning-only
($b$) and afternoon-only ($c$) care use one resource each. Balanced fixed
staffing creates an incentive obstruction that proportional expansion
cannot resolve. A predetermined imbalance can remove it but reduces
potential full-day provision. Alternatively, staffing can respond to demand
within a predetermined feasible set.

Suppose total staffing resources are $2N$ and up to $L$ units, where
\edit{$0\leq L\leq N$, can be transferred between periods. The planner fixes
$L$ before eliciting preferences, and may choose capacities
$(N+t,N-t)$ for any $|t|\leq L$ in response to the reports. The resulting
ex-ante feasible set is}
\begin{equation*}
 P_L=\left\{q\in\mathbb R_+^3:
 \begin{array}{rcl}
 q_a+q_b &\leq& N+L,\\
 q_a+q_c &\leq& N+L,\\
 2q_a+q_b+q_c &\leq& 2N
 \end{array}\right\}.
\end{equation*}
As $L$ increases, the feasible set expands while maximum full-day
provision remains $N$. Under UBE, staffing and assignments are determined
jointly through equilibrium supply and demand.

Balanced staffing allows full-day provision alone to exhaust both periods.
Flexibility instead lets a reduction in full-day provision release capacity
in either half-day program. When one period has a strictly higher resource
price, revenue-maximizing supply provides at least $2L$ places in that
half-day program. Competition for this residual supply disciplines prices.

\begin{proposition}[Incentives under flexible staffing]
\label{prop:daycare-flex-incentives}
Fix a positive integer $L$. For any agent satisfying
\[
    \frac{U_i}{\bar g_i}<L-\frac12,
\]
truthful reporting under UBE with feasible set $P_L$ is a weakly dominant
strategy for all sufficiently large $N$, independently of the number
and preferences of the other agents. The result permits changes in
reported acceptability and a plentiful zero-price fallback.
\end{proposition}

Appendix~\ref{app:daycare-flex-incentives} provides the explicit
finite-market bound. For a fixed utility domain, the amount of transferable
staffing needed to guarantee incentives does not grow with the market.
\edit{Unlike a predetermined imbalance, this flexibility preserves every
allocation feasible under balanced staffing at the ex-ante stage,
before implementation reserves.}

\edit{For exact ex-post implementation, we give two sufficient reserve
rules. One unit per period suffices if staffing can be chosen after
the lottery is realized. Two units per period suffice if staffing is
chosen after preferences are reported and UBE is computed, but before
the lottery is drawn. These rules preserve the individual probabilities
of the allocation computed on the reduced feasible set; efficiency
and the incentive guarantee are relative to that set. With the reserve,
not every originally feasible allocation need remain available. See
Appendix~\ref{app:daycare-flex-implementation}.}

\paragraph{Mechanism choice: incentives and access.}
Flexible staffing alone does not resolve the incentive problem under GPS.
Let $N>L\geq1$, and suppose $2(N-L)-1$ families prefer only full-day care
to a plentiful fallback $d$, and $4L$ prefer only morning care to $d$.
One additional family ranks $a\succ b\succ c\succ d\succ0$. Under GPS,
truthful reporting gives this family $a$ and $d$ with equal probability.
Reporting $b\succ c\succ a\succ d\succ0$ instead gives her $b$ and $c$
with equal probability. For utilities $(1,6/7,5/7,1/7,0)$ on $(a,b,c,d,0)$,
the gain is $3/14$ of her utility range, regardless of market size.
UBE rules out this gain whenever the incentive condition is satisfied
(Appendix~\ref{app:daycare-flex-example}).

Mechanism choice also affects access. A full-day place uses the same
staffing resources as two half-day places. UBE accounts for this opportunity
cost through equilibrium prices, whereas GPS gives priority to currently
preferred available programs.

\begin{proposition}[Access under flexible staffing]
\label{prop:daycare-access}
For any $0\leq L\leq N$ and any preference profile, including heterogeneous
acceptability,
\[
 q_a^{\rm UBE}\leq q_a^{\rm GPS},\qquad
 \sum_{j\in\{a,b,c\}}q_j^{\rm UBE}\geq
 \sum_{j\in\{a,b,c\}}q_j^{\rm GPS},
\]
where both mechanisms use the same feasible set $P_L$.
\end{proposition}

The proof is in Appendix~\ref{app:daycare-flex-access}. Greater access
under UBE follows from equilibrium pricing. Expanding staffing flexibility
across different feasible sets need not increase headcount, since it can
also increase full-day provision. The welfare comparison therefore depends
on families' preferences over schedules, as the simulations below illustrate.

\paragraph{Illustration: public preschool provision.}
Shrewsbury's Parker Road Preschool illustrates the interaction of
capacity planning and lotteries. In November 2024 the
district proposed converting two half-day classrooms to introduce full-day
preschool. Proposed 2025--26 tuition-seat capacities were 40 five-day
morning, 48 four-day afternoon, and 20 full-day places. A lottery allocated
pilot full-day places; unsuccessful applicants retained their half-day
placements.\footnote{Shrewsbury Public Schools,
\emph{Parker Road Preschool School Improvement Plan}, November 20, 2024,
slide 8, \url{https://campussuite-storage.s3.amazonaws.com/prod/11162/b2004386-1ca3-11e6-b537-22000bd8490f/2882405/dc121a5c-a80b-11ef-8bf8-0affcc57df99/file/Parker\%20Road\%20SIP\%20Slides.pdf};
\emph{Community Bulletin}, January 27, 2025; see also
\url{https://schools.shrewsburyma.gov/parker}.}
In January 2026 the district reported 25 families waiting for full-day
care but no afternoon waiting list, proposed further classroom conversions,
and identified lottery applications as information for capacity planning.\footnote{Shrewsbury Public Schools,
\emph{Fiscal Year 2027 Preschool Tuition Rate Recommendation, Including Full-Day Program},
January 6, 2026, pp.~1--2,
\url{https://schools.shrewsburyma.gov/sc/files/01-07-26/FDPK\%20Memo.pdf};
\emph{Parker Road Preschool School Improvement Plan}, December 18, 2025, Goal 3.1.}
\edit{This illustrates the joint choice of program capacities and individual
assignments that motivates our model.}

\paragraph{Computational experiments.}
\edit{We use the reported seat counts to motivate a stylized staffing model
with capacities $60=40+20$ and $68=48+20$.} We compare balanced fixed staffing $(64,64)$, original
fixed staffing $(60,68)$, and flexible staffing with $N=64$ and $L=9$.
All three have 128 modeled seat-periods; the flexible feasible set contains
\edit{both fixed-capacity sets. At $N=64$, the finite-market bound
\eqref{eq:daycare-flex-bound} is approximately $6.43$ for $L=8$ and
$7.14$ for $L=9$. Nine is the smallest integer transfer limit certified
by this bound for the target utility ratio $U_i/\bar g_i\leq7$. It need
not be the smallest transfer limit that actually guarantees truthfulness.}\footnote{Under the sufficient implementation
reserves in Appendix~\ref{app:daycare-flex-implementation}, effective
$N$ becomes 63 or 62 with $L=9$ unchanged. The corresponding bounds are
approximately $7.12$ and $7.09$, respectively, so both still certify
truthfulness for $U_i/\bar g_i\leq7$. The simulations below use the
unreserved ex-ante feasible sets.}
The reported seats are not measurements of transferable staffing
resources; we abstract from differences in schedules, tuition, eligibility,
and other programs. Preferences are synthetic, not observed demand.

\edit{\emph{Demand.} Each market has 128 families. Without a fallback we use
an identical-ranking benchmark and three stochastic specifications:
uniform rankings, rankings favoring full-day care, and rankings drawn
from a distribution that varies across markets. The incentive experiment
includes a plentiful, acceptable fallback $d$ and twelve specifications
varying the popularity of full-day care and the willingness to accept
alternative programs. All four programs are acceptable under truthful
reports. Each stochastic specification uses 1,000 profiles shared by
all six mechanism--staffing combinations. No specification targets a
particular resource bottleneck. Appendix~\ref{app:daycare-flex-simulation}
gives the parameters.}

\emph{Measuring manipulation.} We normalize the utility range to one and
consider all utility representations consistent with the true ranking and
$U_i/g_i\leq R$. Thus each of the four consecutive utility gaps (including
the gap to the outside option) is at least $1/R$. We vary $R$ over
$4,7,10,20,50$ and $\infty$; a larger $R$ permits more uneven utility gaps.
We enumerate all effective unilateral ordinal reports, including truncations,
and maximize each family's gain over admissible utility representations.
At $R=\infty$ we take the supremum over all strict representations.
\edit{For each profile we maximize the gain over agents, reports, and utility
representations in the domain. We report the mean and largest observed
market-level maximum gain, as well as the fraction of markets admitting
a profitable deviation.} These are
worst-case utility comparisons conditional on simulated rankings, not
estimates of how often families actually manipulate.
Appendix~\ref{app:daycare-flex-simulation} provides the computational
procedure and replication details.

\paragraph{\edit{Magnitude of manipulation gains.}}
\begin{table}[!htb]
\centering
\caption{\edit{Maximum manipulation gains (\% of utility range)}}
\label{tab:staffing-magnitude}
\small
\setlength{\tabcolsep}{4pt}
\begin{tabular}{lrrrrrr}
\toprule
 & \multicolumn{2}{c}{Balanced $(64,64)$}
 & \multicolumn{2}{c}{Fixed $(60,68)$}
 & \multicolumn{2}{c}{Flexible $L=9$}\\
\cmidrule(lr){2-3}\cmidrule(lr){4-5}\cmidrule(lr){6-7}
$R$ & GPS & UBE & GPS & UBE & GPS & UBE\\
\midrule
\multicolumn{7}{l}{\emph{Mean market-level maximum (including zeros)}}\\[1pt]
4 & 0 & 0 & 0 & 0 & 0 & 0 \\
7 & 0.0079 & 0.0001 & 0.0008 & 0 & 0 & 0 \\
10 & 0.0355 & 0.0011 & 0.0046 & $<0.0001$ & 0.0007 & 0 \\
20 & 0.2712 & 0.0446 & 0.0741 & 0.0096 & 0.0083 & 0.0002 \\
50 & 0.9708 & 0.2674 & 0.5375 & 0.1413 & 0.0205 & 0.0061 \\
$\infty$ & 2.1628 & 1.4256 & 1.5433 & 1.0717 & 0.3041 & 0.1926 \\
\midrule
\multicolumn{7}{l}{\emph{Largest observed gain across markets}}\\[1pt]
4 & 0 & 0 & 0 & 0 & 0 & 0 \\
7 & 4.87 & 0.68 & 6.39 & 0 & 0 & 0 \\
10 & 7.82 & 2.37 & 9.43 & 0.24 & 3.18 & 0 \\
20 & 13.94 & 6.02 & 12.98 & 3.76 & 7.91 & 0.40 \\
50 & 17.62 & 8.53 & 15.11 & 5.98 & 10.75 & 2.63 \\
$\infty$ & 20.07 & 11.22 & 16.52 & 7.46 & 12.64 & 4.13 \\
\bottomrule
\end{tabular}
\par\smallskip
\begin{minipage}{0.97\linewidth}\footnotesize
\emph{Notes:} \edit{Equal-weight pooling of the twelve fallback specifications (12,000 markets).} Each market-level maximum is taken over agents, reports, and admissible utilities. At $R=\infty$ gains are suprema over strict utility representations.
\end{minipage}
\end{table}

\edit{Table~\ref{tab:staffing-magnitude} shows the magnitude of the gains
from manipulation. At $R=20$, the largest observed gain is $7.91\%$
of the utility range under flexible GPS, compared with $0.40\%$ under
flexible UBE. The corresponding mean market-level maxima are $0.0083\%$
and $0.0002\%$, including markets with no profitable deviations. Both
the mean and the largest observed gains are weakly lower under flexible
UBE than under flexible GPS for every utility domain considered, and
strictly lower for $R\geq10$.

At $R=7$, neither flexible mechanism admits a detected profitable
deviation on the simulated profiles. The distinction is that UBE's
bound covers every preference profile and population. The GPS
counterexample in Appendix~\ref{app:daycare-flex-example} has
$U_i/g_i=7$ and uses $2N+2L=146$ families at $N=64,L=9$, whereas our
simulated markets have 128 families. The absence of observed GPS gains
at $R=7$ is therefore compatible with the counterexample.}

\paragraph{\edit{Frequency of profitable deviations.}}
\edit{The fraction of markets admitting any profitable deviation is reported
in Appendix~\ref{app:daycare-flex-simulation}, Table~\ref{tab:staffing-frequency}.
At $R=20$, flexibility reduces this fraction under GPS from $15.44\%$ with
balanced staffing to $0.36\%$; flexible UBE reduces it further to $0.22\%$.
At $R=50$, flexible UBE has a higher frequency than flexible GPS
($1.68\%$ versus $0.90\%$) despite smaller mean and largest observed
gains. With unrestricted utility gaps nearly all flexible markets
admit a profitable deviation under both mechanisms. These findings
underscore the distinction between the existence of a profitable
deviation and its magnitude. Neither measure establishes a uniform
incentive bound outside the certified domain.}

\paragraph{\edit{Daycare access.}}
\begin{table}[!htb]
\centering
\caption{Expected number of families receiving daycare}
\label{tab:staffing-design}
\small
\setlength{\tabcolsep}{4pt}
\begin{tabular}{lrrrrrr}
\toprule
 & \multicolumn{2}{c}{Balanced $(64,64)$}
 & \multicolumn{2}{c}{Fixed $(60,68)$}
 & \multicolumn{2}{c}{Flexible $L=9$}\\
\cmidrule(lr){2-3}\cmidrule(lr){4-5}\cmidrule(lr){6-7}
Demand specification & GPS & UBE & GPS & UBE & GPS & UBE\\
\midrule
Identical rankings & 64.0 & 96.0 & 68.0 & 98.0 & 64.0 & 91.5 \\
Uniform rankings & 97.5 & 103.7 & 98.4 & 104.3 & 96.2 & 102.6 \\
70\% full-day first & 76.5 & 91.9 & 78.7 & 93.1 & 75.4 & 90.7 \\
Random demand composition & 103.2 & 109.4 & 103.4 & 109.5 & 100.7 & 107.3 \\
\midrule
With fallback (pooled) & 76.1 & 81.0 & 77.6 & 81.4 & 74.9 & 80.7 \\
\bottomrule
\end{tabular}
\par\smallskip
\begin{minipage}{0.97\linewidth}\footnotesize
\emph{Notes:} The first four rows have no fallback program; the last pools the twelve fallback specifications used for the incentive experiments. Quantities are sums of daycare assignment probabilities, averaged over markets.
\end{minipage}
\end{table}

UBE improves access within each supply structure (Table~\ref{tab:staffing-design}).
When full-day care is popular, flexible UBE serves about 20\% more families
than flexible GPS. Comparing across staffing structures confirms that
flexibility alone need not increase headcount.

\paragraph{Assignment quality and welfare.}
Table~\ref{tab:staffing-ranks} evaluates assignment ranks under flexible
staffing. Without a fallback, UBE serves 9.4 more families but provides
5.7 fewer first choices and 14.7 more second choices; third choices change
little. Top-two assignments rise from 89.0 to 98.0. Broader access thus
comes mainly with more second choices, reflecting the opportunity cost of
using both periods for full-day care.

\begin{table}[!htb]
\centering
\caption{Assignment ranks and daycare access under flexible staffing}
\label{tab:staffing-ranks}
\small
\setlength{\tabcolsep}{4pt}
\begin{tabular}{lrrrrrrr}
\toprule
 & First & Second & Third & Fourth & Unassigned & Top two & Daycare\\
\midrule
\multicolumn{8}{l}{\emph{No fallback: 3,000 markets}}\\
GPS & 87.4 & 1.7 & 1.7 & --- & 37.2 & 89.0 & 90.8 \\
UBE & 81.7 & 16.3 & 2.1 & --- & 27.8 & 98.0 & 100.2 \\
\midrule
\multicolumn{8}{l}{\emph{Plentiful fallback: 12,000 markets}}\\
GPS & 74.8 & 39.0 & 0.0 & 14.2 & 0.0 & 113.8 & 74.9 \\
UBE & 74.4 & 45.1 & 0.0 & 8.5 & 0.0 & 119.5 & 80.7 \\
\bottomrule
\end{tabular}
\par\smallskip
\begin{minipage}{0.97\linewidth}\footnotesize
\emph{Notes:} Expected counts among 128 families, averaged over the same profiles for both mechanisms with $(N,L)=(64,9)$. The first panel pools the three stochastic demand specifications, excluding the identical-ranking benchmark; the second pools the twelve fallback specifications. The fallback can be ranked second or fourth and differs from no assignment. Daycare counts only $a,b,c$; the final two columns overlap the rank columns. Entries are rounded.
\end{minipage}
\end{table}

With a fallback, UBE serves 5.8 more families in daycare. First choices
fall only from 74.8 to 74.4 and top-two assignments rise from 113.8 to 119.5.
Here second choices can be the fallback, so rank and daycare access measure
different outcomes; nobody remains unassigned.

The pooled rank distributions cross in both experiments, precluding a
general welfare ranking. With equally spaced utilities by rank, normalized
to one for the first choice and zero for no assignment,\footnote{The
rank utilities are $(1,2/3,1/3,0)$ without a fallback and
$(1,3/4,1/2,1/4,0)$ with one. These are illustrative utility specifications,
not estimated preferences or utility draws in the manipulation experiment.}
mean utility rises from $0.696$ to $0.729$ without a fallback and from
$0.841$ to $0.862$ with one. \edit{Yet in the flexible-staffing experiment with a fallback, GPS strictly
stochastically dominates UBE for $53.0\%$ of families; UBE dominates GPS
for $27.5\%$, the cumulative probabilities cross for $19.4\%$, and the
lotteries coincide for $0.1\%$. Thus a majority prefer their GPS lottery
under every strict utility representation consistent with their ranking,
not just under the illustrative equally spaced utilities. Under those
utilities, $46.8\%$ of families gain from UBE and $53.0\%$ lose. Greater
access and higher average utility can coexist with losses for many
families. These comparisons use truthful reports and do not measure
welfare under strategic reporting.} Appendix~\ref{app:daycare-flex-welfare}
gives measurement details and comparisons across staffing designs.

\section{Conclusion}

\edit{The incentive properties of an assignment mechanism depend not only on
the size of the market but also on how supply is organized. Under
polymatroid constraints, minimum positive marginal capacity identifies
the residual supply for which agents must compete. The resulting sharp
bound for GPS gives the planner a way to assess quotas and resource
eligibility before seeing preferences. Beyond polymatroids, equilibrium
prices can account for the opportunity cost of shared resources, but
some incentive problems cannot be resolved by changing the mechanism
alone.

The applications show that different changes in supply can deliver the
same incentive guarantee while having different resource and allocative
costs. Sometimes a small expansion of flexibility improves incentives
without additional resources or a loss of feasible allocations; other
times a capacity restriction can achieve the same guarantee as an expansion. The
planner's remaining task is to choose among designs that deliver the
desired incentive guarantee, taking account of the expected demand,
resource costs, and distribution of assignment opportunities.}


\bibliographystyle{plainnat}
\bibliography{references}

\clearpage
\appendix
\begin{center}\Large Appendix\end{center}

\section{Missing Proofs for Section~\ref{sec:polymatroid}}
\label{app:ip-proofs}


\begin{lemma}[Supply properties of GPS]\label{lem:gps-tightness}
Let $q$ be the aggregate GPS allocation and $p$ its exhaustion
prices under a polymatroid $P\ne\{0\}$.
\begin{enumerate}
\item[(i)] For every positive price level $s$, the objects priced
at or above $s$ form a tight set:
\begin{equation*}
    q(\{a:p_a\geq s\})=r(\{a:p_a\geq s\}).
\end{equation*}
Consequently, $q\in\arg\max_{y\in P}p\cdot y$.
\item[(ii)] If $p_a<1$ and $H=\{b:p_b>p_a\}$, then
\begin{equation*}
    r(H\cup\{a\})-r(H)\geq\del.
\end{equation*}
\end{enumerate}
\end{lemma}

\begin{proof}[Proof of Lemma~\ref{lem:gps-tightness}]
At any point of the eating procedure, an object is unavailable
exactly when it belongs to a tight rank set. By submodularity,
the union of tight sets is tight.
Hence the set of unavailable objects is tight at every time, and
receives no further consumption. At time $1-s$, for $0<s\leq1$,
this is the set $\{a:p_a\geq s\}$, which proves (i). The case
$s>1$ is immediate, and revenue maximization follows from the
greedy characterization of polymatroid supply.

For (ii), consider a time just before $a$ becomes unavailable
(or just before time $1$ if it never does), but after all objects
in $H$ are unavailable. Such a time exists since $p_a<1$.
The set $H$ is tight, while $a$ is still available. Thus a
positive increment of $a$ is feasible, which implies
$r(H\cup\{a\})>r(H)$. By definition, this marginal capacity
is at least $\del$.
\end{proof}

\begin{proof}[Proof of Lemma~\ref{lem:ube-utility-decomposition}]
For any acceptable object $a$, \eqref{eq:urd-top-set} gives
\[
    \sum_{b\succeq_i a}(\widehat{x}_{ib}-x_{ib})
    =\min_{b\succeq_i a}p_b-\min_{b\succeq_i a}p'_b
    \leq\eta,
\]
since no price falls by more than $\eta$. Thus the probability
of receiving $a$ or something better increases by at most $\eta$.

To translate this probability bound into a utility bound,
let $a^-$ denote the outcome ranked immediately below $a$,
which may be the outside option. Expected utility above
the outside option can be written as
\[
    u_i(x_i)-u_i(0)
    =\sum_{a\succ_i 0}
    \bigl(u_i(a)-u_i(a^-)\bigr)
    \sum_{b\succeq_i a}x_{ib}.
\]
Since each cumulative probability increases by at most $\eta$,
we obtain
\[
    u_i(\widehat{x}_i)-u_i(x_i)
    \leq \eta\sum_{a\succ_i 0}
    \bigl(u_i(a)-u_i(a^-)\bigr)
    =U_i\eta.
\]

At the new prices, truthful reporting gives weakly higher utility
at every budget. At the budgets counted by $D_i$, the agent gives
up a truly acceptable object in favor of a strictly worse outcome,
so the loss is at least $g_i$. This remains true if the misreport
changes acceptability. Therefore
\[
    u_i(\widehat{x}_i)-u_i(x'_i)\geq g_iD_i.
\]
Subtracting the second bound from the first gives
\begin{equation*}
    u_i(x'_i)-u_i(x_i)\leq U_i\eta-g_iD_i.
\end{equation*}
\end{proof}

\begin{proof}[Proof of Lemma~\ref{lem:ip-price}]
Let $q$ and $q'$ be aggregate supply before and after the misreport.
Since only agent $i$ changes her report, for every set $S$,
\begin{equation}\label{eq:ip-counterfactual}
    \sum_j\widehat x_j(S)-q'(S)=\widehat x_i(S)-x'_i(S).
\end{equation}
If $\eta=0$, there is nothing to prove. Otherwise, we first
identify groups of objects that lose relative price priority.
Among objects with a positive price reduction, select those with
the largest reduction, breaking ties in favor of the highest
original price. Let $G_1$ consist of all objects attaining both
maxima. Repeat among objects with strictly higher original prices
than those in the last group, until no positive reduction remains.

For the resulting disjoint groups $G_1,\ldots,G_L$, let $p_k$ be
the common original price in $G_k$ and $\eta_k$ its price reduction:
\[
    0<p_1<\cdots<p_L,\qquad
    \eta=\eta_1>\cdots>\eta_L>\eta_{L+1}:=0.
\]
Thus every object in $G_k$ moves from $p_k$ to $p_k-\eta_k$.
By construction, every object outside $G_k$ originally priced
at least $p_k$ is strictly more expensive than $G_k$ at the new
prices. Moreover, every object originally priced strictly above
$p_k$ has a price reduction of at most $\eta_{k+1}$.
Figure~\ref{fig:ip-record-groups} illustrates these groups.

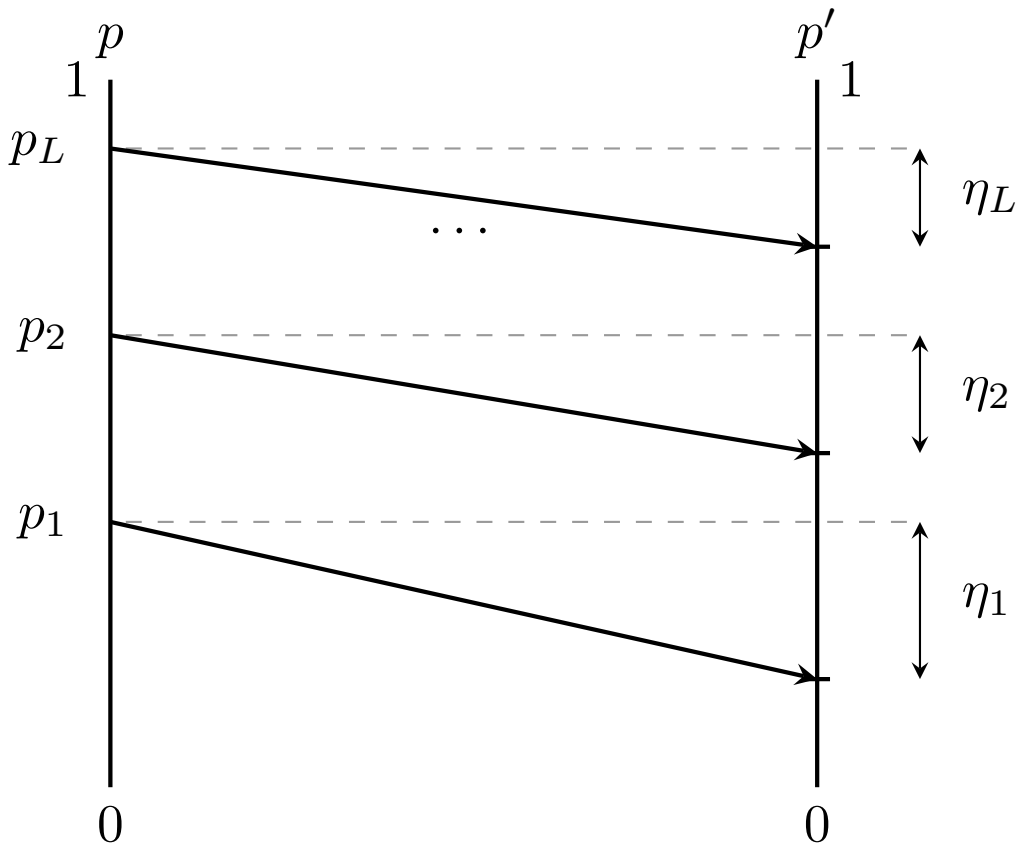
\begin{figure}[htbp]
\centering
\begin{tikzpicture}[x=0.85cm,y=0.65cm,font=\small,>=stealth]
  \draw[thick] (0,0)--(0,7.2) node[above] {$p$};
  \draw[thick] (5.5,0)--(5.5,7.2) node[above] {$p'$};
  \node[left] at (0,7.2) {$1$};
  \node[right] at (5.5,7.2) {$1$};
  \node[below] at (0,0) {$0$};
  \node[below] at (5.5,0) {$0$};
  \foreach \old/\new/\lab in {2.7/1.1/1,4.6/3.4/2,6.5/5.5/L}{
    \node[left=4pt] at (0,\old) {$p_{\lab}$};
    \draw[dashed,black!40] (0.12,\old)--(6.3,\old);
    \draw[thick,->] (0,\old)--(5.5,\new);
    \draw[thick] (5.4,\new)--(5.6,\new);
    \draw[<->] (6.3,\new)--(6.3,\old)
       node[midway,right=4pt] {$\eta_{\lab}$};
  }
  \node at (2.75,5.65) {$\cdots$};
\end{tikzpicture}
\caption{Selected groups have increasing original prices and decreasing
price reductions. Objects in $G_k$ share the same two prices.}
\label{fig:ip-record-groups}
\end{figure}

We next show that supply cannot increase for any of these groups,
while demand increases if reports are held fixed. For a given $G_k$, let
\[
    S=\{a:p_a\geq p_k\}\setminus G_k,
    \qquad H=\{a:p'_a>p_k-\eta_k\}.
\]
The construction gives $S\subseteq H$. By Lemma~\ref{lem:gps-tightness}(i),
$S\cup G_k$ is tight under $q$, and $H$ is tight under $q'$
(the empty set is also tight). Feasibility and submodularity give
\begin{equation*}
    q'(G_k)\leq r(H\cup G_k)-r(H)
    \leq r(S\cup G_k)-r(S)\leq q(G_k).
\end{equation*}
In words, the group cannot receive more supply after losing
relative price priority. Moreover, every object in $G_k$ has new price below
$1$. Lemma~\ref{lem:gps-tightness}(ii) implies that its marginal
capacity relative to $H$ is at least $\del$. By monotonicity,
$r(H\cup G_k)-r(H)\geq\del$, and the displayed inequalities give
$q(G_k)\geq\del$. Since the original price $p_k$ is positive,
each original consumer receives strictly less than one unit of
$G_k$. Thus at least $\del+1$ agents originally consume the group,
using integrality of $\del$.

Now consider any of those agents, holding her original report fixed.
Let $a$ be her favorite object in $G_k$. Because she consumes
$G_k$ with positive probability, $a$ is acceptable. Let $s$ be the
lowest original price among objects she prefers to $a$, or $1$ if
there are none. Her original demand for the group is precisely the budget
interval $[p_k,s)$, with $s>p_k$. Every object she prefers to $a$
therefore has original price above $p_k$ and, by construction,
a price reduction of at most $\eta_{k+1}$. Her demand at the new prices contains
\[
    [p_k-\eta_k,\ s-\eta_{k+1}).
\]
As Figure~\ref{fig:ip-budget-intervals} illustrates, the latter
interval is longer by $\eta_k-\eta_{k+1}$. Agents who did not
originally consume the group cannot decrease their demand for it.
Summing over all agents, including the deviator if applicable, gives
\begin{equation}\label{eq:ip-demand-increase}
    \sum_j\widehat x_j(G_k)-q(G_k)
    \geq(\del+1)(\eta_k-\eta_{k+1}).
\end{equation}

\begin{figure}[htbp]
\centering
\begin{tikzpicture}[x=0.70\linewidth,y=0.85cm,font=\small,>=stealth]
  \definecolor{intervalOriginal}{RGB}{84,125,174}
  \definecolor{intervalGuaranteed}{RGB}{155,193,189}
  \node[anchor=east,align=right] at (-0.025,2.8) {Original\\prices};
  \node[anchor=east,align=right] at (-0.025,1) {New\\prices};
  \fill[black!5] (0,2.5) rectangle (1,3.1);
  \fill[black!5] (0,0.7) rectangle (1,1.3);
  \fill[intervalOriginal] (0.32,2.5) rectangle (0.84,3.1);
  \fill[intervalGuaranteed] (0.12,0.7) rectangle (0.72,1.3);
  \draw[black!50] (0,2.5) rectangle (1,3.1);
  \draw[black!50] (0,0.7) rectangle (1,1.3);
  \node[text=white] at (0.58,2.8) {Original demand};
  \node at (0.42,1) {Guaranteed demand};
  \foreach \x in {0,0.32,0.84,1}
    \draw (\x,2.44)--(\x,3.16);
  \foreach \x in {0,0.12,0.72,1}
    \draw (\x,0.64)--(\x,1.36);
  \node[above] at (0,3.16) {$0$};
  \node[above] at (0.32,3.16) {$p_k$};
  \node[above] at (0.84,3.16) {$s$};
  \node[above] at (1,3.16) {$1$};
  \node[below] at (0,0.64) {$0$};
  \node[below] at (0.12,0.64) {$p_k-\eta_k$};
  \node[below] at (0.72,0.64) {$s-\eta_{k+1}$};
  \node[below] at (1,0.64) {$1$};
  \draw[dashed,black!40] (0.32,2.44)--(0.32,1.9);
  \draw[dashed,black!40] (0.12,1.9)--(0.12,1.36);
  \draw[->,thick] (0.32,1.9)--(0.12,1.9)
    node[midway,above] {$\eta_k$};
  \draw[dashed,black!40] (0.84,2.44)--(0.84,1.9);
  \draw[dashed,black!40] (0.72,1.9)--(0.72,1.36);
  \draw[->,thick] (0.84,1.9)--(0.72,1.9)
    node[midway,above] {$\eta_{k+1}$};
\end{tikzpicture}
\caption{Holding an original consumer's report fixed, the lower
budget cutoff falls by $\eta_k$, while the upper cutoff falls by at
most $\eta_{k+1}$. The guaranteed interval gains length
$\eta_k-\eta_{k+1}$, independently of the overlap of the intervals.}
\label{fig:ip-budget-intervals}
\end{figure}
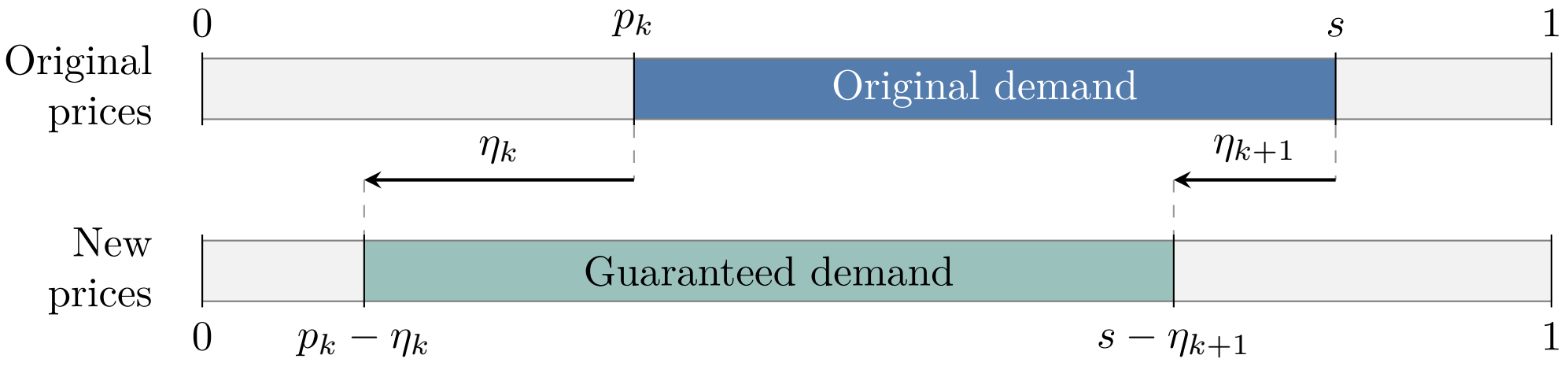

Finally, market clearing gives the desired bound. Because
$q'(G_k)\leq q(G_k)$, the additional demand for $G_k$
must be offset by the deviator's report. By
\eqref{eq:ip-counterfactual} and \eqref{eq:ip-demand-increase},
\[
    (\del+1)(\eta_k-\eta_{k+1})
    \leq \sum_j\widehat x_j(G_k)-q'(G_k)
    =\widehat x_i(G_k)-x'_i(G_k).
\]
Summing over the disjoint groups and telescoping on the left gives
\begin{equation*}
    (\del+1)\eta
    \leq\sum_{k=1}^L[\widehat x_i(G_k)-x'_i(G_k)]\leq D_i.
\end{equation*}
For the last inequality, compare truthful and reported choices at
the same budget at the new prices. The sum is the net probability of leaving the
union of the groups. A truthful choice in the union is necessarily
acceptable, so each such departure is counted by $D_i$. This proves
the lemma.
\end{proof}

\FloatBarrier


\begin{proof}[Proof of Theorem~\ref{thm:sharpness}]
Fix an integer $m\geq1$ and $\varepsilon>0$. Choose integers $M>m$
and $N>\max\{2M,(m+1)/\varepsilon\}$. Consider two schools, $a$ and $c$,
under either independent capacities
\[
    q_a\leq M,\qquad q_c\leq m,
\]
or regional capacities
\[
    q_a\leq M,\qquad q_c\leq M,\qquad q_a+q_c\leq M+m.
\]
Both are integral polymatroids with $\del=m$.

There are $N$ applicants who accept only $a$ and $m+1$ applicants
who accept both schools (called flexible). One flexible applicant
ranks $a$ first; the remaining $m$, including agent $i$, rank $c$
first. Agent $i$ has utilities $m+1+\varepsilon,m+\varepsilon,0$
for $c,a,0$ respectively, so $U_i/g_i=m+1+\varepsilon$.
Compare truthful reporting and her report $a\succ'_i c\succ'_i0$.
All rankings in both profiles admit utility representations in the
specified domain: the one- and two-object acceptable sets can have
utility ratios one and two, respectively.

Let $k$ be the number of flexible applicants who rank $a$ first:
$k=1$ before the misreport and $k=2$ afterwards. We show that
SD-efficiency and SD-envy-freeness uniquely determine the relevant
lotteries at both profiles. Free disposal and SD-efficiency rule
out assignments to unacceptable objects.

First, school $a$ must fill. Under independent capacities,
if $a$ is not full, an applicant
who accepts only $a$ can receive more of it, since $N>M$.
Under the regional quota, the same argument applies if the quota
is slack. If the quota binds and $q_a<M$, then $q_c>m$.
At most $m$ applicants rank $c$ first, so some flexible applicant
who ranks $a$ first must receive $c$. Replacing some of her $c$
assignment with $a$ is a feasible SD-improvement. Hence under
either system, $q_a=M$ and $q_c\leq m$.

We can now determine the lotteries using fairness and efficiency.
By SD-envy-freeness, all $N+k$ applicants who rank $a$ first
receive the same probability of $a$, say $z_k$. All $m+1$
flexible applicants also receive the same total probability of
attending a school, say $t_k$. Necessarily $z_k\leq M/(N+k)<1$.

Every flexible applicant who ranks $a$ first must receive $c$
with positive probability. Otherwise $t_k=z_k$, and none of the
$k$ flexible applicants who rank $a$ first receives $c$. Then the
remaining at most $m$ flexible applicants collectively consume
at most $mz_k<m$ of $c$. Since $t_k<1$, allocating more $c$ is
a feasible SD-improvement, a contradiction.

SD-efficiency therefore rules out giving $a$ to any applicant
who ranks $c$ first: such an applicant could exchange $a$ for
$c$ with one who ranks $a$ first, improving both lotteries.
All $M$ seats at $a$ thus go to the $N+k$ applicants who rank
it first. Consequently $z_k=M/(N+k)$, and
$t_k=(q_c+kz_k)/(m+1)$. Since $q_c\leq m$ and $kz_k<1$
by $N>2M$, every flexible applicant has $t_k<1$. Efficiency
requires the remaining $m$ seats at $c$ to fill. In summary,
\begin{equation}\label{eq:ip-sharp-forced}
    z_k=\frac{M}{N+k},\qquad
    t_k=\frac{m+kz_k}{m+1},\qquad k=1,2.
\end{equation}

These lotteries imply a profitable misreport. Under truthful
reporting, agent $i$ receives $c$ with probability
$t_1$ and no $a$. After her misreport, she receives $a$ with
probability $z_2$ and $c$ with probability $t_2-z_2$.
Her utility gain is
\[
\begin{aligned}
    u_i(x'_i)-u_i(x_i)
    &=(m+1+\varepsilon)(t_2-t_1)-z_2\\
    &=\frac{M[\varepsilon N-(m+1)]}{(N+2)(N+1)(m+1)}>0,
\end{aligned}
\]
where the inequality follows from $N>(m+1)/\varepsilon$.
The lotteries are forced by SD-efficiency and SD-envy-freeness,
so this establishes sharpness on the utility domain
$U_i/g_i\leq m+1+\varepsilon$ for both systems, for every $m\geq1$.
\end{proof}

\paragraph{\edit{Extension to the opening example.}}
\edit{Consider the ten-school district in the introduction, with capacity
$M\geq2$ at each school and a district quota of $7M+1$. Take $N=20M$
and $n=N+2$ applicants. All applicants rank the same six schools first,
in the same order. For the next two schools, $a$ and $c$, use the
preceding construction with $m=1$ and $\varepsilon=1$: $N$ applicants
accept only $a$ among these two schools, one ranks $a\succ c\succ0$,
and agent $i$ ranks $c\succ a\succ0$ and considers reversing this order.
The last two schools are unacceptable to everyone.}

\edit{Under either report, SD-efficiency requires the six commonly
preferred schools to fill. If one has spare capacity and the regional
quota is slack, an applicant with positive outside-option probability
can receive more of that school. If the quota binds, some probability
assigned outside these six schools can instead be assigned to the
unfilled school, improving an applicant's lottery. SD-envy-freeness
then equalizes the cumulative probabilities at each of the six common
ranks, so every applicant receives $M/n$ at each such school, regardless
of the report. Each applicant has residual assignment probability
$w=1-6M/n>7/10$ and the residual regional quota is $M+1$.}

\edit{The two-school argument above applies with individual residual
probability bound $w$ instead of one. In particular, $Nw>M$ ensures
that $a$ must fill if the regional quota is slack; if the quota binds
before $a$ fills, more than one unit of $c$ must be assigned, and at
most one applicant ranks $c$ ahead of $a$. The same envy-freeness and
exchange arguments pin down the probabilities in
\eqref{eq:ip-sharp-forced} with $m=1$. There is no conflict with the
residual probability bound: $z_k=M/(N+k)$ and
$(1+kz_k)/2< w$ for $k=1,2$. Thus both residual capacities are
exhausted, $q_a=M$ and $q_c=1$. For fixed utilities $3,2,0$ at $c,a,0$,
and fixed, strictly higher utilities at the six common schools,
the probability of every common school is unchanged by the misreport.
The utility gain is therefore
\[
 \frac{M(N-2)}{2(N+2)(N+1)}\ \longrightarrow\ \frac1{40}>0.
\]
The remaining two outcomes may be given any fixed distinct negative
utilities. This proves the mechanism-independent claim in the opening
example. With the quota reduced to $7M$, all positive marginal capacities
are $M$, and Theorem~\ref{thm:ip-sharp} gives eventual truthfulness.}

\begin{proof}[Proof of Corollary~\ref{cor:nominal-capacities}]
Use the regional construction with $m=2$, $\varepsilon=1$ and
$N=3M$, and let $M$ grow through integers greater than $2$.
The manipulating agent's utilities remain $4,3,0$, while all
individual and regional capacities ($M,M,M+2$) diverge.
The gain in \eqref{eq:ip-sharp-gain} converges to $1/9>0$,
independently of the mechanism, as required.
\end{proof}

\FloatBarrier

\section{Proofs for general polyhedral supply}\label{app:general}

\subsection{Proof of Theorem~\ref{thm:general-impossibility}}
\label{app:general-impossibility}

\begin{proof}
Consider the population and reports $R,S,T$ in the main text,
with common staffing capacity $K\geq2$ and $n=2K+1$.
Since the fallback capacity $6K$ exceeds $n$, SD-efficiency
excludes outcomes ranked below $d$. In particular, background
families receive only $a$ or $d$.
All efficiency arguments below are relative to ex-ante
aggregate feasibility.

\smallskip
\noindent\emph{Report $R$.}
No family receives $c$, so any probability of $b$ can be
replaced by the preferred object $a$.
Efficiency therefore requires $q_a=K$ and $q_b=q_c=0$.
Since all families rank $a$ first, envy-freeness equalizes
their full-day probabilities at $K/n$.

\smallskip
\noindent\emph{Report $S$.}
Only family $i$ receives half-day care.
Efficiency requires $q_b=q_c$, since otherwise some probability
of the more abundant half-day program could be replaced by $a$.
Both staffing constraints must bind; otherwise a background
family receiving $d$ could receive more $a$.
Writing $t=q_b=q_c$, we obtain $q_a=K-t$.
Envy-freeness again equalizes all families' full-day
probabilities, now at $(K-t)/n$.

\smallskip
\noindent\emph{Report $T$.}
Efficiency excludes $a$ for family $i$, since replacing it
by $b$ improves her lottery and releases afternoon capacity.
Let $\beta$ and $\gamma$ denote her probabilities of receiving
$b$ and $c$, respectively.
Necessarily $\beta\geq\gamma$; otherwise some probability of
$c$ could be replaced by $b$.
The morning constraint must bind, since slack there implies
slack in both staffing constraints, allowing more full-day
care for background families.
Thus $q_a=K-\beta$.
Efficiency further requires
$\gamma=\min\{\beta,1-\beta\}$.
Equal treatment of background families and envy-freeness
for family $i$ on the upper contour set $\{b,a\}$ imply
\[
 \beta\geq\frac{K-\beta}{2K},
 \qquad\text{hence}\qquad
 \beta\geq\frac{K}{n}.
\]

The resulting lotteries of family $i$ are summarized below:
\[
\begin{array}{c|cccc}
 &a&b&c&d\\\hline
 x_i^R&K/n&0&0&1-K/n\\[2pt]
 x_i^S&(K-t)/n&t&t&1-(K-t)/n-2t\\[2pt]
 x_i^T&0&\beta&\gamma&1-\beta-\gamma
\end{array}
\]
where $t\geq0$, $\beta\geq K/n$, and
$\gamma=\min\{\beta,1-\beta\}$.

Consider the following fixed utility representations
of rankings $R$ and $S$:
\[
\begin{array}{c|ccccc}
 &a&b&c&d&0\\\hline
 u^R&1&19/20&1/20&3/20&0\\
 u^S&1&19/20&9/10&3/20&0.
\end{array}
\]
Under true ranking $R$, reporting $S$ yields a gain of
\[
 u^R(x_i^S)-u^R(x_i^R)
 =\left(\frac7{10}-\frac{17}{20n}\right)t
 \geq\frac{53}{100}t,
\]
where the inequality follows from $n\geq5$.

Under true ranking $S$, reporting $T$ yields a gain of
\begin{align*}
 u^S(x_i^T)-u^S(x_i^S)
 &=\frac45\beta+\frac34\min\{\beta,1-\beta\}
   -\frac{17K}{20n}
   -\left(\frac{31}{20}-\frac{17}{20n}\right)t\\
 &\geq\frac{7K}{10n}
   -\left(\frac{31}{20}-\frac{17}{20n}\right)t\\
 &\geq\frac7{25}-\frac{31}{20}t.
\end{align*}
The first inequality follows because
$\frac45\beta+\frac34\min\{\beta,1-\beta\}$
is increasing in $\beta$, and $\beta\geq K/n$.
The second follows from $K/n\geq2/5$.

If $t\geq1/8$, the gain from reporting $S$ under ranking $R$
is at least $53/800>1/16$.
Otherwise, the gain from reporting $T$ under ranking $S$
exceeds $69/800>1/16$.
Both utility representations have range one and are
independent of $K$, establishing the result.
\end{proof}

\subsection{Existence, uniqueness, and computation of equilibrium}
\label{app:unique}

\begin{lemma}[Law of supply and quadratic law of demand]
\label{lem:ube-quadratic}
Fix a preference profile and prices $p,p'\in[0,1]^A$.
For $q\in S_P(p)$ and $q'\in S_P(p')$,
\begin{equation}\label{eq:ube-supply-law}
 (p-p')\cdot(q-q')\geq0.
\end{equation}
For $x_i=d_i(p,\succ_i)$ and $x_i'=d_i(p',\succ_i)$,
\begin{equation*}
 -(p-p')\cdot(x_i-x_i')\geq\frac12\|x_i-x_i'\|_2^2,
\end{equation*}
where the norm includes the outside option and $p_0=p'_0=0$.
\end{lemma}

\begin{proof}
Adding $p\cdot q\geq p\cdot q'$ and $p'\cdot q'\geq p'\cdot q$
gives \eqref{eq:ube-supply-law}. By \eqref{eq:ube-demand} and
\eqref{eq:urd-top-set}, for every acceptable object $a$,
\begin{equation}\label{eq:ube-inverse}
 p_a\geq\sum_{b\prec_i a}x_{ib},\qquad
 \text{with equality if }x_{ia}>0.
\end{equation}
Indeed, the sum equals $\min_{b\succeq_i a}p_b$, which is $p_a$
whenever $x_{ia}>0$. For any lottery $z_i$ assigning no unacceptable
objects, multiplying by $z_{ia}$ and using equality for $x_{ia}>0$
yields
\begin{equation}\label{eq:ube-demand-inequality}
 p\cdot(z_i-x_i)\geq\sum_{a\succ_i b}(z_{ia}-x_{ia})x_{ib}.
\end{equation}
All sums over outcomes include the outside option. Applying this
inequality at $p$ and $p'$ with $z_i=x_i'$ and $z_i=x_i$, respectively,
and adding gives
\[
 -(p-p')\cdot(x_i-x_i')\geq-\sum_{a\succ_i b}
 (x_{ia}-x'_{ia})(x_{ib}-x'_{ib}).
\]
For any vector $h_i$ indexed by $A\cup\{0\}$,
\begin{equation}\label{eq:ube-quadratic-identity}
 \sum_{a\succ_i b}h_{ia}h_{ib}
 =\frac12\left[\left(\sum_a h_{ia}\right)^2-\|h_i\|_2^2\right].
\end{equation}
Taking $h_i=x_i-x_i'$ and using $\sum_a h_{ia}=0$ proves the claim.
\end{proof}

\subsubsection{Proof of Theorem~\ref{thm:ube-main}}
\begin{proof}
\emph{Existence.} Let $D(p)=\sum_i d_i(p,\succ_i)$ on $A$ and $C=[0,1]^A$.
The correspondence on $C\times P$ given by
\[
 (p,q)\mapsto\left(\arg\max_{r\in C}r\cdot(D(p)-q),\ S_P(p)\right)
\]
is upper hemicontinuous with nonempty compact convex values by
continuity of demand and compactness and convexity of $P$.
By Kakutani's theorem it admits a fixed point $(p,q)$. If
$D_a(p)>q_a$, optimality requires $p_a=1$, contradicting $D_a(p)=0$
at that price. Thus $D(p)\leq q$; moreover, $D_a(p)<q_a$ implies
$p_a=0$. Downward closure gives $D(p)\in P$, and
$p\cdot D(p)=p\cdot q=\max_{y\in P}p\cdot y$. Hence $D(p)\in S_P(p)$.

\smallskip
\noindent\emph{Uniqueness.} For two equilibria, market clearing and
Lemma~\ref{lem:ube-quadratic} imply
\[
 0\leq(p-p')\cdot(q(x)-q(x'))
 \leq-\frac12\sum_i\|x_i-x_i'\|_2^2,
\]
so $x=x'$.

\smallskip
\noindent\emph{Convex characterization.} Let
\begin{equation*}
 \mathcal X(P)=\left\{x\geq0:\ \sum_{a\in A}x_{ia}\leq1,\
 x_{ia}=0\ (a\notin A_i),\ q(x)\in P\right\},
\end{equation*}
where the individual constraints hold for all $i\in I$ and
$x_{i0}=1-\sum_{a\in A}x_{ia}$. The unique UBE allocation solves
\begin{equation}\label{eq:ube-optimization}
 \min_{x\in\mathcal X(P)}\left\{
 \max_{z\in\mathcal X(P)}\sum_i\sum_{a\succ_i b}z_{ia}x_{ib}
 +\frac12\sum_i\|x_i\|_2^2\right\}.
\end{equation}
The objective is strictly convex. Taking $z=x$ and applying
\eqref{eq:ube-quadratic-identity} gives a lower bound of $n/2$,
where $n=|I|$. At equilibrium, \eqref{eq:ube-demand-inequality}
and supplier optimality imply, for every $z\in\mathcal X(P)$,
\[
 \sum_i\sum_{a\succ_i b}(z_{ia}-x_{ia})x_{ib}
 \leq p\cdot(q(z)-q(x))\leq0.
\]
Thus $z=x$ attains the inner maximum and the objective equals $n/2$.
Strict convexity establishes the characterization.

\smallskip
\noindent\emph{Compact quadratic program.} For
$P=\{q\geq0:Bq\leq c\}$, dualizing the inner maximization in
\eqref{eq:ube-optimization}, with dual variables $\lambda$ on the
resource constraints and $t_i$ on the unit-demand constraints, gives
\begin{equation*}
\begin{aligned}
 \min_{x,\lambda,t}\quad &c^\top\lambda+\sum_i t_i
                  +\frac12\sum_i\|x_i\|_2^2\\
 \text{s.t.}\quad &x\in\mathcal X(P),\quad \lambda\geq0,\quad t_i\geq0,\\
 &(B^\top\lambda)_a+t_i\geq\sum_{b\prec_i a}x_{ib}
       \qquad(i\in I,\ a\in A_i).
\end{aligned}
\end{equation*}
This is a convex quadratic program of polynomial size in the given
packing representation and the number of agent--object pairs.
\end{proof}

\subsection{Scope of condition \eqref{eq:ube-edge} and capacity perturbations}
\label{app:general-geometry-scope}
\Xomit{
Every edge of a polymatroid is parallel to $e_a$ or $e_a-e_b$
(see \citealp{Fujishige2005,Schrijver2003}), so \eqref{eq:ube-edge} holds in either
orientation. In a full-dimensional downward-closed polytope, every
nonnegativity constraint defines a facet. At a simple vertex in
$m$ dimensions, an incident edge leaves exactly one of the $m$
active facets. Thus at most one zero coordinate can become positive.

For $C_M>C_A>0$, the staffing polytope has vertices
$(0,0,0)$, $(0,C_M,0)$, $(C_A,0,0)$, $(0,0,C_A)$,
$(C_A,C_M-C_A,0)$, and $(0,C_M,C_A)$, each incident to exactly
three facets. The reverse inequality follows by exchanging $b,c$.
The product with the fallback interval is also simple. Equal
staffing capacities violate \eqref{eq:ube-edge} along the edge identified in the main text.
}
\begin{proposition}[Generic capacity perturbations]
\label{prop:ube-perturb}
Let $P=\{q\geq0:Bq\leq c\}$ be bounded and full dimensional,
with $B\geq0$ and $J$ resource constraints. For every $\varepsilon>0$
and almost every $\zeta\in(0,\varepsilon)^J$,
\begin{equation*}
 P_\zeta=\{q\geq0:Bq\leq c+\zeta\}
\end{equation*}
is simple and downward closed. Moreover, $P\subseteq P_\zeta$ and
$P_\zeta\to P$ in Hausdorff distance as $\zeta\to0$.
\end{proposition}
\begin{proof}
Positive perturbations preserve downward closure and expand $P$.
Boundedness of $P$ ensures that every coordinate has a positive
coefficient in some resource constraint, so the perturbed sets are
uniformly bounded for small $\zeta$. Every limit point as $\zeta\to0$
belongs to $P$, establishing Hausdorff convergence.

If more than $|A|$ defining hyperplanes meet at a vertex, their
normals are linearly dependent. A nontrivial dependence must involve
a resource constraint, since coordinate normals are independent.
The same dependence on right-hand sides imposes a proper affine
hyperplane on $\zeta$. There are finitely many collections of
hyperplanes, so outside a finite union of null sets no vertex has
more than $|A|$ active defining hyperplanes. Full dimensionality
then implies simplicity.

At a vertex of a full-dimensional simple packing polytope, exactly \(|A|\) facets are active. Along an incident edge, exactly one of these facets is released. Since each zero coordinate corresponds to an active nonnegativity facet, at most one previously zero coordinate can become positive along the edge. Hence every simple packing polytope satisfies condition \eqref{eq:ube-edge}.

\end{proof}

\subsection{Proof of Theorem~\ref{thm:ube-polytope-sp}}
\label{app:general-incentives}

The cases $P=\{0\}$ and $A_i=\varnothing$ are immediate. Otherwise,
let $(p,x)$ and $(p',x')$ be equilibria before and after agent $i$
changes her report from $\succ_i$ to $\widehat\succ_i$, with aggregate
allocations $q,q'$. Recall $\eta=\max_{a\in A}(p_a-p'_a)_+$.

\paragraph{Utility gain.}
Let $a_i(B;p,\succ_i)$ denote the most-preferred affordable outcome and
\begin{equation*}
 D_i^{\mathrm{all}}=\Pr_{B\sim U[0,1]}\left(
 a_i(B;p',\succ_i)\neq a_i(B;p',\widehat\succ_i)\right).
\end{equation*}
The extended utility gap $\bar g_i$ is defined in
\eqref{eq:extended-utility-gap}.

\begin{lemma}[Utility gain]\label{lem:ube-general-utility}
For any unilateral misreport by an agent with a nonempty acceptable set,
\begin{equation*}
 u_i(x_i')-u_i(x_i)\leq U_i\eta-\bar g_iD_i^{\mathrm{all}}.
\end{equation*}
\end{lemma}
\begin{proof}
Set $\widehat x_i=d_i(p';\succ_i)$. As in
Lemma~\ref{lem:ube-utility-decomposition},
$u_i(\widehat x_i)-u_i(x_i)\leq U_i\eta$. At any budget where the
choices differ, the truthful choice is weakly preferred to $0$ and
strictly preferred to the reported choice. Its utility advantage is
therefore at least $\bar g_i$, giving
$u_i(\widehat x_i)-u_i(x_i')\geq\bar g_iD_i^{\mathrm{all}}$.
Subtracting proves the claim.
\end{proof}

\paragraph{Price sensitivity.}
For $P\ne\{0\}$, let $\mathcal V(P)$ denote its vertex set and define
\[
    \mu(P)=\min_{\substack{v\in\mathcal V(P),\,a\in A\\v_a>0}}v_a,
    \qquad
    L(P)=\max_{v,w\in\mathcal V(P)}\|v-w\|_1.
\]
Thus, $\mu(P)$ is the smallest positive vertex coordinate
and $L(P)$ is the $\ell_1$ diameter of the vertex set. Define
\begin{equation*}
    \kappa_E(P)=\frac{\mu(P)^3}{2(|A|+1)L(P)^2}.
\end{equation*}
Note that $\kappa_E(kP)=k\kappa_E(P)$, since both
$\mu(P)$ and $L(P)$ scale linearly with capacity.
The constant $C(P)$ in the main text can be taken as
$1/\kappa_E(P)$.

\begin{lemma}[Price sensitivity]\label{lem:ube-price-sensitivity}
If $P\neq\{0\}$ satisfies \eqref{eq:ube-edge}, supporting equilibrium prices can be
selected such that
\begin{equation}\label{eq:ube-price-bound}
 \eta\leq\|p'-p\|_\infty\leq\frac{D_i^{\mathrm{all}}}{\kappa_E(P)}.
\end{equation}
Moreover, $\kappa_E(kP)=k\kappa_E(P)$ for every $k>0$.
\end{lemma}

\begin{proof}
Write $\delta_p=p'-p$, with components $\delta_{p,a}=p'_a-p_a$,
and set $\delta_{p,0}=0$.

\smallskip
\noindent\emph{Step 1. Consumption-weighted law of demand.}
For a fixed ranking, let $d=d(p)$ and $d'=d(p')$. We show
\begin{equation}\label{eq:ube-weighted-demand}
 -\delta_p\cdot(d'-d)\geq\frac{1}{|A|+1}
 \sum_{a\in A}(d_a+d'_a)\delta_{p,a}^2.
\end{equation}
If no object is acceptable, the inequality is immediate. Otherwise,
by \eqref{eq:ube-inverse}, for each acceptable object $a$ write
\[
 p_a=r_a+s_a,\qquad r_a=1-\sum_{b\succeq a}d_b,
 \qquad s_a\geq0,\quad s_ad_a=0,
\]
and define $r'_a,s'_a$ analogously. The calculation in
Lemma~\ref{lem:ube-quadratic}, retaining the slack terms, gives
\[
 -\delta_p\cdot(d'-d)=\frac12\|d'-d\|_2^2+R,
 \qquad R=\sum_{a\text{ acceptable}}(s'_ad_a+s_ad'_a)\geq0.
\]
Since $\delta_{p,a}=(r'_a-r_a)+(s'_a-s_a)$ and both
$\delta_{p,a}$ and $r'_a-r_a$ are in $[-1,1]$,
$\delta_{p,a}^2\leq(r'_a-r_a)^2+2|s'_a-s_a|$.
Multiplying by $d_a+d'_a$ and using complementarity yields
\[
 \sum_{a\in A}(d_a+d'_a)\delta_{p,a}^2
 \leq2\max_{a\text{ acceptable}}(r'_a-r_a)^2+2R.
\]
Since $\sum_{a\in A\cup\{0\}}(d'_a-d_a)=0$,
$|r'_a-r_a|\leq\frac12\|d'-d\|_1
\leq\frac{\sqrt{|A|+1}}{2}\|d'-d\|_2$. Consequently,
\[
 \sum_{a\in A}(d_a+d'_a)\delta_{p,a}^2
 \leq (|A|+1)\left(\frac12\|d'-d\|_2^2+R\right),
\]
proving \eqref{eq:ube-weighted-demand}.

\smallskip
\noindent\emph{Step 2. Market clearing.}
We show
\begin{equation}\label{eq:ube-market-resistance}
 \sum_{a\in A}(q_a+q'_a)\delta_{p,a}^2
 \leq2(|A|+1)D_i^{\mathrm{all}}\|\delta_p\|_\infty.
\end{equation}
Let $X(p)=\sum_j d_j(p;\succ_j)$ and
$e=d_i(p';\widehat\succ_i)-d_i(p';\succ_i)$,
restricted to coordinates in $A$. Thus $e$ is the direct demand
change due to the report at fixed prices $p'$. Market clearing gives
$q=X(p)$ and $q'=X(p')+e$. By \eqref{eq:ube-supply-law},
\[
 -\delta_p\cdot(X(p')-X(p))\leq\delta_p\cdot e.
\]
Summing \eqref{eq:ube-weighted-demand} across agents therefore gives
\[
 \sum_{a\in A}(q_a+q'_a)\delta_{p,a}^2
 \leq\sum_{a\in A}e_a\bigl((|A|+1)\delta_{p,a}+\delta_{p,a}^2\bigr).
\]
For $f(z)=(|A|+1)z+z^2$, the right-hand side is the expected
change in $f(\delta_{p,a})$ due to the report at $p'$, using the
same budget for both choices. The choices differ with probability
$D_i^{\mathrm{all}}$. Since $\|\delta_p\|_\infty\leq1$, $f$ is
nondecreasing on $[-\|\delta_p\|_\infty,\|\delta_p\|_\infty]$
and has range $2(|A|+1)\|\delta_p\|_\infty$ there. This proves
\eqref{eq:ube-market-resistance}.

\smallskip
\noindent\emph{Step 3. Supply geometry.}
For normalized supporting prices maximizing $\sum_a p_a$, we show
\begin{equation}\label{eq:ube-main-visibility}
 \sum_{a\in A}(q_a+q'_a)\delta_{p,a}^2
 \geq\frac{\mu(P)^3}{L(P)^2}\|\delta_p\|_\infty^2.
\end{equation}
First, let $v$ maximize $p\cdot y$ over $P$ among vertices. If
$v_a=0$ and $p_a<1$, some adjacent vertex $z$ satisfies $z_a>0$
and $p\cdot z=p\cdot v$. Otherwise every incident edge introducing
$a$ has strictly negative revenue change, and increasing $p_a$ by a
sufficiently small $\varepsilon>0$ (with $p_a+\varepsilon\leq1$)
leaves $v$ optimal: no incident edge improves the new objective.
For $\widetilde p=p+\varepsilon e_a$,
\[
 p\cdot q+\varepsilon q_a\leq\widetilde p\cdot v=p\cdot q.
\]
Thus $q_a=0$ and $\widetilde p$ supports $q$. Increasing the price of
an unconsumed object leaves demand unchanged, contradicting the
price normalization.

If $\delta_p=0$, the claim is immediate. Otherwise, by symmetry of
\eqref{eq:ube-main-visibility}, choose the orientation so that
$\delta_{p,a}=\|\delta_p\|_\infty$ for some $a$. Let $v,w$ be
arbitrary optimal vertices at $p,p'$ respectively and set
$T=\{b:v_b+w_b>0\}$. If $a\notin T$, then $p_a<p'_a\leq1$.
The preceding observation gives an adjacent optimal vertex $z$ at
$p$ with $z_a>0$. Condition \eqref{eq:ube-edge} implies
$\operatorname{supp}(z)\subseteq\operatorname{supp}(v)\cup\{a\}$.
Since $p\cdot z\geq p\cdot w$ and $p'\cdot w\geq p'\cdot z$,
we have $\delta_p\cdot(z-w)\leq0$. Hence
\[
 \mu(P)\|\delta_p\|_\infty
 \leq z_a\delta_{p,a}
 \leq-\sum_{b\in T}\delta_{p,b}(z_b-w_b)
 \leq L(P)\max_{b\in T}|\delta_{p,b}|.
\]
This inequality also implies $T\neq\varnothing$. Since
$L(P)\geq\mu(P)$, whether or not $a\in T$,
$\max_{b\in T}|\delta_{p,b}|\geq(\mu(P)/L(P))\|\delta_p\|_\infty$.
Every $b\in T$ satisfies $v_b+w_b\geq\mu(P)$, so
\[
 \sum_b(v_b+w_b)\delta_{p,b}^2
 \geq\frac{\mu(P)^3}{L(P)^2}\|\delta_p\|_\infty^2.
\]
Averaging over convex representations of $q,q'$ by their respective
optimal vertices proves \eqref{eq:ube-main-visibility}.

Combining \eqref{eq:ube-market-resistance} and
\eqref{eq:ube-main-visibility} and dividing by $\|\delta_p\|_\infty$
when positive gives \eqref{eq:ube-price-bound}. The scaling property
follows from $\mu(kP)=k\mu(P)$ and $L(kP)=kL(P)$.
\end{proof}

\paragraph{Completion of the proof.}
For the prices selected in Lemma~\ref{lem:ube-price-sensitivity},
Lemma~\ref{lem:ube-general-utility} gives
\[
 u_i(x_i')-u_i(x_i)\leq D_i^{\mathrm{all}}
 \left(\frac{U_i}{\kappa_E(P)}-\bar g_i\right).
\]
Since $D_i^{\mathrm{all}}\in[0,1]$, the maximum gain is at most
$[U_i/\kappa_E(P)-\bar g_i]_+$. Thus truthfulness is optimal if
$\kappa_E(P)\geq U_i/\bar g_i$. The scaling identity ensures that
this holds after sufficient proportional capacity expansion,
independently of the population and other agents' rankings.
\hfill$\square$

\section{Proofs of Section~\ref{sec:capacity-design}}
\subsection{Incentives under flexible staffing}
\label{app:daycare-flex-incentives}

We prove Proposition~\ref{prop:daycare-flex-incentives} by deriving an
explicit finite-market bound. A plentiful zero-price fallback, when
present, is treated as an unconstrained object; only programs ranked
above the best unconstrained option enter effective daycare demand.
We use $U_i$ to bound the utility range from the outside option to the
best outcome, and $\bar g_i$ to bound from below the positive utility
loss from choosing an outcome other than the truthful best affordable
outcome, including losses from receiving an unacceptable program.
The argument also applies if $U_i$ is taken to be the full utility range.

\begin{proposition}[Finite-market incentive bound]
\label{prop:daycare-flex-finite}
Let $N,L$ be integers satisfying $1\leq L\leq N-2$, and put
$A_*=N-L-1$ and $B_*=2L-1$. Define
\begin{equation}\label{eq:daycare-flex-bound}
 \kappa_{\rm flex}(N,L)=\min\left\{
 \frac{1}{1/A_*+2/(N-1)},\quad
 \frac{1}{\sqrt{(1/A_*+4/B_*)(1/A_*+1/B_*)}}
 \right\}.
\end{equation}
Under UBE with feasible set $P_L$, truthful reporting is a weakly
 dominant strategy for any agent satisfying
$U_i/\bar g_i\leq\kappa_{\rm flex}(N,L)$.
\end{proposition}

\paragraph{Resource prices.}
Let $y_M=q_a+q_b$ and $y_A=q_a+q_c$ denote staffing use. The feasible
staffing-use vectors form the set
\[
 Y=\{y\geq0:y_M,y_A\leq N+L,\ y_M+y_A\leq2N\}.
\]
By LP duality for revenue-maximizing supply in $P_L$, we may choose
supporting program prices
\begin{equation}\label{eq:daycare-flex-prices}
 (p_a,p_b,p_c)=(r_M+r_A,r_M,r_A),\qquad r_M,r_A\geq0,
\end{equation}
where $r_M$ and $r_A$ are the sums of the corresponding period-specific
constraint multiplier and the total-staffing multiplier. In detail, the
dual resource charges are at least the original prices and coincide
with them for every positively supplied program. Raising the prices of
unused programs to these charges leaves demand unchanged. Complementary
slackness ensures that the original supply remains optimal. We allow
these supporting prices to exceed one: a program priced above one is
never affordable, so no allocation changes. Since every $y\in Y$ can
be implemented using half-day programs alone, the equilibrium staffing-use
vector maximizes $r_M y_M+r_A y_A$ over $Y$.

Three consequences will be used below. If $r_M>0$, then $y_M\geq N-L$,
since otherwise morning use could be increased without violating a
constraint. The symmetric statement holds for $r_A$. If both resource
prices are positive, then $y_M+y_A=2N$. Finally, $r_M>r_A$ implies
$y_M=N+L$ and $y_A\leq N-L$: if morning use is smaller, an increase in
morning use, possibly accompanied by an equal reduction in afternoon
use, increases revenue. Consequently,
\begin{equation}\label{eq:daycare-flex-residual}
 r_M>r_A\ \Longrightarrow\ q_b\geq2L,\qquad
 r_A>r_M\ \Longrightarrow\ q_c\geq2L.
\end{equation}
These observations do not require unique supporting prices.

\paragraph{A demand-response inequality.}
For an agent with fixed preferences, let $d_i(G;p)$ be the probability
of choosing a program in $G\subseteq\{a,b,c\}$ at prices $p$.
Unconstrained options always have price zero. Suppose $s\geq0$,
$\eta\geq0$, and
\begin{equation}\label{eq:daycare-flex-group-prices}
 p'_j-p_j\geq s+\eta\quad(j\in G),\qquad
 p'_j-p_j\leq s\quad(j\notin G,\ j\in\{a,b,c\}).
\end{equation}
Then
\begin{equation}\label{eq:daycare-flex-group-demand}
 d_i(G;p)-d_i(G;p')\geq \eta\,\mathbf{1}\{d_i(G;p')>0\}.
\end{equation}
To see this, first raise all daycare prices by $s$. The length of every
affordable-choice interval weakly decreases: its lower endpoint and all
finite daycare upper endpoints shift by $s$, while the budget ceiling
remains one. Next raise the prices in $G$ by $\eta$, keeping other prices
fixed, to obtain an intermediate vector $\widehat p$. Raising prices in
$G$ and lowering prices outside $G$ from $\widehat p$ to $p'$ can only
decrease the probability of choosing from $G$, pointwise in the budget.
If $d_i(G;p')>0$, then $d_i(G;\widehat p)>0$. Select the positively
consumed member of $G$ with the lowest price $\widehat p_j$. Before the
increase of $\eta$, this program is affordable on the additional interval
$[\widehat p_j-\eta,\widehat p_j)$, where no more preferred program outside
$G$ is affordable (otherwise $j$ would not have positive demand at
$\widehat p$). Hence a program in $G$ is selected throughout this interval
before the increase, and none is selected there afterward, up to null
sets. Its length is $\eta$, proving~\eqref{eq:daycare-flex-group-demand}.
If the new group demand is zero, ordinary group-demand monotonicity gives
the inequality.

\begin{proof}[Proof of Proposition~\ref{prop:daycare-flex-finite}]
Fix a unilateral misreport by agent $i$. Choose supporting prices $p,p'$
before and after the report as in~\eqref{eq:daycare-flex-prices}. Write
$z_M=r'_M-r_M$ and $z_A=r'_A-r_A$, so the changes in program prices are
$(z_M+z_A,z_M,z_A)$. Define
\[
 D=|z_M|+|z_A|,\qquad H=\max_{j\in\{a,b,c\}}(p_j-p'_j)_+.
\]
Let $Q$ be aggregate demand under the truthful profile, and let $e$ be
the change in the deviator's daycare demand from misreporting at the
new prices. Then the original and new equilibrium supply vectors are
$Q(p)$ and $Q(p')+e$. If $\varepsilon$ denotes the measure of budgets at
which the misreport changes the deviator's choice at $p'$, revenue
maximization implies
\begin{equation}\label{eq:daycare-flex-energy}
 E:=-(p'-p)\cdot(Q(p')-Q(p))\leq (p'-p)\cdot e\leq D\varepsilon.
\end{equation}
Indeed, adding the two supply optimality inequalities gives the first
inequality, and the range of the program price changes together with
the zero change for unconstrained options is at most $D$, giving the
second inequality budget by budget.

We establish a lower bound on $E$. When applying
\eqref{eq:daycare-flex-group-demand}, the number of agents consuming a
group with positive probability is at least its aggregate demand.
At the new equilibrium the unchanged agents' group demand is at least
the actual equilibrium group quantity minus one; at the old equilibrium
it equals that quantity less the deviator's demand. Thus the following
counting bounds can use actual equilibrium quantities minus one. The
deviator's truthful demand response is nonnegative in each application
of~\eqref{eq:daycare-flex-group-demand} and can be dropped.

\emph{Case 1: The resource prices move in the same direction.}
By reversing the endpoints if necessary and interchanging periods,
write the changes as $x\geq y\geq0$ and put $d=x-y$. The program price
changes, in descending order, are $(x+y,x,y)$ for $(a,b,c)$. For
$\Delta_G=Q(G;p)-Q(G;p')$ (with endpoints reversed when appropriate),
the energy decomposes as
\[
 E=y\Delta_{\{a,b,c\}}+d\Delta_{\{a,b\}}+y\Delta_{\{a\}}.
\]
The price gaps in~\eqref{eq:daycare-flex-group-prices} for these three
groups are $y,d,y$, respectively. If $d>0$, the higher-price endpoint
has positive morning resource price, so $q_a+q_b\geq N-L$ there. If
$y>0$, both resource prices are positive at that endpoint and
$2q_a+q_b+q_c=2N$. Applying~\eqref{eq:daycare-flex-group-demand} to the
three groups yields
\[
 E\geq A_*d^2+(2N-2)y^2.
\]
The expression is valid also when a gap is zero. Since $D=d+2y$,
Cauchy--Schwarz gives
\[
 E\geq\frac{D^2}{1/A_*+2/(N-1)}.
\]
As $H\leq D$, this gives the first component of the desired bound.

\emph{Case 2: The resource prices move in opposite directions.}
After a possible interchange of periods and reversal of endpoints,
write the changes as $(x,-y)$ with $x\geq y\geq0$, and put $d=x-y$
and $w=y$. The program price changes are $(d,x,-y)$. Using $\Delta_G$
for decreases in truthful group demand from the first endpoint to the
second, we have
\[
 E=d\Delta_{\{a,b\}}+w\Delta_{\{b\}}-w\Delta_{\{c\}}.
\]
The gaps in~\eqref{eq:daycare-flex-group-prices} are $d$ for $\{a,b\}$,
$w$ for $\{b\}$, and $w$ for $\{c\}$ with the endpoints reversed.
If $d>0$, the endpoint with increased morning price has
$q_a+q_b\geq N-L$. If $w>0$, the morning resource price increases
relative to the afternoon resource price. Either $r'_M>r'_A$ or
$r_A>r_M$ (in the chosen orientation). By~\eqref{eq:daycare-flex-residual},
at least one of the corresponding endpoint quantities of $b$ and $c$
is at least $2L$. Hence
\[
 E\geq A_*d^2+B_*w^2.
\]
Here $D=d+2w$ and the largest absolute program price change is $d+w$,
so $H\leq d+w$ regardless of endpoint orientation. Two applications of
Cauchy--Schwarz imply
\[
 DH\leq E\sqrt{(1/A_*+4/B_*)(1/A_*+1/B_*)}.
\]
Combining both cases with~\eqref{eq:daycare-flex-energy}, and treating
$D=0$ separately, gives
\begin{equation*}
 H\leq \frac{\varepsilon}{\kappa_{\rm flex}(N,L)}.
\end{equation*}

Under uniform random demand, the probability of receiving an outcome
in any truthful upper contour set is one minus the minimum of one and
the prices in that set. Thus the price change can increase this
probability by at most $H$. Summing over the utility gaps between
acceptable outcomes and the outside option, the deviator's utility
benefit from the price change, holding her report truthful, is at most
$U_iH$. At the new prices, truthful choice maximizes utility for each
budget, and misreporting loses at least $\bar g_i$ whenever it changes
that choice. The total gain from deviation is therefore at most
\[
 U_iH-\bar g_i\varepsilon\leq
 \left(\frac{U_i}{\kappa_{\rm flex}(N,L)}-\bar g_i\right)\varepsilon
 \leq0.
\]
If all daycare programs are unacceptable, the same argument applies,
or simply observe that the best unconstrained option is optimal for
every budget. This proves the proposition.
\end{proof}

For fixed $L$, $A_*\to\infty$ as $N\to\infty$. The first term
in~\eqref{eq:daycare-flex-bound} diverges, and the second converges to
$B_*/2=L-1/2$. This proves Proposition~\ref{prop:daycare-flex-incentives}.
In particular, for any target $R<L-1/2$, the same sufficiently large
$N$ works uniformly for all agents with $U_i/\bar g_i\leq R$.

\subsection{Manipulation under GPS with flexible staffing}
\label{app:daycare-flex-example}

Let $N>L\geq1$ be integers, with $2(N-L)-1$ families ranking only $a$
above $d$, $4L$ ranking only $b$ above $d$, and agent $i$ ranking
$a\succ b\succ c\succ d\succ0$. All four programs are acceptable, with
$d$ available at zero price in unlimited supply. Under truthful reporting,
aggregate eating rates for $(a,b,c)$ are $(2(N-L),4L,0)$. At time $1/2$,
the morning ceiling and total staffing constraint bind:
\[
 q_a=N-L,\qquad q_b=2L,\qquad q_c=0.
\]
No daycare program remains available. If $i$ reports
$b\succ c\succ a\succ d\succ0$, the morning ceiling still binds at time
$1/2$, but total use is $2N-1/2$. All other families then switch to $d$,
and agent $i$ consumes $c$ for the remaining half unit of time. The
afternoon ceiling is slack throughout this final interval because its
use is at most $N-L\leq N+L$. The truthful and deviating lotteries are
$(a+d)/2$ and $(b+c)/2$. For the utilities specified in the main text,
the gain equals
\[
 \frac12\left(\frac67+\frac57-1-\frac17\right)=\frac3{14}.
\]
The example establishes persistent GPS manipulation even when both $N$
and $L$ grow (with $N>L$). For $N=64,L=9$, the UBE threshold
in~\eqref{eq:daycare-flex-bound} exceeds seven.

\subsection{Access under flexible staffing}
\label{app:daycare-flex-access}

\begin{proof}[Proof of Proposition~\ref{prop:daycare-access}]
Work with effective preferences above the best unconstrained option,
which may be the outside option or a plentiful zero-price fallback.
Let $n_a,n_b,n_c$ count families whose effective first choices are
$a,b,c$; families without an effective daycare choice do not enter
these counts. Define
\[
 \tau=\min\left\{1,\frac{N+L}{n_a+n_b},\frac{N+L}{n_a+n_c},
                   \frac{2N}{2n_a+n_b+n_c}\right\},
\]
omitting ratios with zero denominators. All programs use resources
that are initially available when $N>0$. In GPS the first binding
staffing constraint closes full-day care, so $q_a^{\rm GPS}=n_a\tau$.
For $N=0$, the result is immediate.

In UBE, choose the resource prices in~\eqref{eq:daycare-flex-prices}.
The full-day price is at least either half-day price, so only families
ranking full-day care first among effective choices can consume it,
and they receive it with probability $t=(1-p_a)_+$. At all budgets
above $p_a$, all three daycare programs are affordable; the aggregate
first-choice quantities over this budget interval are
$(n_at,n_bt,n_ct)$. Since these quantities are bounded coordinatewise
by the UBE aggregate allocation, feasibility implies $t\leq\tau$.
Hence $q_a^{\rm UBE}\leq q_a^{\rm GPS}$.

If UBE exhausts the total staffing resource, then
\[
 \sum_jq_j^{\rm UBE}=2N-q_a^{\rm UBE}
 \geq2N-q_a^{\rm GPS}\geq\sum_jq_j^{\rm GPS},
\]
where the sums are over the three daycare programs and the last
inequality is GPS feasibility.

Otherwise the total resource multiplier is zero, and at most one
period-specific multiplier is positive: if both were positive, both
period-specific ceilings would bind and their sum would be at least
$2N$. If neither is positive, UBE assigns effective first choices with
probability one, and feasibility implies GPS does the same. If just
the morning multiplier is positive (the other case is symmetric),
then $p_a=p_b=r_M>0$ and $p_c=0$. Since morning capacity is positive
and exhausted, $r_M<1$. The UBE demand path, indexed by $t=1-B$,
eats effective first choices up to $1-r_M$ and then eats only $c$ or the
unconstrained option. This path is feasible at every intermediate time
by downward closure. It exhausts morning staffing at $1-r_M$; the
other constraints cannot prevent any of the prescribed choices earlier,
since all subsequent use of an already exhausted resource must be zero.
Up to $1-r_M$, these choices are first choices; afterward, morning and
full-day programs are unavailable, and the remaining choices are best
available. Thus the path is exactly the GPS path, up to events of measure
zero. This proves equality in the remaining case, completing the proof.
\end{proof}

\subsection{Ex-post implementation under flexible staffing}
\label{app:daycare-flex-implementation}

We distinguish whether staffing may depend on the realized allocation
\edit{or must be fixed after the reports and equilibrium calculation, but
before the lottery is drawn.} Both guarantees use
standard integral network-flow rounding.

\begin{lemma}[Implementation with transferable staffing]
\label{lem:daycare-flex-implementation}
Let $N,L$ be nonnegative integers with $L\leq N$. Any ex-ante feasible
allocation with aggregate $q\in P_L$ admits an implementation preserving
individual assignment probabilities in which each of the three inequalities
defining $P_L$ is violated by at most one unit. Reserving one unit per
period (using $N-1$ in place of $N$) therefore suffices for exact ex-post
feasibility if staffing transfers may depend on the realized allocation.
\edit{Reserving two units per period suffices if staffing must be fixed after
reports and equilibrium computation but before drawing the lottery.} In each case assume $L$ is no larger than the reduced $N$.
\end{lemma}

\begin{proof}
Let $h=q_a+q_b+q_c$. Impose integer lower and upper quotas
$\lfloor q_j\rfloor,\lceil q_j\rceil$ on each daycare program $j$ and
quotas $\lfloor h\rfloor,\lceil h\rceil$ on total daycare headcount.
These quotas are laminar and can be represented in an assignment
network: agent-to-program arcs feed program nodes, which in turn feed
a common headcount node. All capacities and bounds on the network are
integer. By integrality, the original allocation is a convex combination
of deterministic assignments satisfying these quotas.

In each realization, rounding increases either period-specific use by
strictly less than two. Total use is the sum of full-day provision and
daycare headcount, so it too increases by strictly less than two. Since
all physical constraints and realized quantities are integral, violations
are at most one unit. Using $P_L$ with $N-1$ in place of $N$ creates at
least one unit of slack for each physical constraint, yielding exact
feasibility. Each realized staffing-use vector $(y_M,y_A)$ can be
accommodated by an integer transfer: the permissible interval
\[
 [\max\{-L,y_M-N\},\ \min\{L,N-y_A\}]
\]
has integer endpoints and is nonempty.

For a fixed staffing configuration, instead use $P_L$ with $N-2$ in
place of $N$. Round every aggregate program quantity upward to
$\bar q_j=\lceil q_j\rceil$. The increase in either period-specific use
is strictly less than two and the increase in total use is strictly less
than four, so $\bar q$ satisfies the original physical constraints.
\edit{Choose an integer transfer accommodating $\bar q$ after computing the
allocation from reports and before drawing the lottery.} Program-quota rounding as above preserves the original individual
assignment probabilities, and no realized program quantity exceeds
$\bar q_j$. All realizations are feasible under the chosen staffing
configuration.
\end{proof}

\edit{The efficiency and incentive guarantees apply to the reduced feasible
set used to compute UBE, not the original physical feasible set. The
reserve can exclude some previously feasible allocations.} Both guarantees require only a bounded reserve,
so the supply-design conclusion is unchanged in large markets. For the
calibration $N=64,L=9$, the unreserved finite-market bound
\eqref{eq:daycare-flex-bound} is $7.1373$. Reducing $N$ to 63 or 62
with $L=9$ unchanged yields $7.1164$ or $7.0947$, respectively.
Both implementation procedures therefore preserve the uniform incentive
guarantee on $U_i/\bar g_i\leq7$. The experiments use the unreserved
ex-ante feasible sets; they do not impose an additional rounding
objective or claim access numbers after reserving capacity.

\subsection{Computational experiments}
\label{app:daycare-flex-simulation}

\paragraph{Staffing structures and common profiles.}
We compare balanced fixed staffing $(64,64)$, original fixed staffing
$(60,68)$, and flexible staffing $(N,L)=(64,9)$. Each has 128 modeled
seat-periods, and each market has 128 families. We use GPS and UBE
for each structure. All designs are evaluated on the same profiles
within each demand specification. The experiments concern ex-ante
feasibility without capacity reserves. 

\paragraph{Demand without a fallback.}
All three daycare programs are acceptable. The identical-ranking
benchmark has $a\succ b\succ c\succ0$ for all families. For uniform
rankings, all six permutations are equally likely. In the full-day-popular
specification, first-choice probabilities are $(0.7,0.15,0.15)$;
conditional on the first choice, the remaining programs are uniformly
ordered. In the random-demand-composition specification, ranking
probabilities are drawn separately for each market from a symmetric
Dirichlet distribution with concentration parameter $0.6$ per ranking.
Conditional on these probabilities, families' preferences are independent.
Thus this experiment uses 3,000 stochastic profiles and one benchmark.
The first four rows of Table~\ref{tab:staffing-design} report mean
truthful daycare headcount for these profiles.

\paragraph{Demand with a plentiful fallback.}
All four programs are acceptable. Let $f$ denote the probability of
ranking full-day care first among the daycare programs and $v$ the
conditional probability of preferring morning care when full-day care
is not the first choice. The first-choice probabilities are
\[
 (f,(1-f)v,(1-f)(1-v)).
\]
Independently of the first-choice draw, with probability $h$ a family
ranks the fallback below all three daycare programs; otherwise she places
it immediately below her first-choice daycare program. In either case,
the remaining two daycare programs are uniformly ordered. The nine
fixed-composition specifications cross $f\in\{0.5,0.7,0.9\}$ and
$h\in\{0.05,0.25,0.5\}$ with $v=1/2$. Three additional specifications
use the same three values of $h$ but draw $f\sim U[0.7,0.9]$ and
$v\sim U[0,1]$ independently for each market. Families are independent
conditional on market-level parameters. The parameters do not depend
on staffing capacities. All twelve specifications enter Tables~\ref{tab:staffing-frequency}
and~\ref{tab:staffing-magnitude} with equal weight. The last row of
Table~\ref{tab:staffing-design} reports truthful daycare access (excluding
fallback recipients) on these same 12,000 profiles.

\paragraph{Computing allocations.}
For GPS we advance the eating process to the next resource exhaustion
or the end of the unit interval, removing every program that uses an
exhausted resource. For UBE write $p_b=u$, $p_c=v$, and
$p_a=\min\{1,u+v\}$. Here the prices $u,v$ are unrelated to the demand
parameter $v$ above. For fixed staffing the nonnegative resource
multipliers are $u,v$. For flexible staffing they can be chosen as
$(u-v)_+$, $(v-u)_+$, and $\min\{u,v\}$ on the two period ceilings
and total staffing constraint, respectively. The uncapped resource
charge $u+v$ supports supply even when the full-day affordability
cutoff is capped at one (in which case full-day demand is zero).
Demand is affine on each of the four price triangles obtained by
splitting the unit square along $u=v$ and $u+v=1$. We solve the linear
market-clearing and complementary-slackness conditions within these
triangles, including their boundaries, and check aggregate feasibility.

\paragraph{Computing manipulation gains.}
For each distinct true preference type present in a market, we recompute
the allocation under every effective unilateral report. With a plentiful
zero-price fallback there are 16 ordered subsets of daycare programs
ranked above that fallback, including the empty subset. A report making
the fallback unacceptable is weakly dominated by the corresponding
report placing it below the same effective daycare choices: adding a
plentiful fallback changes no daycare demands or staffing use and gives
the deviator an acceptable outcome in place of no assignment. Reports
with the same effective ordered subset induce the same daycare demand.
Agents with the same true ranking receive the same lottery, so checking
one representative of each type suffices. Truthful reporting is included
in the maximization and gives zero gain.

For a true ranking $o_1\succ_i o_2\succ_i o_3\succ_i o_4\succ_i0$,
let $D_k=\sum_{j=1}^k(x'_{io_j}-x_{io_j})$ for a given deviation.
Normalize $u_i(o_1)=1$ and $u_i(0)=0$, and write
$g_k=u_i(o_k)-u_i(o_{k+1})$, with $o_5=0$. The constraint $U_i/g_i\leq R$
then becomes $g_k\geq1/R$ for each $k$, with $\sum_kg_k=1$. By summation
by parts, the expected-utility gain is $\sum_kg_kD_k$. Maximizing this
linear expression over the utility gaps gives
\begin{equation}\label{eq:daycare-flex-utility-gain}
 G_R=\frac1R\sum_{k=1}^4D_k+
 \left(1-\frac4R\right)\max_{1\leq k\leq4}D_k,
 \qquad R\geq4.
\end{equation}
Indeed, assigning the minimum gap to every consecutive pair leaves
$1-4/R$ of the utility range, which can be assigned to a gap having
the largest $D_k$. We evaluate $R=4,7,10,20,50,\infty$ on the same
profiles and deviations. For $R=\infty$, the formula is the supremum
over strict utility representations (some gaps may be zero only in the
closure). If the supremum is strictly positive, a strictly positive
gain also exists under a strict representation. Since all outcomes are
acceptable, $\bar g_i=g_i$ in this experiment.

Let $G_R^*(\succ)$ denote the maximum of zero and~\eqref{eq:daycare-flex-utility-gain}
over all agents and unilateral reports in a given profile. For $S=12000$
fallback markets indexed by $\ell$, we report
\[
 \frac{100}{S}\sum_{\ell=1}^S\mathbf{1}\{G_R^*(\succ^{\ell})>10^{-9}\},
 \qquad
 \frac{100}{S}\sum_{\ell=1}^S G_R^*(\succ^{\ell}),
 \qquad
 100\max_{1\leq\ell\leq S} G_R^*(\succ^{\ell}).
\]
These are the percentage of markets admitting a profitable misreport,
the mean of the market-level maximum gains (including zero-gain markets),
and the largest observed market-level gain, respectively. The last two
are expressed as percentages of the normalized utility range. Frequency
is nondecreasing in $R$ on fixed profiles because the admissible utility
domains are nested. Neither frequency nor magnitude is a prediction of
behavior under a cardinal utility distribution.

\begin{table}[!htb]
\centering
\caption{\edit{Markets admitting a profitable unilateral misreport (\%)}}
\label{tab:staffing-frequency}
\small
\setlength{\tabcolsep}{4pt}
\begin{tabular}{lrrrrrr}
\toprule
 & \multicolumn{2}{c}{Balanced $(64,64)$}
 & \multicolumn{2}{c}{Fixed $(60,68)$}
 & \multicolumn{2}{c}{Flexible $L=9$}\\
\cmidrule(lr){2-3}\cmidrule(lr){4-5}\cmidrule(lr){6-7}
$R$ & GPS & UBE & GPS & UBE & GPS & UBE\\
\midrule
4 & 0 & 0 & 0 & 0 & 0 & 0 \\
7 & 0.550 & 0.017 & 0.025 & 0 & 0 & 0 \\
10 & 1.658 & 0.292 & 0.442 & 0.050 & 0.058 & 0 \\
20 & 15.442 & 9.017 & 7.075 & 3.575 & 0.358 & 0.217 \\
50 & 66.783 & 42.350 & 57.342 & 33.858 & 0.900 & 1.683 \\
$\infty$ & 94.133 & 94.750 & 84.650 & 86.075 & 99.450 & 99.475 \\
\bottomrule
\end{tabular}
\par\smallskip
\begin{minipage}{0.97\linewidth}\footnotesize
\emph{Notes:} Equal-weight pooling of twelve demand specifications (12,000 markets). A market is counted if some agent and some utility representation in the domain admit a gain exceeding $10^{-9}$.
\end{minipage}
\end{table}

\Xomit{
\paragraph{Replication.}
The replication archive contains the Python allocation solvers,
preference generators, market-level ranking counts and computed gains,
scenario-specific and pooled CSV results, \edit{and scripts that regenerate the reported simulation tables.} We verify aggregate feasibility, monotonicity
of computed maximum gains in $R$, and reproduction of the analytical GPS
counterexample in Appendix~\ref{app:daycare-flex-example}. The truthful
access comparison also checks the direction of the access proposition
on the sampled profiles. Scenario-specific results include family-level
manipulation incidence, conditional mean maximum gain, and full-day
provision; they are retained in the archive rather than adding more
main-text tables. These checks do not substitute for the theoretical
proofs, and the synthetic scenarios are not estimates of real demand.
}

\subsection{Assignment quality and welfare}
\label{app:daycare-flex-welfare}

\paragraph{Measurement and pooling.}
We recompute truthful type-level lotteries on the archived preference
profiles used for the access and incentive experiments; no new preferences
or utility draws are introduced. For each family, we reorder assignment
probabilities according to her true ranking. Summing the probability of
receiving the $k$th-ranked program across families gives the expected number
of $k$th-choice assignments in a market. The outside probability is recorded
separately. The rank counts plus the outside count sum to 128. Top-two
assignments sum the first two rank counts; daycare enrollment instead sums
assignments to $a,b,c$. With a fallback, its probability is one minus the
family's total daycare probability and it enters at its true rank, either
second or fourth. No family remains unassigned in that experiment.

Table~\ref{tab:staffing-ranks} pools the three stochastic no-fallback
specifications equally (3,000 markets), excluding the identical-ranking
benchmark, and pools the twelve fallback specifications equally
(12,000 markets). Since every market has 128 families, averaging market
counts and weighting all families equally give the same pooled comparison.
The mechanisms use identical profiles within each staffing design.
Table~\ref{tab:staffing-ranks-all} gives the pooled rank distributions
for all three staffing structures. Counts concern the truthful ex-ante
allocations without implementation reserves, rather than realized integer
assignments or outcomes under strategic reporting.

\begin{table}[!htbp]
\centering
\caption{Pooled assignment ranks across staffing structures}
\label{tab:staffing-ranks-all}
\small
\setlength{\tabcolsep}{3pt}
\begin{tabular}{llrrrrrrr}
\toprule
Staffing & Mechanism & First & Second & Third & Fourth & Unassigned & Top two & Daycare\\
\midrule
\multicolumn{9}{l}{\emph{Without fallback: 3,000 markets}}\\
Balanced & GPS & 83.8 & 4.2 & 4.4 & --- & 35.6 & 88.0 & 92.4\\
 & UBE & 78.1 & 18.3 & 5.3 & --- & 26.3 & 96.4 & 101.7\\
Fixed $(60,68)$ & GPS & 82.5 & 5.4 & 5.6 & --- & 34.5 & 87.9 & 93.5\\
 & UBE & 77.1 & 18.9 & 6.3 & --- & 25.7 & 96.0 & 102.3\\
Flexible & GPS & 87.4 & 1.7 & 1.7 & --- & 37.2 & 89.0 & 90.8\\
 & UBE & 81.7 & 16.3 & 2.1 & --- & 27.8 & 98.0 & 100.2\\
\midrule
\multicolumn{9}{l}{\emph{With fallback: 12,000 markets}}\\
Balanced & GPS & 73.8 & 40.8 & 1.2 & 12.2 & 0.0 & 114.6 & 76.1\\
 & UBE & 72.9 & 46.5 & 1.5 & 7.1 & 0.0 & 119.4 & 81.0\\
Fixed $(60,68)$ & GPS & 72.8 & 42.6 & 2.4 & 10.2 & 0.0 & 115.4 & 77.6\\
 & UBE & 72.1 & 47.4 & 2.5 & 6.1 & 0.0 & 119.4 & 81.4\\
Flexible & GPS & 74.8 & 39.0 & 0.0 & 14.2 & 0.0 & 113.8 & 74.9\\
 & UBE & 74.4 & 45.1 & 0.0 & 8.5 & 0.0 & 119.5 & 80.7\\
\bottomrule
\end{tabular}
\par\smallskip
\begin{minipage}{0.97\linewidth}\footnotesize
\emph{Notes:} Expected counts among 128 families, averaged over markets.
Balanced staffing is $(64,64)$ and flexible staffing has $(N,L)=(64,9)$.
Ranks refer to individual true preferences. The fallback counts as a
program, separately from no assignment. Top-two and daycare counts overlap
the rank columns. Differences in totals reflect rounding.
\end{minipage}
\end{table}

\paragraph{Cardinal and distributional comparisons.}
Rank counts require no cardinal utility assumptions. To illustrate a
welfare comparison, assign utilities $(1,2/3,1/3,0)$ to successive ranks
and the outside option without a fallback, and $(1,3/4,1/2,1/4,0)$ with one.
Mean utility is the sum of each family's expected utility divided by 128,
then averaged across markets. This imposes a common scale and common gaps
by rank; it does not estimate interpersonal utilities. These benchmarks
are separate from maximizing manipulation gains over the domains indexed
by $R$. Welfare levels are compared across mechanisms within an experiment,
not between experiments with different outcomes and utility scores.

For each family, we also compute her expected utility under UBE minus
that under GPS on the same profile. Table~\ref{tab:staffing-welfare} reports
the proportions with positive, negative, and zero differences, using
a numerical tolerance of $10^{-8}$. These are changes in expected utility,
not probabilities of benefiting from a particular realization of the
assignment lotteries. Mean utility rises under UBE for all three staffing
structures in both pooled experiments, yet some families lose. With flexible
staffing and a fallback, a majority lose: beneficiaries' gains exceed the
other families' losses on average.

\begin{table}[!htbp]
\centering
\caption{Illustrative welfare and its distribution across families}
\label{tab:staffing-welfare}
\small
\setlength{\tabcolsep}{5pt}
\begin{tabular}{lrrrrr}
\toprule
 & \multicolumn{2}{c}{Mean utility} & \multicolumn{3}{c}{UBE relative to GPS (\%)}\\
\cmidrule(lr){2-3}\cmidrule(lr){4-6}
Staffing & GPS & UBE & Gain & Lose & Indifferent\\
\midrule
\multicolumn{6}{l}{\emph{Without fallback: 3,000 markets}}\\
Balanced $(64,64)$ & 0.688 & 0.719 & 80.4 & 19.3 & 0.3\\
Fixed $(60,68)$ & 0.687 & 0.717 & 80.4 & 19.3 & 0.3\\
Flexible $(N,L)=(64,9)$ & 0.696 & 0.729 & 81.7 & 18.0 & 0.3\\
\midrule
\multicolumn{6}{l}{\emph{With fallback: 12,000 markets}}\\
Balanced $(64,64)$ & 0.844 & 0.862 & 45.3 & 48.9 & 5.8\\
Fixed $(60,68)$ & 0.848 & 0.862 & 43.1 & 41.6 & 15.3\\
Flexible $(N,L)=(64,9)$ & 0.841 & 0.862 & 46.8 & 53.0 & 0.1\\
\bottomrule
\end{tabular}
\par\smallskip
\begin{minipage}{0.97\linewidth}\footnotesize
\emph{Notes:} Utilities are equally spaced by rank, normalized to one for
the first choice and zero for no assignment. All comparisons use truthful
reports and the same preference profiles for both mechanisms. Shares weight
each family equally; displayed shares can differ from 100\% because of rounding.
\end{minipage}
\end{table}

The replication files also record individual stochastic-dominance
comparisons. UBE stochastically dominates GPS for a family if her cumulative
probability of receiving one of her top $k$ outcomes is weakly higher for
every $k$ and strictly higher for some $k$; GPS dominance is defined
symmetrically. Crossing cumulative probabilities leave the welfare ranking
dependent on utility gaps. In the flexible fallback experiment, GPS
stochastically dominates UBE for $53.0\%$ of families, UBE dominates GPS
for $27.5\%$, the cumulative probabilities cross for $19.4\%$, and the
lotteries coincide for $0.1\%$. For families whose GPS lottery dominates,
the preference for GPS persists under every strict utility representation
of their ranking. The two
mechanisms' pooled rank distributions also cross, so the rank comparisons
do not establish a welfare ordering for every increasing sequence of
rank utilities.

\Xomit{
\paragraph{Reproduction.}
The script \texttt{rank\_welfare.py} computes the rank counts, mean utilities,
and individual comparisons from the saved profiles and allocation solvers.
It reproduces the archived truthful aggregate quantities and saves
\texttt{rank\_results.csv} and \texttt{rank\_comparisons.csv}. It also saves
\texttt{rank\_market\_level.npz}. The main-text table is generated as
\texttt{rank\_table.tex}; the complete scenario-specific results remain
in the CSV files. Verification checks that every family's lottery sums to
one, every market's rank counts sum to 128, and the recomputed aggregate
quantities agree with the original experiments.
}

\end{document}